\documentclass[11pt,a4paper]{article}
\usepackage[T1]{fontenc}
\usepackage{newtxtext}
\usepackage{amsmath,amssymb,amsthm}
\usepackage{graphicx,booktabs,xcolor}
\usepackage[margin=23mm,top=25mm,bottom=25mm,headheight=14pt,headsep=13pt,footskip=30pt]{geometry}
\usepackage{microtype}
\usepackage{caption,enumitem,fancyhdr,placeins}
\usepackage[super,sort&compress,comma]{natbib}
\usepackage{xurl}
\usepackage{hyperref}
\usepackage{bookmark}
\definecolor{ink}{HTML}{152F44}
\definecolor{link}{HTML}{165D7B}
\hypersetup{colorlinks,linkcolor=link,citecolor=link,urlcolor=link,
  bookmarksnumbered=true,bookmarksopen=true,bookmarksopenlevel=0,
  pdftitle={Joint modeling of intraindividual variability in a bounded discrete neurocognitive marker and time-to-dementia onset},
  pdfauthor={Renwen Luo, Brian D.M. Tom, Graciela Muniz Terrera, Richard M.A. Parker, Boo Johansson, Jianxin Pan, Jessica K. Barrett},
  pdfkeywords={Beta-binomial, bounded discrete outcome; dementia, intraindividual variability, joint modeling}}
\newtheorem{theorem}{Theorem}
\newtheorem{lemma}{Lemma}
\allowdisplaybreaks[3]
\newcommand{\declaration}[1]{\par\addvspace{7pt}\noindent\textbf{#1}\quad\ignorespaces}
\title{Joint modeling of intraindividual variability in a bounded discrete neurocognitive marker and time-to-dementia onset}
\author{Renwen Luo, Brian D.M. Tom, Graciela Muniz Terrera, Richard M.A. Parker, Boo Johansson, Jianxin Pan, Jessica K. Barrett}
\date{}

\begin{document}
\thispagestyle{plain}
\pdfbookmark[0]{Joint modeling of intraindividual variability in a bounded discrete neurocognitive marker and time-to-dementia onset}{paper}
\begin{center}
  {\fontsize{20}{23}\selectfont\bfseries\color{ink}Joint modeling of intraindividual variability\\in a bounded discrete neurocognitive marker\\and time-to-dementia onset\par}
  \vspace{11pt}
  {\large \mbox{Renwen Luo\textsuperscript{1}}, \mbox{Brian D.M. Tom\textsuperscript{2}}, \mbox{Graciela Muniz Terrera\textsuperscript{3}}, \mbox{Richard M.A. Parker\textsuperscript{4}},\\[3pt]
  \mbox{Boo Johansson\textsuperscript{5}}, \mbox{Jianxin Pan\textsuperscript{1}} and \mbox{Jessica K. Barrett\textsuperscript{2}}\par}
  \vspace{8pt}
  {\small \textsuperscript{1}\,Guangdong Provincial Key Laboratory of Interdisciplinary Research and Application for Data Science,\\Beijing Normal-Hong Kong Baptist University, Zhuhai, China \\[1.5pt]
  \textsuperscript{2}\,MRC Biostatistics Unit, University of Cambridge, Cambridge, United Kingdom \\[1.5pt]
  \textsuperscript{3}\,Heritage College of Osteopathic Medicine, Ohio University, Ohio, United States \\[1.5pt]
  \textsuperscript{4}\,MRC Integrative Epidemiology Unit, University of Bristol, Bristol, United Kingdom \\[1.5pt]
  \textsuperscript{5}\,Department of Psychology, University of Gothenburg, Gothenburg, Sweden\par}
  \vspace{7pt}
  {\small Correspondence to Jessica K. Barrett, \href{mailto:jessica.barrett@mrc-bsu.cam.ac.uk}{jessica.barrett@mrc-bsu.cam.ac.uk}
    \enspace$\cdot$\enspace\href{https://orcid.org/0000-0003-1889-9803}{ORCID 0000-0003-1889-9803}\par}
\end{center}
\vspace{4pt}
\noindent{\color{ink}\rule{\linewidth}{.45pt}}\par
\vspace{7pt}
\noindent\textbf{Abstract}\quad Intraindividual variability (IIV) in longitudinal measurements is increasingly associated with time-to-event outcomes. Current methods mainly analyze IIV for continuous markers, while statistical approaches for discrete markers remain limited. This paper develops a joint modeling framework to assess whether the IIV in a bounded discrete marker is associated with the time-to-event outcome. Motivated by the bounded and discrete nature of Mini-Mental State Examination (MMSE) scores in the ``Origins of Variance in the Old-Old'' (OCTO-Twin) study, we model the MMSE mean trajectory and IIV using a beta-binomial generalized linear mixed-effects submodel, linked to a Cox model for dementia onset via shared random effects. We propose three estimation methods: a two-stage (TS) method, a joint estimation (JE) method, and a hybrid two-stage (HTS) method. Despite its bias, the computationally efficient HTS method produces more accurate time-to-event parameter estimates than the TS method and provides good initial values for the JE method. To handle a high censoring rate and sparse event times in the OCTO-Twin data, we employ a ridge regression method to stabilize the time-to-event parameter estimators. Simulations and the OCTO-Twin data analysis evaluate the performance of the proposed methods.\par
\vspace{7pt}
{\small\noindent\textbf{Keywords}\quad Beta-binomial, bounded discrete outcome; dementia, intraindividual variability, joint modeling\par}
\vspace{4pt}
\noindent{\color{ink}\rule{\linewidth}{.45pt}}\par

\section{Introduction}
\label{s:intro}
An objective in biomedical research is to characterize a longitudinal marker trajectory and its association with a specific clinical outcome. Recent cognitive studies highlight that beyond the mean trajectory, intraindividual variability (IIV) in the neurocognitive longitudinal marker is also associated with the clinical outcome. For instance, greater IIV in attention, executive function, language, semantic memory, and cognitive scores is shown to be significantly associated with time to cognitive impairment or death. \cite{gamaldo2012variability,kochan2017intraindividual}

To evaluate the association between IIV and a clinical outcome, which may be an event time like dementia onset, prior studies have pursued two main objectives: (i) proposing quantitative measures that describe IIV from different perspectives and (ii) developing model and estimation methods to estimate the association between IIV and the event time. Several measures describe IIV as the fluctuation of the longitudinal marker around its mean trajectory, using the sample standard deviation, coefficient of variation, or successive variation, or the residual variance of the marker trajectory.\cite{carr2012predictive,gao2011joint,barrett2019estimating,courcoul2025location,palma2025bayesian} Alternatively, drawing on the roughness measure from the smoothing spline, the integrated squared second derivative of the mean marker trajectory, or its weighted version, is used to describe the IIV as the curvature of the mean marker trajectory.\cite{wang2024modeling,wang2024weighted,luo2025semiparametric}

Joint modeling is widely used to capture the association between IIV and the event time, and is primarily estimated via two-stage or joint estimation approaches.\cite{tsiatis2004joint,rizopoulos2012joint,papageorgiou2019overview,ye2008semiparametric,barrett2019estimating,wang2024modeling,wang2024weighted,luo2025semiparametric,courcoul2025location,palma2025bayesian} The two-stage method first estimates longitudinal parameters and predicts random effects from the longitudinal likelihood, then plugs them into the time-to-event likelihood and estimates the time-to-event parameters. While computationally appealing, the two-stage method often yields biased estimates because it ignores informative dropout caused by the terminal event.\cite{prentice1982covariate} In contrast, the joint estimation method maximizes the joint likelihood of longitudinal and time-to-event data, properly accounting for informative dropout to produce consistent and asymptotically efficient estimators under correct model specification. However, the joint estimation method typically requires evaluating intractable integrals, rendering it computationally expensive.

The aforementioned methods focus on IIV in continuous longitudinal markers and are often unsuitable for IIV in discrete ones, where fluctuations of a discrete marker around its mean trajectory cannot be adequately captured by standard variability measures (e.g., residual variance), as they typically depend inherently on the mean trajectory. Moreover, it remains unclear whether the curvature of the mean trajectory is an appropriate descriptor of IIV for the discrete marker. Our study is motivated by the Origins of Variance in the Old-Old (OCTO-Twin) cohort (detailed in Section 2). \cite{mcclearn1997substantial,johansson2021matters} We aim to determine if IIV in Mini-Mental State Examination (MMSE) score, which is a longitudinally measured bounded discrete marker, is associated with dementia onset. While existing work models cognitive scores using a beta-binomial distribution and utilizes its dispersion parameter to quantify IIV, to our knowledge, no existing work evaluates whether the IIV of a bounded discrete marker is associated with the time-to-event outcome.\cite{muniz2016analysing,parker2024modeling}

To address this gap, this paper develops a joint model which includes a beta-binomial generalized linear mixed-effects (GLME) submodel that jointly models the mean trajectory and IIV of the bounded discrete longitudinal marker, and a Cox submodel for the event time. These submodels are linked through random effects, with the relationship between the mean trajectory and the IIV captured by correlations between the random effects. We develop three estimation methods: a two-stage (TS) method, a joint estimation (JE) method and a hybrid two-stage (HTS) method inspired by previous studies. \cite{rizopoulos2008shared,alvares2023two} The HTS method first estimates the parameters in longitudinal and random-effect submodels from the longitudinal likelihood, then plugs them into the joint likelihood and estimates the time-to-event parameters. Despite its bias, the HTS method is more computationally efficient than the JE method and yields more accurate parameter estimators for the time-to-event model than the TS method. It occupies a middle ground between the TS method and the JE method and can supply  good initial values for the JE method. Given a high censoring rate and sparse event times in the OCTO-Twin data, we further employ a
ridge regression method to stabilize the time-to-event parameter estimators.\cite{hoerl1970ridge} Simulations and the OCTO-Twin data analysis evaluate the performance of the proposed methods.

This paper is organized as follows. Section 2 introduces the structure of the OCTO-Twin data. Section 3 presents the proposed joint model. Section 4 focuses on estimation and inference. The OCTO-Twin data are analyzed in Section 5, and simulation studies are conducted in Section 6. This paper concludes with a discussion in Section 7.
\section{OCTO-Twin Data}\label{sec2}
We analyze data from the Swedish OCTO-Twin study, comprising 702 individuals aged 80 and older drawn from the Swedish Twin Registry. \cite{mcclearn1997substantial,johansson1989robustness,watermeyer2021cognitive,johansson2021matters} Participants were followed across five biennial waves starting in 1991–1993. Sociodemographic variables included sex, years of education, age at entry, and number of apolipoprotein E $\epsilon4$ (APOE-$\epsilon 4$) gene alleles. The primary outcomes were times to dementia onset, diagnosed via the third edition of the Diagnostic and Statistical Manual of Mental Disorders.\citep{edition1980diagnostic} After accounting for deaths, approximately 10\% of missing data arose from participant refusal.\citep{johansson1997early}
\begin{figure}[!htbp]
    \centering
    \includegraphics[width=14cm,height=3.5cm]{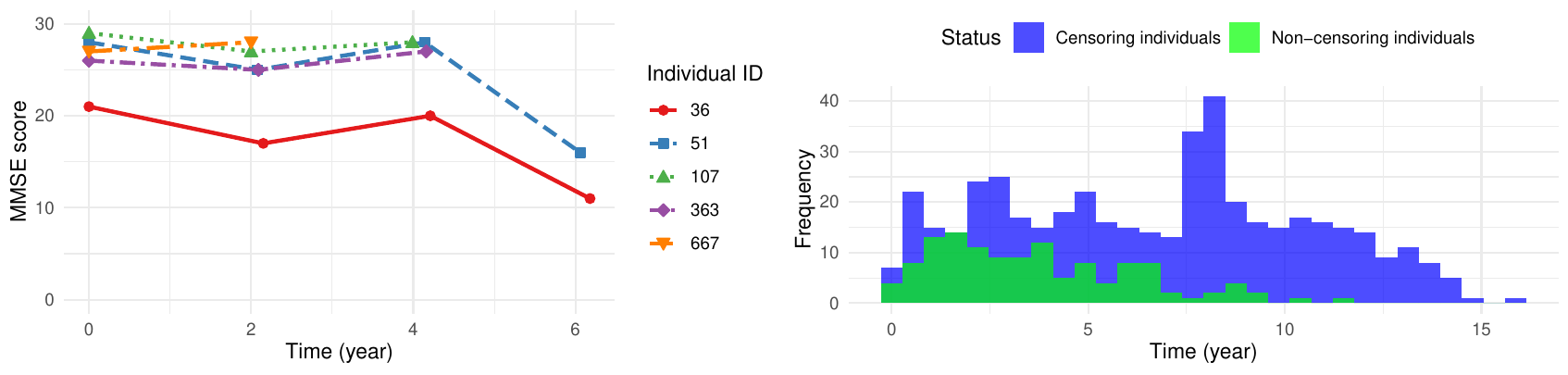}
    \caption{Left: MMSE scores over time for 5 randomly selected individuals from OCTO-Twin study. Right: overlaid histogram illustrating the distribution of time-to-event outcomes in the OCTO-Twin study. }
    \label{f1}
\end{figure}

Excluding individuals with baseline dementia or missing data yielded a final sample of 586 participants (378 women, 208 men), with a mean baseline age of 83.3 years (standard deviation $=3.0$) and 7.2 years of education (standard deviation $=2.4$). MMSE scores are measured longitudinally using a 30-point cognitive screening test, with the number of measurements ranging from 1 to 5 (mean $=3.1$, standard deviation $=1.6$). The MMSE score is a
bounded discrete longitudinal marker associated with dementia onset.\citep{parker2024modeling} The left panel of Figure \ref{f1} illustrates the observed MMSE scores over time for five randomly selected individuals. Time to dementia onset is computed from the entry of the study and serves as the primary event time, with dementia-free individuals viewed as right-censored. With exactly 126 observed dementia cases, the censoring rate reached approximately 80\%. As depicted in the right panel of Figure \ref{f1}, the observed event times are notably sparse near the end of the follow-up period.
\section{Joint model}\label{sec3}
We use $B(x,y)$ to denote the Beta function evaluated at $(x,y)$, $\binom{m}{k}$ to denote the number of combinations that choose $k$ different items from $m$ different items. For a vector $\boldsymbol{a}$, we use $\text{diag}(\boldsymbol{a})$ to denote a $q\times q$ diagonal matrix with diagonal elements being the elements of $a$. For a positive integer $d$, we use $\mathbf{0}_{d}$ to denote the $d$-dimensional zero vector.

For the $i$th individual, suppose that there are $n_{i}$ longitudinal measurements and $y_{ij}=y_{i}(t_{ij})$ is the $j$th measurement at time $t_{ij}$, and that $y_{ij}$ belongs to $\{0,1,\dots,m\}$, where $m$ is the maximum value of the discrete marker ($m=30$ for the MMSE scores in the OCTO-Twin study). We assume that $y_{i}(t)$, the bounded discrete longitudinal marker at time $t$, follows a beta-binomial distribution.\citep{muniz2016analysing} The probability that $y_{i}(t)$ takes the value $k$ is given by
\begin{align*}
\text{Pr}(y_{i}(t)=k|p_{i}(t),\theta_{i}(t),m)=\binom{m}{k}\frac{B[k+p_{i}(t)/\theta_{i}(t),m-k+\{1-p_{i}(t)\}/\theta_{i}(t)]}{B[p_{i}(t)/\theta_{i}(t),\{1-p_{i}(t)\}/\theta_{i}(t)]},
\end{align*}
where $p_{i}(t)$ is the probability parameter at time $t$, and $\theta_{i}(t)$ is the dispersion parameter. Note that we parameterize the beta-binomial distribution using $p_{i}(t)$ and $\theta_{i}(t)$ for their clear clinical interpretability, rather than the standard shape parameters. Writing in standard form, $y_{i}(t)$ follows from the beta-binomial distribution with shape parameters $p_{i}(t)/\theta_{i}(t)$ and $\{1-p_{i}(t)\}/\theta_{i}(t)$. For clinical interpretability of $p_{i}(t)$ and $\theta_{i}(t)$, note that the expectation and variance of $y_{i}(t)$ are given by
\begin{equation}\label{E1}
\begin{aligned}
E\{y_{i}(t)\}&=mp_{i}(t),\\
\text{var}\{y_{i}(t)\}&=mp_{i}(t)\{1-p_{i}(t)\}\left\{1+(m-1)\frac{\theta_{i}(t)}{1+\theta_{i}(t)}\right\}.
\end{aligned}
\end{equation}
We can see that $p_{i}(t)$ is proportional to the mean longitudinal trajectory $E\{y_{i}(t)\}$. Moreover, for given $p_{i}(t)$, a smaller/larger $\theta_{i}(t)$ indicates that the variance of $y_{i}(t)$ is smaller/larger. To assess the validity of the above beta-binomial distribution assumption for the OCTO-Twin dataset, we will present a goodness-of-fit result using MMSE data. Details can be found in Section \ref{sec5}.

\begin{figure}[!htbp]
    \centering
    \includegraphics[width=14cm,height=3.5cm]{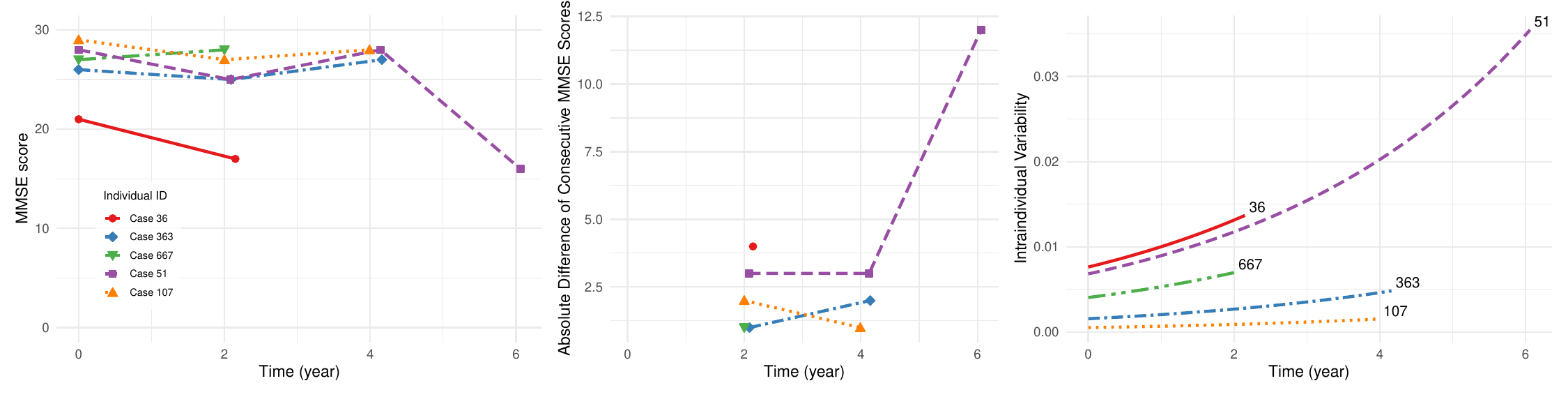}
    \caption{Left: MMSE scores over time for 5 randomly selected individuals from OCTO-Twin study. Middle: absolute differences of consecutive MMSE scores. Right: IIV $\theta_{i}(t)$ estimated from the OCTO-Twin data, capturing the individual-specific fluctuation of the MMSE score around its mean.}
    \label{f2}
\end{figure}

For five randomly selected
individuals from the OCTO-Twin study, Figure \ref{f2} displays the trajectories of MMSE scores (left panel), the absolute difference between consecutive MMSE scores (middle panel) alongside the estimated $\theta_{i}(t)$ (right panel). Before 2.2 years, Individual 36 appears to exhibit the greatest variability in the MMSE score trajectory. However, because this individual has only two measurements of MMSE scores, the absolute difference between consecutive scores consists of a single value and therefore cannot characterize a temporal trajectory. In contrast, $\theta_{36}(t)$ is the largest among the five individuals during this period and varies smoothly over time. After 2.2 years, Individual 51 appears to exhibit the greatest MMSE variability, which is consistently captured by both the absolute consecutive differences and $\theta_{51}(t)$. Finally, for Individual 107, the absolute difference between consecutive scores decreases over time, whereas $\theta_{107}(t)$ increases.

The discrepancy between the absolute difference and $\theta_{i}(t)$ arises because the absolute difference between consecutive scores is inherently influenced by the underlying mean trajectory, whereas $\theta_i(t)$ quantifies individual-specific fluctuations around the given mean trajectory $mp_{i}(t)$. Accordingly, although the absolute difference between consecutive scores provides a clinically intuitive descriptive measure of IIV, we use $\theta_i(t)$ to quantify IIV in the bounded discrete biomarker $y_i(t)$ because it distinguishes the variability from the mean trajectory $mp_{i}(t)$. \citep{parker2024modeling} Conceptually, this aligns with existing literature that uses residual variance to capture IIV for continuous markers.\citep{gao2011joint,barrett2019estimating,courcoul2025location,palma2025bayesian}

Since $p_{i}(t)\in(0,1)$ and $\theta_{i}(t)>0$, we specify a GLME model for $p_{i}(t)$ and $\theta_{i}(t)$ as follows,
\begin{align}
\log\frac{p_{i}(t)}{1-p_{i}(t)}&=\boldsymbol{x}_{pi}^{\rm T}(t)\boldsymbol{\beta}_{p}+\boldsymbol{z}_{pi}^{\rm T}(t)\boldsymbol{b}_{pi},\label{E2}\\
\log\theta_{i}(t)&=\boldsymbol{x}_{\theta i}^{\rm T}(t)\boldsymbol{\beta}_{\theta}+\boldsymbol{z}_{\theta i}^{\rm T}(t)\boldsymbol{b}_{\theta i}\label{E3},
\end{align}
where $\boldsymbol{x}_{pi}(t)$ and $\boldsymbol{x}_{\theta i}(t)$ are possibly time-varying covariates for fixed effects $\boldsymbol{\beta}_{p}$ and $\boldsymbol{\beta}_{\theta}$ of $p_{i}(t)$ and $\theta_{i}(t)$, respectively, and $\boldsymbol{z}_{pi}(t)$ and $\boldsymbol{z}_{\theta i}(t)$ are possibly time-varying covariates for random effects $\boldsymbol{b}_{p i}$ and  $\boldsymbol{b}_{\theta i}$  of $p_{i}(t)$ and $\theta_{i}(t)$, respectively. The correlation between the $\boldsymbol{b}_{pi}$ and $\boldsymbol{b}_{\theta i}$ captures the correlation between the mean trajectory $mp_{i}(t)$ and the IIV $\theta_{i}(t)$.

Let $T_{i}^{*}$ and $C_{i}$ denote the true event and right-censoring times for $i$th individual, yielding the observed event time $T_{i}=\min\{T_{i}^{*},C_{i}\}$ and censoring indicator $\delta_{i}=I(T_{i}^{*}\leq C_{i})$. We specify a Cox proportional hazards model for $T_{i}^{*}$.
\begin{equation}\label{E4}
\begin{aligned}
    h_{i}(t)&=h_{0}(t)\exp[\boldsymbol{w}_{i}^{\rm T}\boldsymbol{\gamma}+\alpha_{1}\{\boldsymbol{x}_{pi}^{\rm T}(t)\boldsymbol{\beta}_{p}+\boldsymbol{z}_{pi}^{\rm T}(t)\boldsymbol{b}_{pi}\}+\alpha_{2}\{x_{\theta i }^{\rm T}(t)\boldsymbol{\beta}_{\theta}+z_{\theta i }^{\rm T}(t)\boldsymbol{b}_{\theta i}\}]\\
&=h_{0}(t)\exp\{\boldsymbol{w}_{i}^{\rm T}\boldsymbol{\gamma}+\alpha_{1}\eta_{i}(t)+\alpha_{2}\pi_{i}(t)\},
\end{aligned}
\end{equation}
where $h_{0}(t)$ is the baseline hazard function, $\boldsymbol{w}_{i}$ is a baseline covariate vector with the regression parameter $\boldsymbol{\gamma}$, and $\eta_{i}(t)$ and $\pi_{i}(t)$ are the linear predictors of $\log [p_{i}(t)/\{1-p_{i}(t)\}]$ and $\log\theta_{i}(t)$, respectively. Since the logistic function and the logarithmic function are monotonically increasing, the regression parameters $\alpha_{1}$ and $\alpha_{2}$ essentially capture the effects of the mean trajectory and the IIV on the event time, respectively. If $\alpha_{1}<0$, we can infer that a higher level of the mean marker trajectory is related to a later event time. If $\alpha_{2}>0$, we can infer that larger IIV is related to an earlier event time.

As commonly assumed in the literature, we assume that $h_{0}(t)$ is a piecewise constant function over $K$ intervals defined by knots $0=u_{0}<u_{1}<\dots<u_{K}=\varphi$,
\begin{align}\label{E5}
h_{0}(t)=h_{0}(t;\boldsymbol{\xi})=\sum_{k=1}^{K}\exp(\xi_{k})I(u_{k-1}\leq t<u_{k}),
\end{align}
where the knots are specified by the sample quantiles of the observed event times, $\varphi$ is the end of the follow-up period, and $\boldsymbol{\xi}=(\xi_{1},\dots,\xi_{K})^{\rm T}$ is a vector of unconstrained parameters.\citep{rizopoulos2012joint,papageorgiou2019overview} The exponential function in (\ref{E5}) guarantees the positivity of $h_{0}(t)$. The selection of $K$ is deferred to Section \ref{sec5}.

We assume that the $q$-dimensional random-effect vector $\boldsymbol{b}_{i}=(\boldsymbol{b}_{pi}^{\rm T},\boldsymbol{b}_{\theta i}^{\rm T})^{\rm T}=(b_{i1},\dots,b_{iq})^{\rm T}$ follows a normal distribution $N(\mathbf{0}_{q},\boldsymbol{D})$. To ensure that the estimator of the covariance matrix $\boldsymbol{D}$ is positive definite, we decompose it as $\boldsymbol{D}=\boldsymbol{S}\boldsymbol{R}\boldsymbol{S}$, where $\boldsymbol{S}=\text{diag}(\sigma_{1},\dots,\sigma_{q})$ contains the standard deviations of the components of $\boldsymbol{b}_{i}$, and $\boldsymbol{R}$ is the correlation matrix. We parameterize $\boldsymbol{R}$ as $\boldsymbol{R}(\boldsymbol{\tau})$, where the vector $\boldsymbol{\tau}$ collects the lower off-diagonal elements of $\log \boldsymbol{R}$, following the matrix logarithm technique.\cite{archakov2021new} These elements are unconstrained yet uniquely determine the valid correlation matrix $\boldsymbol{R}$. Similarly, to guarantee positive standard deviations, we parameterize $\sigma_{j}=\exp(\zeta_{j})$ for $j=1,\dots,q$. Let $\boldsymbol{\zeta}=(\zeta_{1},\dots,\zeta_{q})^{\rm T}$, the covariance $\boldsymbol{D}$ is then parameterized by
\begin{align}\label{E6}
    \boldsymbol{D}(\boldsymbol{\tau},\boldsymbol{\zeta})=\boldsymbol{S}(\boldsymbol{\zeta})\boldsymbol{R}(\boldsymbol{\tau})\boldsymbol{S}(\boldsymbol{\zeta}).
\end{align}
Consequently, by estimating only the unconstrained parameter vectors $\boldsymbol{\tau}$ and $\boldsymbol{\zeta}$, the resulting estimator for $\boldsymbol{D}$ is inherently guaranteed to be positive definite.

For the $i$th individual, we assume that we can completely observe the covariates $\boldsymbol{x}_{i}(t)=(\boldsymbol{x}_{pi}^{\rm T}(t),\boldsymbol{x}_{\theta i}^{\rm T}(t))^{\rm T}$ and $\boldsymbol{z}_{i}(t)=(\boldsymbol{z}_{pi}^{\rm T}(t),\boldsymbol{z}_{\theta i}^{\rm T}(t))^{\rm T}$ for any $t$ in $[0,T_{i}]$. Conditional on the random-effect vector $\boldsymbol{b}_{i}$ and the observed covariates, the longitudinal observation $\boldsymbol{y}_{i}=(y_{i1},\dots,y_{in_{i}})^{\rm T}$ is assumed to be independent of the time-to-event outcome $(T_{i},\delta_{i})$. Given $\boldsymbol{b}_{i}$ and the observed covariates, we also assume that $y_{ij}$ is independent of $y_{ik}$ for $j\not=k$. The censoring time $C_{i}$ is assumed to be noninformative and independent of the true event time $T_{i}^{*}$.
\section{Estimation and inference}
Let $\boldsymbol{\beta}=(\boldsymbol{\beta}_{p}^{\rm T},\boldsymbol{\beta}_{\theta}^{\rm T})^{\rm T}$, and $\boldsymbol{\vartheta}_{l}=(\boldsymbol{\beta}^{\rm T},\boldsymbol{\tau}^{\rm T},\boldsymbol{\zeta}^{\rm T})^{\rm T}$ collect the parameters from the longitudinal submodel (\ref{E2})-(\ref{E3}) and the random-effect submodel (\ref{E6}). Let $\boldsymbol{\psi}=(\boldsymbol{\gamma}^{\rm T},\alpha_{1},\alpha_{2})^{\rm T}$, and $\boldsymbol{\vartheta}_{s}=(\boldsymbol{\psi}^{\rm T},\boldsymbol{\xi}^{\rm T})$ collect the parameters from the time-to-event submodel (\ref{E4})-(\ref{E5}). Let $\boldsymbol{\vartheta}=(\boldsymbol{\vartheta}_{l}^{\rm T},\boldsymbol{\vartheta}_{s}^{\rm T})^{\rm T}$ collect all the parameters from the full joint model (\ref{E2})-(\ref{E6}).  We will develop the TS, JE, and the HTS methods. These methods all involve intractable integrals and require the optimization of objective functions. Details for integral approximation and function optimization are deferred to Section \ref{supp:sec5} of the Supplementary Material.
\subsection{Two-stage method}\label{sec4.1}
 In the first stage, we estimate $\boldsymbol{\vartheta}_{l}$ by maximizing the following longitudinal log likelihood function
\begin{align}\label{E7}
\ell_{l}(\boldsymbol{\vartheta}_{l})=\sum_{i=1}^{n}\log \int_{\boldsymbol{b}_{i}}f(\boldsymbol{y}_{i}\mid \boldsymbol{b}_{i};\boldsymbol{\beta})f(\boldsymbol{b}_{i};\boldsymbol{\tau},\boldsymbol{\zeta})d\boldsymbol{b}_{i},
\end{align}
where $f(\boldsymbol{y}_{i}\mid \boldsymbol{b}_{i};\boldsymbol{\beta})$ and $f(\boldsymbol{b}_{i};\boldsymbol{\tau},\boldsymbol{\zeta})$ denote the conditional probability mass function of $\boldsymbol{y}_{i}$ given $\boldsymbol{b}_{i}$ and the density function of $\boldsymbol{b}_{i}$, respectively. For brevity, their explicit expressions are deferred to Section \ref{supp:sec4} of the Supplementary Material.

The two-stage estimator $\hat{\boldsymbol{\vartheta}}_{l,TS}$ of $\boldsymbol{\vartheta}_{l}$ is defined as
\begin{align}\label{E8}
\boldsymbol{\hat{\vartheta}}_{l,TS}=\arg\max_{\boldsymbol{\vartheta}_{l}} \ell_{l}(\boldsymbol{\vartheta}_{l}).
\end{align}
Given the estimator $\hat{\boldsymbol{\vartheta}}_{l,TS}=(\hat{\boldsymbol{\beta}}_{TS}^{\rm T},\hat{\boldsymbol{\tau}}_{TS}^{\rm T},\hat{\boldsymbol{\zeta}}_{TS}^{\rm T})^{\rm T}$, the random-effect $\boldsymbol{b}_{i}$ can be predicted by its posterior expectation given the longitudinal observation $\boldsymbol{y}_{i}$, $\hat{\boldsymbol{b}}_{i}=(\boldsymbol{\hat{b}}_{pi}^{\rm T},\boldsymbol{\hat{b}}_{\theta i}^{\rm T})^{\rm T}=E(\boldsymbol{b}_{i}\mid \boldsymbol{y}_{i})$, evaluated at $\hat{\boldsymbol{\vartheta}}_{l,TS}$.

In the second stage, we estimate  $\boldsymbol{\psi}$ by maximizing the log partial likelihood function.\citep{cox1972regression} This function is given by
\begin{align}\label{E10}
p\ell(\boldsymbol{\psi})=\sum_{i=1}^{n}\delta_{i}\log\left[\frac{\exp\{\boldsymbol{w}_{i}^{\rm T}\boldsymbol{\gamma}+\alpha_{1}\hat{\eta}_{i}(T_{i})+\alpha_{2}\hat{\pi}_{i}(T_{i})\}}{\sum_{j\in R_{i}}\exp\{\boldsymbol{w}_{j}^{\rm T}\boldsymbol{\gamma}+\alpha_{1}\hat{\eta}_{j}(T_{i})+\alpha_{2}\hat{\pi}_{j}(T_{i})\}}\right],
\end{align}
where $R_{i}=\{j:1\leq j\leq n, T_{j}\geq T_{i}\}$ is the risk set for the $i$th individual, $\hat{\eta}_{i}(T_{i})=\boldsymbol{x}_{pi}^{\rm T}(T_{i})\hat{\boldsymbol{\beta}}_{p,TS}+\boldsymbol{z}_{pi}^{\rm T}(T_{i})\boldsymbol{\hat{b}}_{pi}$ and $\hat{\pi}_{i}(T_{i})=x_{\theta i }^{\rm T}(T_{i})\hat{\boldsymbol{\beta}}_{\theta,TS}+z_{\theta i }^{\rm T}(T_{i})\boldsymbol{\hat{b}}_{\theta i }$ are the estimated linear predictors based on $\hat{\boldsymbol{\vartheta}}_{l,TS}$ and $\hat{\boldsymbol{b}}_{i}$. The second-stage estimator $\hat{\boldsymbol{\psi}}_{TS}$ of $\boldsymbol{\psi}$ is defined as
\begin{align}\label{E11}
    \hat{\boldsymbol{\psi}}_{TS}=\arg\max_{\boldsymbol{\psi}}p\ell(\boldsymbol{\psi}).
\end{align}
And the TS estimator of $(\boldsymbol{\vartheta}_{l}^{\rm T},\boldsymbol{\psi}^{\rm T})^{\rm T}$ is defined as $(\hat{\boldsymbol{\vartheta}}_{l,TS}^{\rm T},\hat{\boldsymbol{\psi}}_{TS}^{\rm T})^{\rm T}$. The covariances of $\hat{\boldsymbol{\vartheta}}_{l,TS}$ and $\hat{\boldsymbol{\psi}}_{TS}$ are estimated as the inverse negative Hessians of $\ell_{l}(\boldsymbol{\vartheta}_{l})$ and $p\ell(\boldsymbol{\psi})$, evaluated at $\hat{\boldsymbol{\vartheta}}_{l,TS}$ and $\hat{\boldsymbol{\psi}}_{TS}$, respectively. The standard errors for the estimators $\hat{\boldsymbol{\vartheta}}_{l,TS}$ and $\hat{\boldsymbol{\psi}}_{TS}$, as well as the confidence intervals for the parameters $\boldsymbol{\vartheta}_{l}$ and $\boldsymbol{\psi}$, can be calculated accordingly.

The TS method does not estimate the parameter $\boldsymbol{\xi}$ for the baseline hazard function $h_{0}(t;\boldsymbol{\xi})$ in (\ref{E5}). Although a numerical integral is needed for calculating $\hat{\boldsymbol{\vartheta}}_{l,TS}$ in (\ref{E8}), evaluating $p\ell(\boldsymbol{\psi})$ in (\ref{E10}) and its derivatives does not involve any integral. Therefore, $\hat{\boldsymbol{\psi}}_{TS}$ can be calculated efficiently.
\subsection{Joint estimation method}
We develop the JE method to obtain consistent and asymptotically efficient parameter estimates when the model assumptions are correctly specified. Under the joint model (\ref{E2})-(\ref{E6}), the log joint likelihood function for longitudinal and time-to-event data is given by
\begin{align}\label{E12}
    \ell_{J}(\boldsymbol{\vartheta})=\sum_{i=1}^{n}\log \int_{\boldsymbol{b}_{i}}f(\boldsymbol{y}_{i}\mid \boldsymbol{b}_{i};\boldsymbol{\beta})f(T_{i},\delta_{i}\mid \boldsymbol{b}_{i};\boldsymbol{\beta},\boldsymbol{\vartheta}_{s})f(\boldsymbol{b}_{i};\boldsymbol{\tau},\boldsymbol{\zeta})d\boldsymbol{b}_{i}
\end{align}
where $f(T_{i},\delta_{i}\mid \boldsymbol{b}_{i};\boldsymbol{\beta},\boldsymbol{\vartheta}_{s})$ is the conditional likelihood function of the time-to-event outcome $(T_{i},\delta_{i})$ given the random-effect vector $\boldsymbol{b}_{i}$, with its explicit expression deferred to Section \ref{supp:sec4} of the Supplementary Material. The JE estimator $\hat{\boldsymbol{\vartheta}}_{J}=(\hat{\boldsymbol{\vartheta}}_{l,J}^{\rm T},\hat{\boldsymbol{\vartheta}}_{s,J}^{\rm T})^{\rm T}$ of $\boldsymbol{\vartheta}=(\boldsymbol{\vartheta}_{l}^{\rm T},\boldsymbol{\vartheta}_{s}^{\rm T})^{\rm T}$ is then defined as
\begin{align}\label{E13}
    \hat{\boldsymbol{\vartheta}}_{J}=\arg\max_{\boldsymbol{\vartheta}}\ell_{J}(\boldsymbol{\vartheta}).
\end{align}
The covariance of $\hat{\boldsymbol{\vartheta}}_{J}$ is estimated as the inverse empirical Fisher information of $\ell_{J}(\boldsymbol{\vartheta})$, evaluated at $\hat{\boldsymbol{\vartheta}}_{J}$. In Section \ref{supp:sec6} of the
Supplementary Material, we establish the consistency and asymptotic normality of $\hat{\boldsymbol{\vartheta}}_{J}$. The standard errors for $\hat{\boldsymbol{\vartheta}}_{J}$ and the confidence intervals for $\boldsymbol{\vartheta}$ can be calculated accordingly.

The JE method is generally more computationally expensive than the TS and HTS methods introduced in Section \ref{sec4.3}, as the JE method simultaneously estimates all the model parameters, while the TS and HTS methods separately estimate $\boldsymbol{\vartheta}_{l}$ and $\boldsymbol{\vartheta}_{s}$ in different stages.

\subsection{Hybrid two-stage method}\label{sec4.3}
The HTS method is grounded in the observation that the longitudinal conditional likelihood $f(\boldsymbol{y}_{i}\mid \boldsymbol{b}_{i};\boldsymbol{\beta})$ becomes the dominant part in the joint likelihood function for the $i$th individual,  as $n_{i}\to\infty$. Consequently, previous studies have observed that, for a fixed sample size $n$ and sufficiently large $n_{\min}=\min_{1\leq i\leq n}\{n_{i}\}$, the time-to-event submodel is of minimal importance in estimating $\boldsymbol{\vartheta}_{l}$, and the longitudinal estimator $\hat{\boldsymbol{\vartheta}}_{l,TS}$ in (\ref{E8}) is close to the joint estimator $\hat{\boldsymbol{\vartheta}}_{l,J}$ in (\ref{E13}). \citep{rizopoulos2008shared,alvares2023two} This motivates us to consider $\hat{\boldsymbol{\vartheta}}_{l,TS}$ as a good approximation of the joint maximizer when the number of per-subject measurements is sufficiently large, and motivates us to estimate the time-to-event parameter $\boldsymbol{\vartheta}_{s}$ by
\begin{align}\label{E14}
    \hat{\boldsymbol{\vartheta}}_{s,HTS}=\arg\max_{\boldsymbol{\vartheta}_{s}}\ell_{J}(\hat{\boldsymbol{\vartheta}}_{l,TS},\boldsymbol{\vartheta}_{s}).
\end{align}
The HTS estimator $\hat{\boldsymbol{\vartheta}}_{HTS}$ of $\boldsymbol{\vartheta}$ is defined as $\hat{\boldsymbol{\vartheta}}_{HTS}=(\hat{\boldsymbol{\vartheta}}_{l,TS}^{\rm T},\hat{\boldsymbol{\vartheta}}_{s,HTS}^{\rm T})^{\rm T}$. The covariance of $\hat{\boldsymbol{\vartheta}}_{s,HTS}$ is computed as the inverse empirical Fisher information of $\ell_{J}(\hat{\boldsymbol{\vartheta}}_{l,TS},\boldsymbol{\vartheta}_{s})$ with respect to $\boldsymbol{\vartheta}_{s}$, evaluated at $\hat{\boldsymbol{\vartheta}}_{s,HTS}$. The standard errors for $\hat{\boldsymbol{\vartheta}}_{s,HTS}$ and confidence intervals for $\boldsymbol{\vartheta}_{s}$ can be calculated accordingly.

Unlike the TS method, which directly plugs the predicted random effects $\hat{\boldsymbol{b}}_{i}$ into the partial likelihood (\ref{E10}), the HTS method preserves the joint likelihood structure (\ref{E13}) without this substitution, utilizing more information from the longitudinal data when estimating $\boldsymbol{\vartheta}_{s}$. Consequently, the HTS method generally provides a better estimator of $\boldsymbol{\vartheta}_{s}$ than the TS method. Since the HTS method requires evaluating intractable integrals, it is computationally more demanding than the TS method. However, because HTS optimizes a lower-dimensional parameter space, it remains significantly faster than the JE method. The good performance of the HTS method requires a sufficiently large $n_{\min}$, a condition that often does not hold in practice (e.g., the OCTO-Twin dataset has at most 5 per-subject longitudinal measurements). Nevertheless, the HTS method remains valuable because it typically provides better initial values for the JE method than the TS method, offering researchers a computationally efficient assessment of the model estimates. Overall, HTS serves as a practical balance between the speed of TS and the accuracy of JE.
\subsection{Ridge Regression Method}\label{sec4.4}
As illustrated in Figure \ref{f1} of Section \ref{sec2}, the OCTO-Twin data exhibit a high censoring rate and sparse dementia onset times near the right tail of the follow-up. These features negatively affect the estimation stability of the time-to-event parameter estimators. The high censoring rate and the sparse event times may also limit the information available to stably estimate $\alpha_{1}$ and $\alpha_{2}$ in (\ref{E4}), often rendering true non-zero parameters statistically insignificant.

A standard remedy for such estimation instability is ridge regression, which imposes an $L_{2}$ penalty on the parameters to stabilize their estimates, at the expense of introducing bias in them.\citep{hoerl1970ridge} In (\ref{E4}), the regression parameters $\alpha_{1}$ and $\alpha_{2}$ capture the effects of $\eta_{i}(t)$ and $\pi_{i}(t)$. Because $\eta_{i}(t)$ and $\pi_{i}(t)$ depend on unobserved random effect $\boldsymbol{b}_{i}$, their parameters $\alpha_{1}$ and $\alpha_{2}$ are inherently more challenging to estimate than $\boldsymbol{\gamma}$, which corresponds to the directly observed covariates $\boldsymbol{w}_{i}$. To improve estimation stability for the JE method, we therefore apply an $L_{2}$ penalty to $\alpha_{1}$, $\alpha_{2}$ and $\xi$, while leaving $\boldsymbol\gamma$ unpenalized.

In Section \ref{supp:sec6} of the Supplementary Material, we establish that the asymptotic distribution of the $L_{2}$-penalized JE estimator is a normal distribution with a mean shift relying on the true values of the parameters. Since we do not know these true values in real applications, we employ a bootstrap approach to compute the standard errors and confidence intervals for making inferences. Full details of the ridge regression implementation are also provided in Section \ref{supp:sec3} of the Supplementary Material.

\subsection{Inference for random-effect covariance}\label{sec4.5}
Although the random-effect covariance $\boldsymbol{D}$ is estimated via the unconstrained parameters $\boldsymbol{\zeta}$ and $\boldsymbol{\tau}$ in (\ref{E6}), conducting statistical inference directly on the standard deviations and correlations is far more meaningful. These components offer clear practical interpretations. Specifically, the $j$th standard deviation, $\sigma_{j}$, dictates the heterogeneity of random effects $b_{ij}$ of different individuals. Furthermore, the correlation $r_{jk}$ between $b_{ij}$ and $b_{ik}$ often carries clinical relevance, such as capturing the relationship between the mean marker trajectory and IIV, as illustrated in Section \ref{sec5}. Accordingly, this subsection details the inferential procedures for these covariance components.

Across the TS, HTS, and JE methods, the $j$th random-effect standard deviation is estimated as $\hat{\sigma}_{j}=\exp(\hat{\zeta}_{j})$. Using the delta method, its standard error is simply $\exp(\hat{\zeta}_{j})\text{se}(\hat{\zeta}_{j})$, allowing us to construct confidence intervals accordingly, where $\text{se}(\hat{\zeta}_{j})$ denotes the standard error of $\hat{\zeta}_{j}$. In contrast, because each correlation $r_{jk}$ depends on all components of $\boldsymbol{\tau}$, applying the delta method is analytically intractable even though we know the estimators of $\boldsymbol{\tau}$ and the corresponding standard errors.\citep{archakov2021new} We therefore employ a model-based bootstrap approach based on the asymptotic distribution of $\hat{\boldsymbol{\tau}}$. Specifically, we generate $B=100$ replicates from $N(\hat{\boldsymbol{\tau}},\text{cov}(\hat{\boldsymbol{\tau}}))$, where $\text{cov}(\hat{\boldsymbol{\tau}})$ denotes the covariance estimator of $\hat{\boldsymbol{\tau}}$. For each replicate, we reconstruct the correlation matrix via the matrix exponential. The $(j,k)$th element of the reconstructed correlation matrix is exactly a replicate of $r_{jk}$. The standard error of $\hat{r}_{jk}$ is then estimated by the empirical standard deviation of the $B$ replicates of $\hat{r}_{jk}$, and its $(1-\kappa)$ confidence interval is constructed using the $\kappa/2$ and $(1-\kappa/2)$ empirical quantiles of the $B$ replicates of $\hat{r}_{jk}$.

For the $L_{2}$-penalized JE method presented in Section \ref{sec4.4}, we employ the standard bootstrap approach to
compute the standard errors and confidence intervals of $\hat{\sigma}_{j}$ and $\hat{r}_{jk}$. More details can be found in Section \ref{supp:sec3} of the Supplementary Material.

\section{OCTO-Twin analysis}\label{sec5}
Section \ref{sec2} details the OCTO-Twin dataset. Our objective is to evaluate whether IIV in MMSE is associated with the time to dementia. To select an appropriate joint model, we apply a two-stage procedure. In the first stage, we evaluate eight candidate longitudinal submodels, selecting the optimal one, denoted as $M_{l}$, by minimizing the Bayesian Information Criterion (BIC) constructed using the longitudinal likelihood.\citep{schwarz1978estimating} In the second stage, given the selected longitudinal submodel $M_{l}$, we evaluate three candidate time-to-event submodels. The optimal time-to-event model, $M_{s}$, is chosen by minimizing the BIC constructed using the joint likelihood with the longitudinal submodel fixed as $M_{l}$. Note that the choice of $K$, the number of intervals for the piecewise constant baseline hazard function $h_{0}(t;\boldsymbol{\xi})$ in (\ref{E5}), is required to specify the time-to-event submodel. Details for the model selection results are deferred to Section \ref{supp:sec1.1} of the Supplementary Material. For the $i$th individual, we ultimately select the following joint model,
\begin{align}
\log\frac{p_{i}(t)}{1-p_{i}(t)}&=\beta_{p0}+\beta_{p1}sex_{i}+\beta_{p2}edu_{i}+\beta_{p3}age_{i}+\beta_{p4}t+b_{pi0}+b_{pi1}t,\label{EOCTO1}\\ \log\theta_{i}(t)&=\beta_{\theta 0}+\beta_{\theta 1}t+b_{\theta i0},\label{EOCTO2}\\
h_{i}(t)&=h_{0}(t)\exp[gene_{i}\gamma_{1}+\alpha_{1}\{\boldsymbol{x}_{pi}^{\rm T}(t)\boldsymbol{\beta}_{p}+b_{p i 0}+b_{p i1}t\}+\alpha_{2}\{\boldsymbol{x}_{\theta i }^{\rm T}(t)\boldsymbol{\beta}_{\theta}+b_{\theta i 0}\}],\label{EOCTO3}\\ h_{0}(t)&=\sum_{k=1}^{3}\exp(\xi_{k})I(u_{k-1}\leq t<u_{k}),\label{EOCTO4}\\
b_{i}&\sim N(\mathbf{0}_{3},\boldsymbol{D}),\ \ \boldsymbol{D}=\boldsymbol{S}\boldsymbol{R}\boldsymbol{S},\ \ \boldsymbol{S}=\text{diag}\{\sigma_{1},\sigma_{2},\sigma_{3}\},\ \ \boldsymbol{R}=(r_{jk})_{3\times 3},\label{EOCTO5}
\end{align}
where $sex_{i}$ is a binary indicator for females, $edu_{i}$ denotes the years of education, $age_{i}$ is the baseline age, and $gene_{i}$ denotes the number of APOE-$\epsilon$4 alleles for the $i$th individual. The covariates are defined as $\boldsymbol{x}_{pi}(t)=(1,sex_{i},edu_{i},age_{i},t)^{\rm T}$ and $\boldsymbol{x}_{\theta i}(t)=(1,t)^{\rm T}$. The joint model incorporates a random intercept and slope for the probability parameter $p_{i}(t)$, alongside a random intercept for the dispersion parameter $\theta_{i}(t)$. The piecewise constant baseline hazard $h_{0}(t)$ is specified with $K=3$ intervals.

In the time-to-event submodel (\ref{EOCTO3}), we retain $gene_{i}$ as the sole baseline covariate, excluding $sex_{i}$, $edu_{i}$ and $age_{i}$. This parsimonious specification is driven by model interpretability and previous
  research that found no clear evidence of associations between these
  demographic variables and the hazard of dementia onset.
  \citep{watermeyer2021cognitive} As supporting evidence, in Section \ref{supp:sec1.2} of the Supplementary Material,
  we fit a standard Cox model containing $gene_i$, $sex_i$, $edu_i$,
  and $age_i$ as baseline covariates. None of the coefficients of
  $sex_i$, $edu_i$, and $age_i$ is statistically
  significant. These findings are
  consistent with those of the previous study.\citep{watermeyer2021cognitive} In Section \ref{supp:sec1.2} of the Supplementary Material, we present an expanded joint model including $gene_{i}$, $sex_{i}$, $edu_{i}$ and $age_{i}$ as baseline covariates in the time-to-event submodel, and discuss the difficulty in interpreting the associations between $(sex_{i},edu_{i},age_{i})$ and time to dementia onset.

Table \ref{tr1} summarizes the parameter estimates with their confidence intervals at a confidence level of $0.95$ for the proposed joint model. While Table \ref{tr1} presents the estimates for the random-effect parameters $\boldsymbol{\tau}$ and $\boldsymbol{\zeta}$ in (\ref{E6}), direct inference on the standard deviations of random effects and correlations between random effects offers greater clinical interpretability. Accordingly, Table \ref{tr2} reports estimates for these standard deviations and correlations alongside their confidence intervals. In Table \ref{tr1} and Table \ref{tr2}, the TS and HTS methods share the  estimator $\hat{\boldsymbol{\vartheta}}_{l,TS}$ in (\ref{E8}) for the longitudinal and random-effect parameters $\boldsymbol{\vartheta}_{l}=(\boldsymbol{\beta}^{\rm T},\boldsymbol{\tau}^{\rm T},\boldsymbol{\zeta}^{\rm T})$.
\begin{table}[!htbp]
  \footnotesize
  \centering
  \caption{Parameter estimates with 95\% confidence intervals for the OCTO-Twin data. TS: two-stage method; HTS: hybrid two-stage method; JE: joint estimation method; PJE: $L_{2}$-penalized JE method; Est: estimate; CI: confidence interval. Definitions of parameters can be found in (\ref{EOCTO1})-(\ref{EOCTO5}).}
  \label{tr1}
  \begin{tabular}{@{}lcccc@{}}
  \toprule
  & \multicolumn{1}{c}{TS} & \multicolumn{1}{c}{HTS} & \multicolumn{1}{c}{JE} & \multicolumn{1}{c}{PJE} \\
  Parameter & Est\;[95\% CI] & Est\;[95\% CI] & Est\;[95\% CI] & Est\;[95\% CI] \\
  \midrule
  \multicolumn{5}{@{}l}{\textbf{Longitudinal submodel}} \\[2pt]
  $\beta_{p0}$    & 10.527\;[\phantom{-}7.833,\;\phantom{-}13.221] & 10.527\;[\phantom{-}7.833,\;\phantom{-}13.221] & 10.183\;[\phantom{-}7.445,\;\phantom{-}12.921] &
  10.537\;[\phantom{-}7.920,\;\phantom{-}12.629] \\
  $\beta_{p1}$       & \phantom{-}0.250\;[\phantom{-}0.067,\;\phantom{-}0.432] & \phantom{-}0.250\;[\phantom{-}0.067,\;\phantom{-}0.432] &
  \phantom{-}0.268\;[\phantom{-}0.081,\;\phantom{-}0.455] & \phantom{-}0.235\;[\phantom{-}0.116,\;\phantom{-}0.439] \\
  $\beta_{p2}$    & \phantom{-}0.128\;[\phantom{-}0.088,\;\phantom{-}0.168] & \phantom{-}0.128\;[\phantom{-}0.088,\;\phantom{-}0.168] &
  \phantom{-}0.128\;[\phantom{-}0.087,\;\phantom{-}0.169] & \phantom{-}0.130\;[\phantom{-}0.096,\;\phantom{-}0.176] \\
  $\beta_{p3}$          & -0.109\;[-0.141,\;-0.077] & -0.109\;[-0.141,\;-0.077] & -0.105\;[-0.138,\;-0.072] & -0.109\;[-0.133,\;-0.079] \\
  $\beta_{p4}$         & -0.108\;[-0.132,\;-0.085] & -0.108\;[-0.132,\;-0.085] & -0.118\;[-0.142,\;-0.094] & -0.120\;[-0.145,\;-0.099] \\[2pt]
  $\beta_{\theta 0}$    & -6.365\;[-7.915,\;-4.815] & -6.365\;[-7.915,\;-4.815] & -6.580\;[-8.144,\;-5.016] & -6.199\;[-7.396,\;-5.613] \\
  $\beta_{\theta 1}$         & \phantom{-}0.237\;[\phantom{-}0.070,\;\phantom{-}0.404] & \phantom{-}0.237\;[\phantom{-}0.070,\;\phantom{-}0.404] &
  \phantom{-}0.273\;[\phantom{-}0.099,\;\phantom{-}0.447] & \phantom{-}0.272\;[\phantom{-}0.152,\;\phantom{-}0.390] \\[2pt]
  \multicolumn{5}{@{}l}{\textbf{Random-effect submodel}} \\[2pt]
  $\tau_{1}$  & -0.305\;[-0.585,\;-0.025] & -0.305\;[-0.585,\;-0.025] & -0.230\;[-0.530,\;\phantom{-}0.070] & -0.264\;[-0.525,\;\phantom{-}0.136] \\
  $\tau_{2}$  & -0.624\;[-0.920,\;-0.328] & -0.624\;[-0.920,\;-0.328] & -0.509\;[-0.811,\;-0.207] & -0.786\;[-1.428,\;-0.427] \\
  $\tau_{3}$ & -0.647\;[-1.200,\;-0.094] & -0.647\;[-1.200,\;-0.094] & -0.719\;[-1.325,\;-0.113] & -0.573\;[-2.668,\;-0.188] \\[2pt]

  $\zeta_{1}$  & -0.075\;[-0.185,\;\phantom{-}0.035] & -0.075\;[-0.185,\;\phantom{-}0.035] & -0.058\;[-0.164,\;\phantom{-}0.048] &
  -0.055\;[-0.140,\;\phantom{-}0.047] \\
  $\zeta_{2}$       & -1.987\;[-2.205,\;-1.769] & -1.987\;[-2.205,\;-1.769] & -1.995\;[-2.220,\;-1.770] & -1.992\;[-2.351,\;-1.819] \\
  $\zeta_{3}$     & \phantom{-}0.861\;[\phantom{-}0.426,\;\phantom{-}1.296] & \phantom{-}0.861\;[\phantom{-}0.426,\;\phantom{-}1.296] &
  \phantom{-}0.857\;[\phantom{-}0.416,\;\phantom{-}1.298] & \phantom{-}0.814\;[\phantom{-}0.632,\;\phantom{-}1.081] \\
  \midrule
  \multicolumn{5}{@{}l}{\textbf{time-to-event submodel}} \\[2pt]
  $\gamma_{1}$ & \phantom{-}0.369\;[\phantom{-}0.022,\;\phantom{-}0.715] & \phantom{-}0.389\;[-0.017,\;\phantom{-}0.795] &
  \phantom{-}0.380\;[\phantom{-}0.020,\;\phantom{-}0.740] & \phantom{-}0.361\;[\phantom{-}0.038,\;\phantom{-}0.733] \\
  $\alpha_1$ & -0.859\;[-1.127,\;-0.591] & -0.845\;[-1.170,\;-0.520] & -0.941\;[-1.304,\;-0.577] & -0.626\;[-1.013,\;-0.112] \\
  $\alpha_2$ & -0.034\;[-0.196,\;\phantom{-}0.128] & -0.022\;[-0.249,\;\phantom{-}0.205] & -0.094\;[-0.377,\;\phantom{-}0.188] &
  \phantom{-}0.249\;[\phantom{-}0.041,\;\phantom{-}0.563] \\[2pt]

  $\xi_1$ & \textemdash & -1.787\;[-2.675,\;-0.899] & -2.048\;[-3.303,\;-0.793] & -0.861\;[-1.316,\;-0.317] \\
  $\xi_2$ & \textemdash & -1.646\;[-2.467,\;-0.825] & -1.876\;[-2.985,\;-0.767] & -0.784\;[-1.379,\;-0.204] \\
  $\xi_3$ & \textemdash & -2.438\;[-3.153,\;-1.723] & -2.630\;[-3.553,\;-1.707] & -1.658\;[-2.050,\;-0.898] \\
  \bottomrule
  \end{tabular}
  \end{table}
\begin{table}[!htbp]
  \centering
  \caption{Parameter Estimates with 95\% confidence intervals for covariance parameters of random effect in OCTO-Twin analysis. TS: two-stage method; HTS: hybrid two-stage method; JE: joint estimation method; PJE: $L_{2}$-penalized JE method; Est: estimate; CI: confidence interval.}
  \footnotesize
  \label{tr2}
  \begin{tabular}{@{}lccc@{}}
  \toprule
  & \multicolumn{1}{c}{TS/HTS} & \multicolumn{1}{c}{JE} & \multicolumn{1}{c}{PJE} \\
  Parameter & Est\;[95\% CI] & Est\;[95\% CI] & Est\;[95\% CI] \\
  \midrule
  \multicolumn{4}{@{}l}{\textbf{Random-effect standard deviations}} \\[2pt]
  $\sigma_{1}$ & 0.927\;[0.831,\;1.032] & 0.944\;[0.847,\;1.051] & 0.947\;[0.870,\;1.048] \\
  $\sigma_{2}$      & 0.137\;[0.110,\;0.170] & 0.136\;[0.115,\;0.163] & 0.136\;[0.095,\;0.162] \\
  $\sigma_{3}$  & 2.365\;[1.568,\;3.660] & 2.357\;[1.634,\;3.367] & 2.256\;[1.882,\;2.949] \\[2pt]
  \multicolumn{4}{@{}l}{\textbf{Random-effect correlations}} \\[2pt]
  $r_{12}$ & -0.117\;[-0.352,\;\phantom{-}0.112] & -0.063\;[-0.254,\;\phantom{-}0.130] & -0.062\;[-0.302,\;\phantom{-}0.317] \\
  $r_{13}$ & {-0.466}\;[{-0.646},\;{-0.248}] & {-0.389}\;[{-0.573},\;{-0.178}] &
  {-0.592}\;[{-0.753},\;{-0.311}] \\
  $r_{23}$ & {-0.486}\;[{-0.764},\;{-0.010}] & {-0.565}\;[{-0.781},\;{-0.226}] &
  {-0.422}\;[{-0.843},\;{-0.178}] \\
  \bottomrule
  \end{tabular}
\end{table}

We first look at parameters from the longitudinal submodel  (\ref{E2})–(\ref{E3}). As shown in Table \ref{tr1}, the TS, HTS, JE, and $L_{2}$-penalized JE methods yield highly consistent inferences for the longitudinal submodel. For the probability parameter $p_{i}(t)$, which is proportional to the mean marker trajectory, all examined covariates show statistically significant effects. Being female and having more years of education  are positively associated with higher MMSE scores $(\beta_{p1},\beta_{p2}>0)$. Conversely, older baseline age and the passage of time exert negative effects, reflecting a general cognitive decline in the OCTO-Twin cohort $(\beta_{p3},\beta_{p4}<0)$. Interestingly, the time coefficient $\beta_{\theta 1}$ in the model of dispersion parameter $\theta_{i}(t)$, which quantifies the IIV in MMSE scores, is significantly positive, indicating that the IIV increases over time.

We next pay attention to the parameters from the random-effect covariance submodel (\ref{E6}). As shown in Table \ref{tr2}, the standard deviation $\sigma_{3}$ for the random effect $b_{\theta i0}$ exhibits the largest value and the widest confidence interval among the three random effects $b_{pi0}$, $b_{pi1}$, and $b_{\theta i0}$. This suggests substantial heterogeneity in $b_{\theta i0}$, which in turn reflects a high level of baseline heterogeneity in the IIV of the MMSE. Beyond these variance components, the correlation structure reveals two key clinical insights. First, a significant negative correlation $(r_{13}<0)$ between the random intercepts $b_{pi0}$ in the probability parameter model (\ref{EOCTO1}) and $b_{\theta i0}$ in the dispersion parameter model (\ref{EOCTO2}) suggests that individuals with lower baseline MMSE scores tend to exhibit greater baseline IIV. Second, $b_{\theta i0}$ is also negatively correlated $(r_{23}<0)$ with the random slope $b_{pi1}$ in the probability parameter model, indicating that higher baseline IIV is associated with a more rapid cognitive decline.

Regarding the time-to-event submodel (\ref{E4})–(\ref{E5}), notably, only the $L_{2}$-penalized JE method yields a statistically significant estimate for $\alpha_{2}$, the parameter capturing the association between IIV and event time. For the TS, HTS and JE methods, the association parameter $\alpha_{2}$ is not significant. Due to limited information driven by the OCTO-Twin cohort's high censoring rate and sparse event times, as shown in Figure \ref{f1}, the JE estimator of $\alpha_2$ is likely to be unstable and have a large variance. To stabilize the JE estimator of $\alpha_2$, we apply an $L_2$ penalty, as discussed in Subsection \ref{sec4.4}. Specifically, the $L_{2}$-penalized JE estimator of $\alpha_{2}$ yields a smaller estimated variance 0.018 and a narrower 95\% confidence interval [0.041, 0.563], compared to the JE method with an estimated variance 0.021 and a confidence interval [-0.377, 0.188].

More interestingly, we observe that the $L_2$ penalty induces a sign reversal in $\alpha_2$. Typically, the $L_{2}$ penalty shrinks the parameter estimators towards zero, as we observed for the estimators of $\alpha_{1}$, $\xi_{1}$, $\xi_{2}$, and $\xi_{3}$ in Table \ref{tr1}.\cite{hoerl1970ridge} To investigate the mechanism behind the sign reversal in $\alpha_2$, we conduct simulation studies mimicking the OCTO-Twin analysis in Section \ref{sec6}, and we find that the sign reversal in $\alpha_2$ can be attributed to the strong correlations among the parameter estimators. Specifically, in the OCTO-Twin data analysis, the estimated correlations between the estimator of $\alpha_{2}$ and those of $\alpha_{1}$, $\xi_{1}$, $\xi_{2}$, and $\xi_{3}$ are all larger than 0.8. Because of these high correlations, the shrinkage of $\alpha_{1}$, $\xi_{1}$, $\xi_{2}$, and $\xi_{3}$ from negative values towards zero induces a shift in the estimate of $\alpha_{2}$, pushing it positive and further away from zero. A similar phenomenon is also observed in our simulation results detailed in Section \ref{sec6}.

Since the $L_2$-penalized JE estimator of $\alpha_2$ is pushed to be further away from zero, it typically has higher power (the probability of rejecting the null hypothesis that the parameter is zero). Our simulation studies show that the $L_{2}$-penalized JE method outperforms the standard JE approach by yielding a more reliable estimator for a nonzero $\alpha_{2}$. Specifically, it achieves a smaller variance, maintains an acceptable bias, and produces confidence intervals with coverage probabilities close to the nominal level. Crucially, $L_{2}$-penalized JE estimator of $\alpha_{2}$ exhibits substantially greater statistical power. Furthermore, under the null hypothesis where the true value of $\alpha_{2}$ is zero, the $L_{2}$-penalized estimator in simulations controls the Type I error near the nominal 0.05 significance level. These results support the finite-sample performance of PJE in simulation studies mimicking the OCTO-Twin analysis. For the OCTO-Twin analysis, the significance of positive $\alpha_{2}$ based on the $L_{2}$-penalized JE method indicates that higher IIV in MMSE scores is significantly associated with an elevated hazard of dementia, which is consistent with existing findings in cognitive science \citep{gamaldo2012variability,kochan2017intraindividual,watermeyer2021cognitive,parker2024modeling}.

Table \ref{tr1} also shows that all the estimation methods consistently yield statistically significant estimates for $\alpha_{1}$, which captures the association between the mean marker trajectory and the event time. Except for the HTS method, all the methods yield statistically significant estimates for $\gamma_{1}$ of the covariate $gene_{i}$. Regardless of whether we use the JE method or the $L_{2}$-penalized method for inference, the significant positive coefficient $\gamma_{1}$ confirms that APOE-$\epsilon$4 carriers face an elevated hazard of dementia. Conversely, the negative association parameter $\alpha_{1}$ demonstrates that a higher MMSE mean trajectory is strongly protective against dementia onset.

\begin{figure}[!htbp]
    \centering
    \includegraphics[width=14cm,height=4cm]{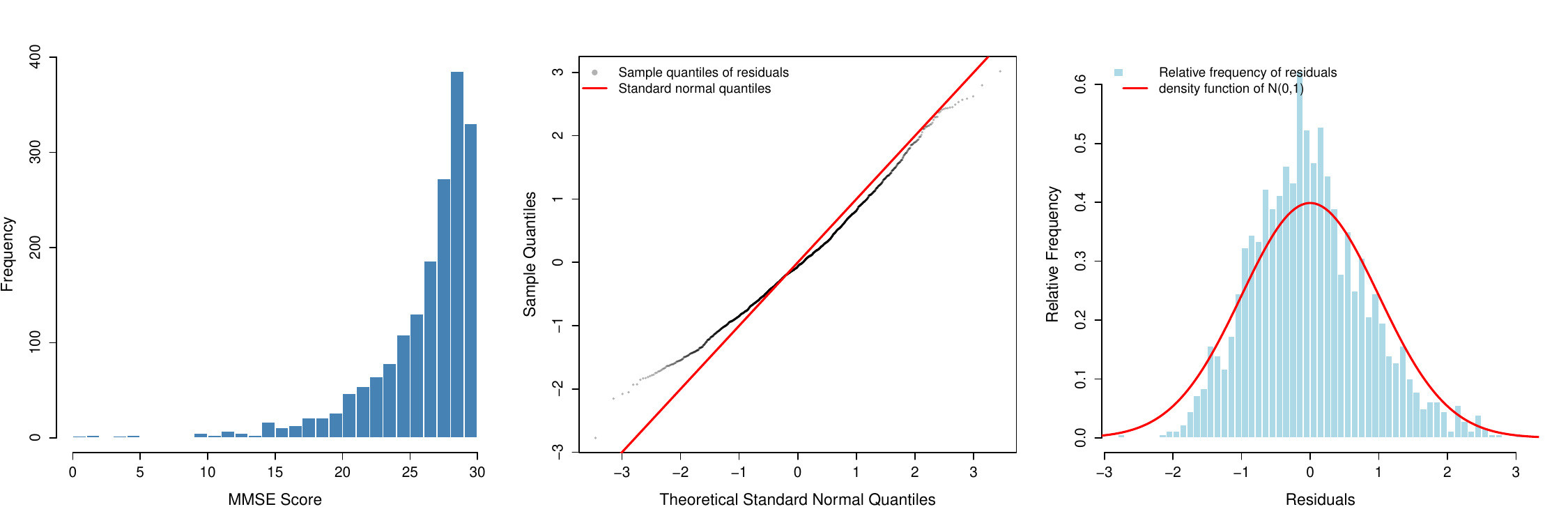}
    \caption{Left: distribution of MMSE scores from the OCTO-Twin study. Middle: Q-Q plot of Dunn-Smyth randomized quantile residuals. Right: Distribution of Dunn-Smyth randomized quantile residuals.}
    \label{f3}
\end{figure}

To make a diagnostic assessment for the beta-binomial distribution assumption for MMSE, we assess its goodness-of-fit using Dunn-Smyth randomized quantile residuals, a standard diagnostic tool for discrete data like MMSE. \cite{dunn1996randomized} Details for calculating these residuals can be found in Section \ref{supp:sec1.3} of the Supplementary Material. The main results of goodness of fit are shown in Figure \ref{f3}.

The Q-Q plot (Figure \ref{f3}, middle panel) shows that the Dunn-Smyth quantiles align closely with the theoretical standard normal quantiles across the vast majority of the data range (approximately between -1.5 and 2.5), indicating an excellent fit for most observations under the beta-binomial distribution. Some deviations exist in the extreme left and right tails. In the left tail, sample quantiles fall above theoretical expectations. This aligns with the clinical distribution of the MMSE scores shown in the left panel of Figure \ref{f3}. Extremely low scores smaller than 15 are rare and largely confined to a small dementia subset (126 of 586 individuals). Consequently, the dataset lacks sufficient information to perfectly fit the
extremely low MMSE scores. Conversely, in the right tail, sample quantiles slightly fall below theoretical expectations, suggesting that the fitted beta-binomial distribution slightly overestimates the probability of extremely high scores. The right panel of Figure \ref{f3} shows that the residuals exhibit a symmetric, bell-shaped distribution that closely approximates the standard normal distribution. Overall, the beta-binomial distribution provides a good fit for the vast majority of the MMSE scores.

\section{Simulation Studies}\label{sec6}
\subsection{Simulation scenarios}
Our simulation study comprises three scenarios. Scenario 1 is designed to mimic the OCTO-Twin analysis, aiming to evaluate the performance of the proposed estimation methods when there is a positive association between IIV and event time ($\alpha_{2}>0$). Scenario 2 adopts the same setting as Scenario 1 but assumes a null association to assess the behavior of the $L_{2}$-penalized JE estimator of $\alpha_{2}$ under the null hypothesis $\alpha_{2} = 0$. Scenario 3 investigates the HTS method when each individual has a larger number of longitudinal measurements compared to Scenario 1, a setting where we expect the HTS method to perform better. Due to space constraints, this section mainly focuses on Scenario 1. Results for Scenarios 2 and 3 are summarized in Subsection \ref{sec6.4} and detailed in Section \ref{supp:sec2} of the Supplementary Material.
\subsection{Simulation design for Scenario 1}
The data are generated from the following joint model that mimics the OCTO-Twin analysis,
\begin{align}
    \log\frac{p_{i}(t)}{1-p_{i}(t)}&=\beta_{p0}+\beta_{p1}x_{pi1}+\beta_{p2}x_{pi2}+\beta_{p3}x_{pi3}+\beta_{p4}t+b_{pi0}+b_{pi1}t,\label{ESimulation1} \\ \log\theta_{i}(t)&=\beta_{\theta 0}+\beta_{\theta 1}t+b_{\theta i0},\label{ESimulation2}\\
    h_{i}(t)&=h_{0}(t;\xi)\exp[ w_{i1}\gamma_{1}+\alpha_{1}\{x_{p i}^{\rm T}(t)\beta_{p}+b_{p i 0}+b_{p i1}t\}+\alpha_{2}\{x_{\theta i }^{\rm T}(t)\beta_{\theta}+b_{\theta i 0}\}],\label{ESimulation3}\\ h_{0}(t;\xi)&=\sum_{k=1}^{3}\exp(\xi_{k})I(u_{k-1}\leq t<u_{k}),\label{ESimulation4}\\
    b_{i}&\sim N(\mathbf{0}_{3},\boldsymbol{D}),\ \ \boldsymbol{D}=\boldsymbol{S}\boldsymbol{R}\boldsymbol{S},\ \ \boldsymbol{S}=\text{diag}\{\sigma_{1},\sigma_{2},\sigma_{3}\},\ \ \boldsymbol{R}=(r_{jk})_{3\times 3}.\label{ESimulation5}
\end{align}
Here, $x_{pi1}$ is a Bernoulli random variable with mean $0.65$ to mimic the baseline covariate $sex_{i}$, $(x_{pi2},x_{pi3})$ follows a bivariate normal distribution with mean $(7.230,83.380)$, variance $(5.570,9.797)$ and covariance $-0.517$ to mimic the baseline covariate $(edu_{i},age_{i})$, $w_{i1}$ is a discrete random variable taking values at $0$, $1$ and $2$ with probability $0.8$, $0.18$, $0.02$, respectively, to mimic the baseline covariate $gene_{i}$. The cut points in (\ref{ESimulation4}) are set as $u_{0}=0$, $u_{1}=2.137$, $u_{2}= 4.380$ and $u_{3}=15.910$ to match the quantiles of observed dementia onset times in the OCTO-Twin analysis. Longitudinal measurements are taken at 0, 1.067, 2.076, 4.068 and 8.044, and occur prior to the event time. These times correspond to the average of measurement times across individuals for waves 1–5 in the OCTO-Twin analysis. The true parameter values are set as the estimates obtained via the $L_{2}$-penalized JE method in the OCTO-Twin analysis. For each individual, the censoring time is the minimum of the administrative censoring time 15.91, as in the OCTO-Twin analysis, and an exponential variable with rate 0.15, yielding an overall censoring rate of approximately 0.8. The generated longitudinal data are unbalanced, and the average number of longitudinal measurements across all individuals is approximately equal to $3$. We consider the same sample size $n=586$ as that for the OCTO-Twin analysis.

We compare the performance of the TS, HTS, JE and $L_{2}$-penalized JE methods. All the simulation results are based on 200 Monte Carlo replications. Table \ref{t3} summarizes the overall performance metrics for each parameter estimator, including the average parameter estimate (Est), the empirical 95\% confidence interval (Empirical CI), the average estimated 95\% confidence interval (Average CI), and the 95\% coverage probability (CP). For the penalized parameters $\alpha_{1}$, $\alpha_{2}$, $\xi_{1}$, $\xi_{2}$, and $\xi_{3}$, Table \ref{t4} further details the variances and power (the probability of rejecting the null hypothesis that the parameter is zero) for the JE and $L_{2}$-penalized JE methods.  Finally, Table \ref{t5} shows the computational times required by each estimation method.
\begin{table}[htbp]
    \footnotesize
    \centering
    \setlength{\tabcolsep}{2pt}
    \renewcommand{\arraystretch}{0.98}
    \caption{Simulation results mimicking the OCTO-Twin analysis based on 200 replications in Scenario 1. Est: average parameter estimate; Empirical CI: empirical 95\% confidence interval; Average CI: the average estimated 95\% confidence interval (Average CI); CP: coverage probability. Definitions of parameters can be found in (\ref{ESimulation1}) to (\ref{ESimulation5}).}
    \label{t3}
    \resizebox{\textwidth}{!}{%
    \begin{tabular}{@{}lr*{2}{rccc}@{}}
      \toprule
      Parameter & True value
        & \multicolumn{4}{c}{TS}
        & \multicolumn{4}{c}{HTS} \\
      \cmidrule(lr){3-6}\cmidrule(lr){7-10}
      & & Est. & Empirical CI & Average CI & CP
        & Est. & Empirical CI & Average CI & CP \\
      \midrule

      \multicolumn{10}{@{}l}{\textbf{Longitudinal submodel}} \\
      $\beta_{p0}$ & $10.537$
        & $10.576$ & $[8.538,\,12.705]$ & $[8.258,\,12.895]$ & $0.970$
        & $10.576$ & $[8.538,\,12.705]$ & $[8.258,\,12.895]$ & $0.970$ \\
      $\beta_{p1}$ & $0.235$
        & $0.233$ & $[0.046,\,0.389]$ & $[0.056,\,0.410]$ & $0.945$
        & $0.233$ & $[0.046,\,0.389]$ & $[0.056,\,0.410]$ & $0.945$ \\
      $\beta_{p2}$ & $0.130$
        & $0.128$ & $[0.087,\,0.160]$ & $[0.092,\,0.165]$ & $0.915$
        & $0.128$ & $[0.087,\,0.160]$ & $[0.092,\,0.165]$ & $0.915$ \\
      $\beta_{p3}$ & $-0.109$
        & $-0.109$ & $[-0.135,\,-0.086]$ & $[-0.137,\,-0.082]$ & $0.970$
        & $-0.109$ & $[-0.135,\,-0.086]$ & $[-0.137,\,-0.082]$ & $0.970$ \\
      $\beta_{p4}$ & $-0.120$
        & $-0.101$ & $[-0.129,\,-0.077]$ & $[-0.128,\,-0.074]$ & $0.730$
        & $-0.101$ & $[-0.129,\,-0.077]$ & $[-0.128,\,-0.074]$ & $0.730$ \\
      $\beta_{\theta 0}$ & $-6.199$
        & $-6.130$ & $[-7.549,\,-5.162]$ & $[-7.343,\,-4.917]$ & $0.910$
        & $-6.130$ & $[-7.549,\,-5.162]$ & $[-7.343,\,-4.917]$ & $0.910$ \\
      $\beta_{\theta 1}$ & $0.272$
        & $0.205$ & $[-0.004,\,0.352]$ & $[0.020,\,0.390]$ & $0.950$
        & $0.205$ & $[-0.004,\,0.352]$ & $[0.020,\,0.390]$ & $0.950$ \\

      \multicolumn{10}{@{}l}{\textbf{Random-effect submodel}} \\
      $\tau_1$ & $-0.264$
        & $-0.317$ & $[-0.675,\,0.034]$ & $[-0.658,\,0.025]$ & $0.950$
        & $-0.317$ & $[-0.675,\,0.034]$ & $[-0.658,\,0.025]$ & $0.950$ \\
      $\tau_2$ & $-0.786$
        & $-0.854$ & $[-1.363,\,-0.497]$ & $[-1.343,\,-0.365]$ & $0.965$
        & $-0.854$ & $[-1.363,\,-0.497]$ & $[-1.343,\,-0.365]$ & $0.965$ \\
      $\tau_3$ & $-0.573$
        & $-0.436$ & $[-1.241,\,0.222]$ & $[-1.120,\,0.249]$ & $0.830$
        & $-0.436$ & $[-1.241,\,0.222]$ & $[-1.120,\,0.249]$ & $0.830$ \\
      $\zeta_1$ & $-0.055$
        & $-0.054$ & $[-0.149,\,0.033]$ & $[-0.150,\,0.042]$ & $0.960$
        & $-0.054$ & $[-0.149,\,0.033]$ & $[-0.150,\,0.042]$ & $0.960$ \\
      $\zeta_2$ & $-1.992$
        & $-2.069$ & $[-2.287,\,-1.764]$ & $[-2.331,\,-1.807]$ & $0.950$
        & $-2.069$ & $[-2.287,\,-1.764]$ & $[-2.331,\,-1.807]$ & $0.950$ \\
      $\zeta_3$ & $0.814$
        & $0.757$ & $[0.399,\,1.079]$ & $[0.410,\,1.104]$ & $0.935$
        & $0.757$ & $[0.399,\,1.079]$ & $[0.410,\,1.104]$ & $0.935$ \\

      \multicolumn{10}{@{}l}{\textbf{Time-to-event submodel}} \\
      $\gamma_1$ & $0.361$
        & $0.339$ & $[0.037,\,0.710]$ & $[-0.019,\,0.697]$ & $0.950$
        & $0.363$ & $[0.039,\,0.747]$ & $[-0.036,\,0.761]$ & $0.980$ \\
      $\alpha_1$ & $-0.626$
        & $-0.530$ & $[-0.777,\,-0.317]$ & $[-0.768,\,-0.292]$ & $0.805$
        & $-0.632$ & $[-0.943,\,-0.349]$ & $[-0.901,\,-0.364]$ & $0.960$ \\
      $\alpha_2$ & $0.249$
        & $0.173$ & $[0.006,\,0.382]$ & $[0.002,\,0.344]$ & $0.830$
        & $0.225$ & $[0.009,\,0.492]$ & $[0.011,\,0.439]$ & $0.945$ \\
      $\xi_1$ & $-0.861$
        & -- & -- & -- & --
        & $-1.003$ & $[-1.641,\,-0.218]$ & $[-1.806,\,-0.200]$ & $0.945$ \\
      $\xi_2$ & $-0.784$
        & -- & -- & -- & --
        & $-0.830$ & $[-1.496,\,0.037]$ & $[-1.632,\,-0.029]$ & $0.970$ \\
      $\xi_3$ & $-1.658$
        & -- & -- & -- & --
        & $-1.567$ & $[-2.352,\,-0.792]$ & $[-2.316,\,-0.818]$ & $0.965$ \\
      \bottomrule
    \end{tabular}%
  }

  \resizebox{\textwidth}{!}{%
    \begin{tabular}{@{}lr*{2}{rccc}@{}}
      Parameter & True value
        & \multicolumn{4}{c}{JE}
        & \multicolumn{4}{c}{PJE} \\
      \cmidrule(lr){3-6}\cmidrule(lr){7-10}
      & & Est. & Empirical CI & Average CI & CP
        & Est. & Empirical CI & Average CI & CP \\
      \midrule

      \multicolumn{10}{@{}l}{\textbf{Longitudinal submodel}} \\
      $\beta_{p0}$ & $10.537$
        & $10.573$ & $[8.548,\,12.726]$ & $[8.252,\,12.895]$ & $0.970$
        & $10.566$ & $[8.534,\,12.721]$ & $[8.177,\,12.921]$ & $0.950$ \\
      $\beta_{p1}$ & $0.235$
        & $0.233$ & $[0.048,\,0.395]$ & $[0.055,\,0.411]$ & $0.945$
        & $0.233$ & $[0.047,\,0.394]$ & $[0.053,\,0.408]$ & $0.950$ \\
      $\beta_{p2}$ & $0.130$
        & $0.128$ & $[0.089,\,0.162]$ & $[0.092,\,0.164]$ & $0.925$
        & $0.128$ & $[0.088,\,0.161]$ & $[0.091,\,0.164]$ & $0.915$ \\
      $\beta_{p3}$ & $-0.109$
        & $-0.109$ & $[-0.135,\,-0.085]$ & $[-0.143,\,-0.076]$ & $0.970$
        & $-0.109$ & $[-0.135,\,-0.085]$ & $[-0.137,\,-0.081]$ & $0.940$ \\
      $\beta_{p4}$ & $-0.120$
        & $-0.119$ & $[-0.150,\,-0.094]$ & $[-0.147,\,-0.091]$ & $0.960$
        & $-0.119$ & $[-0.150,\,-0.093]$ & $[-0.142,\,-0.086]$ & $0.930$ \\
      $\beta_{\theta 0}$ & $-6.199$
        & $-6.211$ & $[-7.541,\,-5.293]$ & $[-7.401,\,-5.021]$ & $0.940$
        & $-6.152$ & $[-7.461,\,-5.231]$ & $[-8.724,\,-5.291]$ & $0.925$ \\
      $\beta_{\theta 1}$ & $0.272$
        & $0.300$ & $[0.134,\,0.442]$ & $[0.143,\,0.457]$ & $0.950$
        & $0.293$ & $[0.131,\,0.433]$ & $[0.073,\,0.450]$ & $0.960$ \\

      \multicolumn{10}{@{}l}{\textbf{Random-effect submodel}} \\
      $\tau_1$ & $-0.264$
        & $-0.302$ & $[-0.549,\,0.012]$ & $[-0.632,\,0.029]$ & $0.960$
        & $-0.258$ & $[-0.511,\,0.013]$ & $[-0.734,\,0.130]$ & $0.975$ \\
      $\tau_2$ & $-0.786$
        & $-0.837$ & $[-1.192,\,-0.470]$ & $[-1.246,\,-0.428]$ & $0.950$
        & $-0.780$ & $[-1.124,\,-0.465]$ & $[-1.574,\,-0.398]$ & $0.970$ \\
      $\tau_3$ & $-0.573$
        & $-0.562$ & $[-1.212,\,-0.026]$ & $[-1.227,\,0.103]$ & $0.950$
        & $-0.471$ & $[-1.025,\,0.023]$ & $[-1.411,\,0.261]$ & $0.940$ \\
      $\zeta_1$ & $-0.055$
        & $-0.057$ & $[-0.142,\,0.032]$ & $[-0.153,\,0.039]$ & $0.965$
        & $-0.058$ & $[-0.143,\,0.030]$ & $[-0.151,\,0.041]$ & $0.950$ \\
      $\zeta_2$ & $-1.992$
        & $-2.083$ & $[-2.306,\,-1.778]$ & $[-2.341,\,-1.825]$ & $0.950$
        & $-2.043$ & $[-2.304,\,-1.776]$ & $[-2.354,\,-1.755]$ & $0.965$ \\
      $\zeta_3$ & $0.814$
        & $0.795$ & $[0.461,\,1.112]$ & $[0.462,\,1.129]$ & $0.970$
        & $0.785$ & $[0.451,\,1.104]$ & $[0.498,\,1.278]$ & $0.925$ \\

      \multicolumn{10}{@{}l}{\textbf{Time-to-event submodel}} \\
      $\gamma_1$ & $0.361$
        & $0.379$ & $[0.057,\,0.771]$ & $[-0.041,\,0.799]$ & $0.970$
        & $0.371$ & $[0.045,\,0.775]$ & $[-0.043,\,0.791]$ & $0.950$ \\
      $\alpha_1$ & $-0.626$
        & $-0.624$ & $[-0.950,\,-0.300]$ & $[-0.929,\,-0.319]$ & $0.960$
        & $-0.605$ & $[-0.895,\,-0.290]$ & $[-0.916,\,-0.236]$ & $0.950$ \\
      $\alpha_2$ & $0.249$
        & $0.293$ & $[0.072,\,0.651]$ & $[0.042,\,0.543]$ & $0.950$
        & $0.339$ & $[0.151,\,0.630]$ & $[0.104,\,0.625]$ & $0.945$ \\
      $\xi_1$ & $-0.861$
        & $-0.754$ & $[-1.525,\,0.195]$ & $[-1.623,\,0.115]$ & $0.950$
        & $-0.591$ & $[-1.279,\,0.201]$ & $[-1.389,\,0.120]$ & $0.945$ \\
      $\xi_2$ & $-0.784$
        & $-0.645$ & $[-1.357,\,0.376]$ & $[-1.503,\,0.214]$ & $0.980$
        & $-0.483$ & $[-1.110,\,0.350]$ & $[-1.430,\,0.217]$ & $0.945$ \\
      $\xi_3$ & $-1.658$
        & $-1.563$ & $[-2.172,\,-0.779]$ & $[-2.347,\,-0.779]$ & $0.980$
        & $-1.405$ & $[-1.929,\,-0.702]$ & $[-1.919,\,-0.342]$ & $0.790$ \\
      \bottomrule
    \end{tabular}%
  }
  \end{table}
\subsection{Simulation results for Scenario 1}
Table \ref{t3} reveals several key findings. First, the TS method yields biased estimators for $\beta_{p4}$, $\tau_{3}$, $\alpha_{1}$, and $\alpha_{2}$, with CPs falling well below the nominal level of 0.95. This underperformance is expected, as the TS approach fails to account for informative dropout in the longitudinal data. The HTS method improves upon the TS approach by achieving CPs closer to the nominal level for $\alpha_{1}$ and $\alpha_{2}$, while performing similarly to TS for the remaining parameters. The longitudinal and random-effect parameter estimates are the same for TS and HTS because both methods share the same parameter estimator $\hat{\boldsymbol{\vartheta}}_{l,TS}$. In contrast, the JE method delivers approximately unbiased estimates with CPs close to the 0.95 nominal level across all parameters. Under the $L_{2}$-penalized JE method, the estimators for the unpenalized parameters perform similarly to those in the standard JE method. As anticipated, the $L_{2}$ penalty introduces inherent shrinkage bias, resulting in a biased estimator for $\xi_{3}$ with a CP below 0.95. However, the CPs for $\alpha_{1}$, $\alpha_{2}$, $\xi_{1}$, and $\xi_{2}$ remain close to the 0.95 nominal level. This demonstrates that the induced shrinkage biases for these parameters only have acceptable effects on the validity of their 95\% confidence intervals, ensuring reliable statistical inference. Finally, the Average CIs basically align with the empirical CIs and provide a reasonable approximation to the empirical CIs in our simulation setting.
\begin{table}[htbp]
  \footnotesize
  \centering
  \caption{Empirical variances (Var) and empirical powers (Power) for the joint estimation (JE) and $L_{2}$-penalized JE (PJE) estimators in Scenario 1. The power is calculated as the proportion of replicate-specific 95\% confidence intervals that exclude zero. Definitions of parameters can be found in (\ref{ESimulation1}) to (\ref{ESimulation5})}
  \label{t4}
   \begin{tabular}{@{}lcccc@{}}
        \toprule
        Parameter
          & \multicolumn{2}{c}{JE}
          & \multicolumn{2}{c}{PJE} \\
        \cmidrule(lr){2-3}\cmidrule(lr){4-5}
          & Var.
          & Power
          & Var.
          & Power \\
        \midrule

        \multicolumn{5}{@{}l}{\textbf{Time-to-event submodel}} \\

        $\alpha_{1}$
          & $0.029$ & $0.965$
          & $0.027$ & $0.894$ \\

        $\alpha_{2}$
          & $0.019$ & $0.613$
          & $0.015$ & $0.887$ \\

        $\xi_{1}$
          & $0.203$ & $0.458$
          & $0.147$ & $0.401$ \\

        $\xi_{2}$
          & $0.199$ & $0.394$
          & $0.145$ & $0.310$ \\

        $\xi_{3}$
          & $0.146$ & $0.873$
          & $0.118$ & $0.768$ \\

        \bottomrule
      \end{tabular}
\end{table}
\begin{table}[!htbp]
    \centering
    \footnotesize
    \caption{Average computational times for different estimation methods to estimate model parameters in Scenario 1. TS: two-stage; HTS: hybrid two-stage; JE: joint estimation; PJE: $L_{2}$-penalized JE. Relative average time is reported for better visualization.}
\begin{tabular}{l r l}
    \toprule
    \textbf{Method} & \textbf{Average Time (s)} & \textbf{Relative Average Time} \\
    \midrule
    TS & \textbf{196} & \color{green!60!black}\rule{1.96cm}{6pt} \scriptsize (Fastest) \\
    \addlinespace[0.2em]
    HTS & 228 & \color{orange}\rule{2.28cm}{6pt} \\
    JE & \textbf{291} & \color{red!80}\rule{2.91cm}{6pt}\\
    \addlinespace[0.2em]
    PJE & 456 & \color{red!80}\rule{4.56cm}{6pt} \scriptsize (Slowest)\\
    \bottomrule
\end{tabular}
\label{t5}
\end{table}

As shown in Table \ref{t4}, the empirical variances of the $L_{2}$-penalized JE estimators are uniformly smaller than those of the standard JE estimators. This aligns with expectations, as the $L_{2}$ penalty in ridge regression typically reduces estimation variance. Regarding empirical power, the $L_{2}$ penalty reduces the power for $\alpha_{1}$, $\xi_{1}$, $\xi_{2}$, and $\xi_{3}$, but significantly improves it for $\alpha_{2}$. This divergence is consistent with the simulation results in Table \ref{t3} and the OCTO-Twin analysis in Table \ref{tr1}. Specifically, the shrinkage effect of the $L_{2}$ penalty drives the estimates of $\alpha_{1}$, $\xi_{1}$, $\xi_{2}$, and $\xi_{3}$ closer to zero, thereby decreasing their power. Conversely, the estimate for $\alpha_{2}$ is pushed further away from zero, which naturally increases its corresponding empirical power. This can be attributed to the strong correlations among the parameter estimators. Across all replicates, the correlation between the JE estimator of $\alpha_{2}$ and that of $\alpha_{1}$, obtained by estimated covariance, exceeds 0.5 in over 50\% of the replicates. Furthermore, the correlation between the JE estimator of $\alpha_{2}$ and the JE estimators of $\xi_{1}$, $\xi_{2}$, and $\xi_{3}$ is greater than 0.5 in more than 90\% of the replicates.

Finally, as shown in Table \ref{t5}, the TS method is the most computationally efficient for parameter estimation, whereas the  $L_{2}$-penalized JE method is the most intensive. It is important to note that Table \ref{t5} only reports the average time required to estimate the parameters, excluding the computation time for standard errors and confidence intervals. When accounting for standard errors and confidence intervals, the TS method typically remains the most efficient. The $L_{2}$-penalized JE method is still the most computationally demanding, as it relies on computationally heavy bootstrap resampling to obtain standard errors and confidence intervals. All the simulations were performed on a high-performance computing node equipped with a 40-core CPU and 40 GB RAM, managed through the SLURM system.
\subsection{Simulation results for Scenarios 2 and 3}\label{sec6.4}
Results from Scenario 2 demonstrate that when the true value of $\alpha_{2}$ is zero, the $L_{2}$-penalized JE estimator of $\alpha_{2}$ successfully maintains Type I error control near the nominal 0.05 significance level. Simulation results from Scenario 3 indicate that, given a larger number of longitudinal measurements per individual, the HTS estimators of $\beta_{p4}$ and $\tau_{3}$ have higher CPs and perform better than those in Scenario 1.
\section{Discussion}\label{sec7}
This paper develops a joint modeling framework to assess whether the intraindividual variability (IIV) in a bounded discrete longitudinal marker is associated with the event time. To estimate the model parameters, we propose and compare three approaches: the two-stage (TS), joint estimation (JE), and hybrid two-stage (HTS) methods. Our findings indicate that the HTS method offers greater computational efficiency than the JE method while yielding more accurate time-to-event parameter estimates than the TS method. The HTS method also provides good initial values for the JE method.

When applying the proposed framework to the OCTO-Twin dataset, we addressed the challenges posed by high censoring rates and sparse event times near the end of the follow-up period. Specifically, we incorporated a ridge regression approach—utilizing an $L_{2}$ penalty within the JE method to stabilize time-to-event parameter estimators. Clinically, we find that higher MMSE scores are associated with a lower hazard of dementia, whereas greater IIV in MMSE scores is associated with a significantly higher hazard under the $L_{2}$-penalized JE method. Furthermore, simulation studies evaluate the performance of the proposed estimation methods.

Several important directions remain for future research. First, to account for potential between-subject correlations, a frailty term could be incorporated into the proposed Cox model (\ref{E4}). \citep{balan2020tutorial} Second, extending the current time-to-event framework to accommodate competing risks represents another promising direction for future investigation. \citep{haller2013applying} Finally, beyond the MMSE, our framework naturally extends to other bounded, discrete cognitive measures like the Montreal Cognitive Assessment (MoCA). \citep{corral2024montreal} A compelling future direction is to jointly model the IIVs of multiple discrete markers to evaluate their associations with time-to-event outcomes.

\FloatBarrier
\section*{Statements and Declarations}
\addcontentsline{toc}{section}{Statements and Declarations}
\declaration{Ethical considerations}
The original OCTO-Twin study received ethical approval from the Ethics Committee at the Karolinska Institute in Stockholm (Dnr. 80:80, 84:61, 98-380 \& DHHS 4R37 AG  08861-09) and the Swedish Data Inspection Board (Dnr. 7254-95).

\declaration{Consent to participate}
Informed consent was obtained from participants in the original OCTO-Twin study. Written consent was not required at the time of the original data collection.

\declaration{Consent for publication}
Not applicable. No identifiable individual-level information is reported in this article.

\declaration{Declaration of conflicting interests}
The authors declare that they have no conflicts of interest.

\declaration{Funding}
Renwen Luo and Jianxin Pan were supported by the National Natural Science Foundation of China under Project No. 12271047, the Guangdong Provincial Key Laboratory of IRADS (2022B1212010006) and Guangdong and Hong Kong Universities ``1+1+1'' Joint Research Collaboration Scheme (2025A0505000010). Jessica K. Barrett and Brian D. M. Tom were supported through the United Kingdom Medical Research Council program theme funding (grant MC\_UU\_00040/02 -- Precision Medicine). Richard M. A. Parker was funded by UK Medical Research Council grants MC\_UU\_00032/2 and MR/N027485/1. The OCTO-Twin study was originally supported by the National Institute on Aging (Grant AG08861).

\declaration{Data availability}
The OCTO-Twin data used in this study are available to researchers upon request. Requests for access should be directed to the study contact listed on the official OCTO-Twin website: \url{https://www.gu.se/en/research/the-octo-twin-study-origins-of-variance-in-the-old-old}.

\declaration{Supplementary material}
\hyperref[supplement]{Sections S1--S6} follow the references.

\renewcommand{\bibsection}{\section*{References}\addcontentsline{toc}{section}{References}}

\clearpage
\thispagestyle{plain}
\fancyhead[R]{\small\itshape\color{ink}Supplementary material}
\setcounter{section}{0}
\setcounter{equation}{0}
\setcounter{table}{0}
\renewcommand{\thesection}{S\arabic{section}}
\renewcommand{\thetable}{S\arabic{table}}
\renewcommand{\theequation}{S\arabic{equation}}
\renewcommand{\theHsection}{supp.\arabic{section}}
\renewcommand{\theHtable}{supp.\arabic{table}}
\renewcommand{\theHequation}{supp.\arabic{equation}}
\pdfbookmark[0]{Supplementary material}{suppstart}
\phantomsection\label{supplement}
{\centering\fontsize{19}{22}\selectfont\bfseries\color{ink}Supplementary material\par}
\linespread{0.96}\selectfont
\section{Additional results for OCTO-Twin data analysis}\label{supp:sec1}
\subsection{Model selection procedure and results}\label{supp:sec1.1}
We use a two-stage model selection procedure to select an appropriate joint model for OCTO-Twin analysis. In the first stage, we consider the following candidate longitudinal models
\begin{align*}
M_{l,1}:
\log\frac{p_{i}(t)}{1-p_{i}(t)}&=\beta_{p0}+\beta_{p1}sex_{i}+\beta_{p2}edu_{i}+\beta_{p3}age_{i}+\beta_{p4}t+b_{pi0}+b_{pi1}t,\\
\log\theta_{i}(t)&=\beta_{\theta 0}+\beta_{\theta 1}sex_{i}+\beta_{\theta 2}edu_{i}+\beta_{\theta 3}age_{i}+\beta_{\theta 4}t+b_{\theta i0},\\
\boldsymbol{b}_{i}&\sim N(\mathbf{0}_{3},\boldsymbol{D}),\ \ \boldsymbol{D}=\boldsymbol{S}\boldsymbol{R}\boldsymbol{S},\ \ \boldsymbol{S}=\text{diag}\{\sigma_{p0},\sigma_{p1},\sigma_{\theta 0}\},\ \ \boldsymbol{R}=\boldsymbol{I}_{3},\\
M_{l,2}:\log\frac{p_{i}(t)}{1-p_{i}(t)}&=\beta_{p0}+\beta_{p1}sex_{i}+\beta_{p2}edu_{i}+\beta_{p3}age_{i}+\beta_{p4}t+b_{pi0}+b_{pi1}t,\\
\log\theta_{i}(t)&=\beta_{\theta 0}+\beta_{\theta 1}sex_{i}+\beta_{\theta 2}edu_{i}+\beta_{\theta 3}age_{i}+\beta_{\theta 4}t+b_{\theta i0}+b_{\theta i 1}t,\\
\boldsymbol{b}_{i}&\sim N(\mathbf{0}_{4},\boldsymbol{D}),\ \ \boldsymbol{D}=\boldsymbol{S}\boldsymbol{R}\boldsymbol{S},\ \ \boldsymbol{S}=\text{diag}\{\sigma_{p0},\sigma_{p1},\sigma_{\theta 0},\sigma_{\theta 1}\},\ \ \boldsymbol{R}=\boldsymbol{I}_{4},\\
M_{l,3}:\log\frac{p_{i}(t)}{1-p_{i}(t)}&=\beta_{p0}+\beta_{p1}sex_{i}+\beta_{p2}edu_{i}+\beta_{p3}age_{i}+\beta_{p4}t+b_{pi0}+b_{pi1}t,\\
\log\theta_{i}(t)&=\beta_{\theta 0}+\beta_{\theta 1}sex_{i}+\beta_{\theta 2}edu_{i}+\beta_{\theta 3}age_{i}+\beta_{\theta 4}t+b_{\theta i0},\\
\boldsymbol{b}_{i}&\sim N(\mathbf{0}_{3},\boldsymbol{D}),\ \ \boldsymbol{D}=\boldsymbol{S}\boldsymbol{R}\boldsymbol{S},\ \ \boldsymbol{S}=\text{diag}\{\sigma_{p0},\sigma_{p1},\sigma_{\theta 0}\},\ \ \boldsymbol{R}=(r_{jk})_{3\times 3},\\
M_{l,4}:\log\frac{p_{i}(t)}{1-p_{i}(t)}&=\beta_{p0}+\beta_{p1}sex_{i}+\beta_{p2}edu_{i}+\beta_{p3}age_{i}+\beta_{p4}t+b_{pi0}+b_{pi1}t,\\
\log\theta_{i}(t)&=\beta_{\theta 0}+\beta_{\theta 1}sex_{i}+\beta_{\theta 2}edu_{i}+\beta_{\theta 3}age_{i}+\beta_{\theta 4}t+b_{\theta i0}+b_{\theta i 1}t,\\
\boldsymbol{b}_{i}&\sim N(\mathbf{0}_{4},\boldsymbol{D}),\ \ \boldsymbol{D}=\boldsymbol{S}\boldsymbol{R}\boldsymbol{S},\ \ \boldsymbol{S}=\text{diag}\{\sigma_{p0},\sigma_{p1},\sigma_{\theta 0},\sigma_{\theta 1}\},\ \ \boldsymbol{R}=(r_{jk})_{4\times 4},\\
M_{l,5}:\log\frac{p_{i}(t)}{1-p_{i}(t)}&=\beta_{p0}+\beta_{p1}sex_{i}+\beta_{p2}edu_{i}+\beta_{p3}age_{i}+\beta_{p4}t+b_{pi0}+b_{pi1}t,\\
\log\theta_{i}(t)&=\beta_{\theta 0}+\beta_{\theta 1}t+b_{\theta i0},\\
\boldsymbol{b}_{i}&\sim N(\mathbf{0}_{3},\boldsymbol{D}),\ \ \boldsymbol{D}=\boldsymbol{S}\boldsymbol{R}\boldsymbol{S},\ \ \boldsymbol{S}=\text{diag}\{\sigma_{p0},\sigma_{p1},\sigma_{\theta 0}\},\ \ \boldsymbol{R}=\boldsymbol{I}_{3},\\
M_{l,6}: \log\frac{p_{i}(t)}{1-p_{i}(t)}&=\beta_{p0}+\beta_{p1}sex_{i}+\beta_{p2}edu_{i}+\beta_{p3}age_{i}+\beta_{p4}t+b_{pi0}+b_{pi1}t,\\
\log\theta_{i}(t)&=\beta_{\theta 0}+\beta_{\theta 1}t+b_{\theta i0}+b_{\theta i 1}t,\\
\boldsymbol{b}_{i}&\sim N(\mathbf{0}_{4},\boldsymbol{D}),\ \ \boldsymbol{D}=\boldsymbol{S}\boldsymbol{R}\boldsymbol{S},\ \ \boldsymbol{S}=\text{diag}\{\sigma_{p0},\sigma_{p1},\sigma_{\theta 0},\sigma_{\theta 1}\},\ \ \boldsymbol{R}=\boldsymbol{I}_{4},\\
M_{l,7}:\log\frac{p_{i}(t)}{1-p_{i}(t)}&=\beta_{p0}+\beta_{p1}sex_{i}+\beta_{p2}edu_{i}+\beta_{p3}age_{i}+\beta_{p4}t+b_{pi0}+b_{pi1}t,\\
\log\theta_{i}(t)&=\beta_{\theta 0}+\beta_{\theta 1}t+b_{\theta i0},\\
\boldsymbol{b}_{i}&\sim N(\mathbf{0}_{3},\boldsymbol{D}),\ \ \boldsymbol{D}=\boldsymbol{S}\boldsymbol{R}\boldsymbol{S},\ \ \boldsymbol{S}=\text{diag}\{\sigma_{p0},\sigma_{p1},\sigma_{\theta 0}\},\ \ \boldsymbol{R}=(r_{jk})_{3\times 3},\\
M_{l,8}:\log\frac{p_{i}(t)}{1-p_{i}(t)}&=\beta_{p0}+\beta_{p1}sex_{i}+\beta_{p2}edu_{i}+\beta_{p3}age_{i}+\beta_{p4}t+b_{pi0}+b_{pi1}t,\\
\log\theta_{i}(t)&=\beta_{\theta 0}+\beta_{\theta 1}t+b_{\theta i0}+b_{\theta i 1}t,\\
\boldsymbol{b}_{i}&\sim N(\mathbf{0}_{4},\boldsymbol{D}),\ \ \boldsymbol{D}=\boldsymbol{S}\boldsymbol{R}\boldsymbol{S},\ \ \boldsymbol{S}=\text{diag}\{\sigma_{p0},\sigma_{p1},\sigma_{\theta 0},\sigma_{\theta 1}\},\ \ \boldsymbol{R}=(r_{jk})_{4\times 4}.
\end{align*}
Here, $\boldsymbol{I}_{p}$ denotes the $p\times p$ identity matrix. In summary, all the candidate longitudinal models include the baseline covariates $(sex_{i},edu_{i},age_{i})$ in the model for the probability parameter $p_{i}(t)$, the first four candidate longitudinal models include the baseline covariates $(sex_{i},edu_{i},age_{i})$ in the model for the dispersion parameter $\theta_{i}(t)$; candidate longitudinal models $M_{l,3}$, $M_{l,4}$, $M_{l,7}$ and $M_{l,8}$ take the correlations between random effects into account, while candidate longitudinal models $M_{l,1}$, $M_{l,2}$, $M_{l,5}$ and $M_{l,6}$ assume that the random effects are independent.

Table \ref{supp:tr3} shows the BIC values for different longitudinal candidate models in the OCTO-Twin analysis. We observe that model $M_{l,7}$, which does not include the baseline covariate $(sex_{i},edu_{i},age_{i})$ in the model for the dispersion parameter $\theta_{i}(t)$ and takes the correlations between random effects into account, achieves the smallest BIC value.
\begin{table}[!htbp]
\centering
\caption{BIC values for different longitudinal candidate models in OCTO-Twin analysis. The smallest BIC value is highlighted in boldface.}
\label{supp:tr3}
\begin{tabular}{ccccc}
\hline
 & $M_{l,1}$ & $M_{l,2}$ & $M_{l,3}$ & $M_{l,4}$ \\ \cline{2-5}
BIC & 58.693 & 58.704 & 58.659 & 58.703 \\ \hline
 & $M_{l,5}$ & $M_{l,6}$ & $M_{l,7}$ & $M_{l,8}$ \\ \cline{2-5}
BIC & 58.664 & 58.675 & \textbf{58.632} & 58.675 \\ \hline
\end{tabular}
\end{table}

In the second stage, we consider the following candidate time-to-event models,
\begin{align*}
    M_{s,1}:h_{i}(t)&=h_{0}(t)\exp[gene_{i}\gamma_{1}+\alpha_{1}\{\boldsymbol{x}_{pi}^{\rm T}(t)\boldsymbol{\beta}_{p}+b_{p i 0}+b_{p i1}t\}+\alpha_{2}\{\boldsymbol{x}_{\theta i}^{\rm T}(t)\boldsymbol{\beta}_{\theta}+b_{\theta i 0}\}],\\ h_{0}(t)&=\sum_{k=1}^{2}\exp(\xi_{k})I(u_{k-1}\leq t<u_{k}),\\
    M_{s,2}:h_{i}(t)&=h_{0}(t)\exp[gene_{i}\gamma_{1}+\alpha_{1}\{\boldsymbol{x}_{pi}^{\rm T}(t)\boldsymbol{\beta}_{p}+b_{p i 0}+b_{p i1}t\}+\alpha_{2}\{\boldsymbol{x}_{\theta i}^{\rm T}(t)\boldsymbol{\beta}_{\theta}+b_{\theta i 0}\}],\\ h_{0}(t)&=\sum_{k=1}^{3}\exp(\xi_{k})I(u_{k-1}\leq t<u_{k}),\\
    M_{s,3}:h_{i}(t)&=h_{0}(t)\exp[gene_{i}\gamma_{1}+\alpha_{1}\{\boldsymbol{x}_{pi}^{\rm T}(t)\boldsymbol{\beta}_{p}+b_{p i 0}+b_{p i1}t\}+\alpha_{2}\{\boldsymbol{x}_{\theta i}^{\rm T}(t)\boldsymbol{\beta}_{\theta}+b_{\theta i 0}\}],\\ h_{0}(t)&=\sum_{k=1}^{4}\exp(\xi_{k})I(u_{k-1}\leq t<u_{k}).
\end{align*}

In Table \ref{supp:tr4}, we observe that model $M_{s,2}$, which adopts three intervals for the baseline hazard function $h_{0}(t)$, achieves the smallest BIC value. The BIC here is constructed based on the joint likelihood function with longitudinal and random effect parameters fixed as their estimates from maximizing the longitudinal likelihood. Therefore, we combine the longitudinal candidate model $M_{l,7}$ and the time-to-event candidate model $M_{s,2}$ to form the joint model used for the OCTO-Twin analysis.
\begin{table}[!htbp]
\centering
\caption{BIC values for different time-to-event candidate models in OCTO-Twin analysis. The smallest BIC value is highlighted in boldface.}
\label{supp:tr4}
\begin{tabular}{cccc}
\hline
 & $M_{s,1}$ & $M_{s,2}$ & $M_{s,3}$ \\ \cline{2-4}
BIC & 60.269 & \textbf{60.266} & 60.280 \\ \hline
\end{tabular}
\end{table}
\subsection{Including additional demographic covariates in the time-to-event submodel}\label{supp:sec1.2}
We first examined whether there is clear evidence that the demographic variables $(sex_i,edu_i,age_i)$ are associated with the hazard of dementia onset. \citep{watermeyer2021cognitive} We fitted the following Cox proportional hazards model containing baseline covariates only:
\begin{align}\label{supp:marginal-model}
    h_{i}(t)=h_{0}(t)\exp(gene_{i}\gamma_{1}+sex_{i}\gamma_{2}+edu_{i}\gamma_{3}+age_{i}\gamma_{4}),
\end{align}
As shown in Table~\ref{supp:tr5}, none of the estimated coefficients of $sex_i$, $edu_i$, and $age_i$ was statistically significant. Moreover, jointly adding these three variables provided no clear evidence of improved model fit relative to a Cox model with $gene_i$ as the only covariate (likelihood-ratio test: $\chi^2_3=3.263$, $p=0.353$). These results are consistent with the findings of the previous study. \citep{watermeyer2021cognitive}
\begin{table}[htbp]
  \centering
  \caption{Estimation results for Cox model with baseline covariates $(gene_{i},sex_{i},edu_{i},age_{i})$ in the OCTO-Twin data analysis. Est: estimate; CI: confidence interval}
  \label{supp:tr5}
  \begin{tabular}{lrrr}
  \toprule
  Parameter & Est & 95\% CI & $p$-value \\
  \midrule
  $\gamma_{1}$      & 0.482 & $( 0.1289,\  0.8349)$ & 0.008 \\
  $\gamma_{2}$    & -0.222 & $(-0.5885,\  0.1442)$ & 0.2346 \\
  $\gamma_{3}$ & -0.060 & $(-0.1464,\  0.0256)$ & 0.1688 \\
  $\gamma_{4}$       &  0.0072 & $(-0.0583,\  0.0728)$ & 0.8287 \\
  \bottomrule
  \end{tabular}
\end{table}

We next present an expanded joint model, including $gene_{i}$, $sex_{i}$, $edu_{i}$ and $age_{i}$ as baseline covariates in the time-to-event submodel, and discuss the difficulty in interpreting the associations between $(sex_{i},edu_{i},age_{i})$ and event times. Specifically, we consider the following joint model,
\begin{align}
\log\frac{p_{i}(t)}{1-p_{i}(t)}&=\beta_{p0}+\beta_{p1}sex_{i}+\beta_{p2}edu_{i}+\beta_{p3}age_{i}+\beta_{p4}t+b_{pi0}+b_{pi1}t,\label{supp:pmodel} \\ \log\theta_{i}(t)&=\beta_{\theta 0}+\beta_{\theta 1}t+b_{\theta i0},\notag\\
h_{i}(t)&=h_{0}(t)\exp[gene_{i}\gamma_{1}+sex_{i}\gamma_{2}+edu_{i}\gamma_{3}+age_{i}\gamma_{4}\notag\\
&\ \ \ \ \ \ \ \ \ \ \ \ \ +\alpha_{1}\{x_{pi}^{\rm T}(t)\beta_{p}+b_{p i 0}+b_{p i1}t\}+\alpha_{2}\{x_{\theta i }^{\rm T}(t)\beta_{\theta}+b_{\theta i 0}\}],\label{supp:conditional-model}\\ h_{0}(t)&=\sum_{k=1}^{3}\exp(\xi_{k})I(u_{k-1}\leq t<u_{k}),\notag\\
b_{i}&\sim N(\mathbf{0}_{3},\boldsymbol{D}),\ \ \boldsymbol{D}=\boldsymbol{S}\boldsymbol{R}\boldsymbol{S},\notag\ \ \boldsymbol{S}=\text{diag}\{\sigma_{p0},\sigma_{p1},\sigma_{\theta 0}\},\ \ \boldsymbol{R}=(r_{jk})_{3\times 3},\notag
\end{align}
In the time-to-event submodel (\ref{supp:conditional-model}), the baseline covariates $sex_{i}$, $edu_{i}$ and $age_{i}$ are incorporated through two distinct pathways. First, they enter indirectly via the probability parameter model (\ref{supp:pmodel}), influencing the time-to-event outcome through the linear predictor $x_{pi}^{\rm T}(t)\boldsymbol{\beta}_{p}+b_{pi0}+b_{pi1}t=\beta_{p0}+\beta_{p1}sex_{i}+\beta_{p2}edu_{i}+\beta_{p3}age_{i}+\beta_{p4}t+b_{pi0}+b_{pi1}t$. Second, they are included directly as baseline covariates in the time-to-event submodel (\ref{supp:conditional-model}). Consequently, the interpretation of their coefficients differs fundamentally from a standard Cox model (\ref{supp:marginal-model}). Taking $sex_{i}$ as an example, its combined contribution in the time-to-event submodel (\ref{supp:conditional-model}) is $\gamma_{2}+\alpha_{1}\beta_{p1}$. Therefore, $\gamma_{2}$ in the time-to-event submodel (\ref{supp:conditional-model})  represents the association between $sex_{i}$ and hazard of the dementia onset after accounting for the probability parameter $p_{i}(t)$ (and therefore, after accounting
 for the mean MMSE trajectory). This contrasts with the standard Cox model (\ref{supp:marginal-model}), where $\gamma_{2}$ captures the association between $sex_{i}$ and the hazard of dementia onset without accounting for the mean MMSE trajectory. Similarly, in the time-to-event submodel (\ref{supp:conditional-model}), $\gamma_{3}$ represents the association between $edu_{i}$ and the hazard of dementia onset after accounting for the mean MMSE trajectory, and $\gamma_{4}$ captures the association between $age_{i}$ and the hazard of dementia onset after accounting for the mean MMSE trajectory.

 The above discussions indicate that including $(sex_i,edu_i,age_i)$ as
 additional baseline covariates in the time-to-event submodel complicates the clinical
 interpretation of the association between these covariates and time to dementia onset. Consequently, our choice of the parsimonious
  time-to-event submodel in our main manuscript, with $gene_i$ as the only baseline covariate,
  should be viewed as a modeling decision motivated by its model parsimony and interpretability.

\subsection{Details for calculating the Dunn-Smyth randomized quantile residuals}\label{supp:sec1.3}
We now show how to calculate the Dunn-Smyth randomized quantile residuals. \citep{dunn1996randomized} For each longitudinal observation $y_{ij}$ from the beta-binomial distribution with probability parameter $p_{ij}$ and dispersion parameter $\theta_{ij}$, we first estimate $p_{ij}$ and $\theta_{ij}$ by
\begin{align*}
    \hat{p}_{ij}&=\exp\{\boldsymbol{x}_{pi}^{\rm T}(t_{ij})\hat{\boldsymbol{\beta}}_{p}+\boldsymbol{z}_{pi}^{\rm T}(t_{ij})\hat{\boldsymbol{b}}_{pi}\}/[1+\exp\{\boldsymbol{x}_{pi}^{\rm T}(t_{ij})\hat{\boldsymbol{\beta}}_{p}+\boldsymbol{z}_{pi}^{\rm T}(t_{ij})\hat{\boldsymbol{b}}_{pi}\}],\\
    \hat{\theta}_{ij}&=\exp\{\boldsymbol{x}_{\theta i}^{\rm T}(t_{ij})\hat{\boldsymbol{\beta}}_{\theta}+\boldsymbol{z}_{\theta i}^{\rm T}(t_{ij})\hat{\boldsymbol{b}}_{\theta i}\},
\end{align*}
where $\hat{\boldsymbol{\beta}}_{p}$ and $\hat{\boldsymbol{\beta}}_{\theta}$ are the $L_{2}$-penalized JE estimators of $\boldsymbol{\beta}_{p}$ and $\boldsymbol{\beta}_{\theta}$, respectively, and $\hat{\boldsymbol{b}}_{i}=(\hat{\boldsymbol{b}}_{pi}^{\rm T},\hat{\boldsymbol{b}}_{\theta i}^{\rm T})^{\rm T}$ is calculated as $\hat{\boldsymbol{b}}_{i}=E(\boldsymbol{b}_{i}\mid \boldsymbol{y}_{i},T_{i},\delta_{i})$, evaluated at the $L_{2}$-penalized JE estimator of $\boldsymbol{\vartheta}$. Then, we calculate the Dunn-Smyth randomized quantile residual for $y_{ij}$ through the following steps.
\par\medskip\noindent \textbf{Step 1}. Suppose that $\hat{y}_{ij}$ follows a beta-binomial distribution with the probability parameter $\hat{p}_{ij}$ and dispersion parameter $\hat{\theta}_{ij}$. Calculate the probabilities $F(y_{ij})= \Pr(\hat{y}_{ij} \leq y_{ij} \mid \hat{p}_{ij}, \hat{\theta}_{ij})$ and $F(y_{ij} - 1) = \Pr(\hat{y}_{ij} \leq y_{ij} - 1 \mid \hat{p}_{ij}, \hat{\theta}_{ij})$.
\par\medskip\noindent \textbf{Step 2}. Draw a random variable $u_{ij}$ uniformly distributed on the interval $\big[F(y_{ij} - 1),\; F(y_{ij})\big]$.
\par\medskip\noindent \textbf{Step 3}. Transform the uniform random variable $u_{ij}$ to a normally distributed variable $r_{ij} = \Phi^{-1}(u_{ij})$, where $\Phi$ denotes the cumulative distribution function of the standard normal distribution. Then $r_{ij}$ is the Dunn-Smyth randomized quantile residual for $y_{ij}$.

\section{Additional simulation results}\label{supp:sec2}
\subsection{Additional simulation results for Scenario 2}\label{supp:sec2.1}
Scenario 2 uses the same setting as Scenario 1 but assumes a null association to assess the behavior of the $L_{2}$-penalized JE estimator of $\alpha_{2}$ under the null hypothesis $\alpha_{2} = 0$. Compared to Scenario 1, the generated survival times become shorter, leading to a reduction in the follow-up period and decreasing the number of longitudinal measurements. Specifically, the average number of longitudinal measurements per individual in Scenario 2 is around 2.8, rather than 3 in Scenario 1. The proportion of individuals with only 1–2 measurements increased from 33\% to 43\%, while the number of those who completed all five measurements decreased by approximately 38\%. The average follow-up duration also dropped from 4.991 years to 3.818 years. These mean that the information needed to efficiently estimate the correlations between the random effects and to efficiently estimate $\tau_{1}$, $\tau_{2}$, and $\tau_{3}$ is reduced and limited.

Simulation results in Scenario 2 are shown in Table \ref{supp:t4}. The main finding is that, when the true value of $\alpha_{2}$ is zero, the $L_{2}$-penalized JE estimator of $\alpha_{2}$ successfully maintains Type I error control near the nominal 0.05 significance level, showing that the $L_{2}$-penalized JE estimator of $\alpha_{2}$ has correct Type I error control in Scenario 2. Additionally, we find that estimators of $\tau_{1}$, $\tau_{2}$ and $\tau_{3}$ in Scenario 2 have poor performance in the sense that they are biased, have low CPs, and wide CIs. This is expected and is due to the fact that the information needed to efficiently estimate $\tau_{1}$, $\tau_{2}$, and $\tau_{3}$ is limited in Scenario 2. Since the main focus is whether the $L_2$-penalized JE estimator of $\alpha_2$ has correct Type I error control, we regard the poor performance of the estimators for $\tau_1$, $\tau_2$ and $\tau_3$ as acceptable.
\begin{table}[htbp]
  \footnotesize\setlength{\tabcolsep}{3.7pt}\renewcommand{\arraystretch}{0.95}
  \centering
  \caption{Simulation results for Scenario 2 based on 200 replications. TS: two-stage method; HTS: hybrid two-stage method; JE: joint estimation method; PJE: $L_{2}$-penalized JE method; Est: average parameter estimate; Empirical CI: empirical 95\% confidence interval; Average CI: the average estimated 95\% confidence interval; CP: coverage probability. Definitions of parameters can be found in (\ref{ESimulation1}) to (\ref{ESimulation5}) in our main manuscript.}
  \resizebox{\textwidth}{!}{%
    \begin{tabular}{@{}lr*{2}{rccc}@{}}
      \toprule
      Parameter & True value
        & \multicolumn{4}{c}{TS}
        & \multicolumn{4}{c}{HTS} \\
      \cmidrule(lr){3-6}\cmidrule(lr){7-10}
      & & Est. & Empirical CI & Average CI & CP
        & Est. & Empirical CI & Average CI & CP \\
      \midrule

      \multicolumn{10}{@{}l}{\textbf{Longitudinal submodel}} \\
      $\beta_{p0}$ & $10.537$
        & $10.646$ & $[8.407,\,12.960]$ & $[8.277,\,13.015]$ & $0.945$
        & $10.646$ & $[8.407,\,12.960]$ & $[8.277,\,13.015]$ & $0.945$ \\
      $\beta_{p1}$ & $0.235$
        & $0.228$ & $[0.057,\,0.399]$ & $[0.049,\,0.408]$ & $0.970$
        & $0.228$ & $[0.057,\,0.399]$ & $[0.049,\,0.408]$ & $0.970$ \\
      $\beta_{p2}$ & $0.130$
        & $0.128$ & $[0.088,\,0.168]$ & $[0.090,\,0.165]$ & $0.920$
        & $0.128$ & $[0.088,\,0.168]$ & $[0.090,\,0.165]$ & $0.920$ \\
      $\beta_{p3}$ & $-0.109$
        & $-0.110$ & $[-0.137,\,-0.084]$ & $[-0.138,\,-0.082]$ & $0.945$
        & $-0.110$ & $[-0.137,\,-0.084]$ & $[-0.138,\,-0.082]$ & $0.945$ \\
      $\beta_{p4}$ & $-0.120$
        & $-0.094$ & $[-0.123,\,-0.058]$ & $[-0.126,\,-0.061]$ & $0.685$
        & $-0.094$ & $[-0.123,\,-0.058]$ & $[-0.126,\,-0.061]$ & $0.685$ \\
      $\beta_{\theta 0}$ & $-6.199$
        & $-6.286$ & $[-7.762,\,-5.106]$ & $[-7.571,\,-5.001]$ & $0.920$
        & $-6.286$ & $[-7.762,\,-5.106]$ & $[-7.571,\,-5.001]$ & $0.920$ \\
      $\beta_{\theta 1}$ & $0.272$
        & $0.226$ & $[0.003,\,0.413]$ & $[0.004,\,0.447]$ & $0.945$
        & $0.226$ & $[0.003,\,0.413]$ & $[0.004,\,0.447]$ & $0.945$ \\

      \multicolumn{10}{@{}l}{\textbf{Random-effect submodel}} \\
      $\tau_1$ & $-0.264$
        & $-0.827$ & $[-3.208,\,0.419]$ & $[-1.423,\,-0.230]$ & $0.685$
        & $-0.827$ & $[-3.208,\,0.419]$ & $[-1.423,\,-0.230]$ & $0.685$ \\
      $\tau_2$ & $-0.786$
        & $-1.595$ & $[-4.775,\,-0.454]$ & $[-2.474,\,-0.715]$ & $0.710$
        & $-1.595$ & $[-4.775,\,-0.454]$ & $[-2.474,\,-0.715]$ & $0.710$ \\
      $\tau_3$ & $-0.573$
        & $-1.587$ & $[-6.965,\,0.946]$ & $[-2.621,\,-0.553]$ & $0.620$
        & $-1.587$ & $[-6.965,\,0.946]$ & $[-2.621,\,-0.553]$ & $0.620$ \\
      $\zeta_1$ & $-0.055$
        & $-0.061$ & $[-0.162,\,0.032]$ & $[-0.162,\,0.040]$ & $0.950$
        & $-0.061$ & $[-0.162,\,0.032]$ & $[-0.162,\,0.040]$ & $0.950$ \\
      $\zeta_2$ & $-1.992$
        & $-2.154$ & $[-4.329,\,-1.682]$ & $[-2.604,\,-1.704]$ & $0.940$
        & $-2.154$ & $[-4.329,\,-1.682]$ & $[-2.604,\,-1.704]$ & $0.940$ \\
      $\zeta_3$ & $0.814$
        & $0.774$ & $[0.420,\,1.159]$ & $[0.413,\,1.134]$ & $0.940$
        & $0.774$ & $[0.420,\,1.159]$ & $[0.413,\,1.134]$ & $0.940$ \\

      \multicolumn{10}{@{}l}{\textbf{Time-to-event submodel}} \\
      $\gamma_1$ & $0.361$
        & $0.364$ & $[0.119,\,0.661]$ & $[0.106,\,0.621]$ & $0.940$
        & $0.374$ & $[0.119,\,0.673]$ & $[0.100,\,0.647]$ & $0.940$ \\
      $\alpha_1$ & $-0.626$
        & $-0.560$ & $[-0.753,\,-0.366]$ & $[-0.754,\,-0.367]$ & $0.840$
        & $-0.596$ & $[-0.802,\,-0.374]$ & $[-0.808,\,-0.384]$ & $0.895$ \\
      $\alpha_2$ & $0.000$
        & $-0.033$ & $[-0.183,\,0.084]$ & $[-0.167,\,0.100]$ & $0.900$
        & $-0.005$ & $[-0.160,\,0.126]$ & $[-0.149,\,0.139]$ & $0.955$ \\
      $\xi_1$ & $-0.861$
        & -- & -- & -- & --
        & $-0.951$ & $[-1.554,\,-0.422]$ & $[-1.523,\,-0.380]$ & $0.930$ \\
      $\xi_2$ & $-0.784$
        & -- & -- & -- & --
        & $-0.854$ & $[-1.430,\,-0.357]$ & $[-1.411,\,-0.296]$ & $0.920$ \\
      $\xi_3$ & $-1.658$
        & -- & -- & -- & --
        & $-1.610$ & $[-2.172,\,-1.110]$ & $[-2.132,\,-1.089]$ & $0.920$ \\
      \bottomrule
    \end{tabular}%
  }

  \resizebox{\textwidth}{!}{%
    \begin{tabular}{@{}lr*{2}{rccc}@{}}
      Parameter & True value
        & \multicolumn{4}{c}{JE}
        & \multicolumn{4}{c}{PJE} \\
      \cmidrule(lr){3-6}\cmidrule(lr){7-10}
      & & Est. & Empirical CI & Average CI & CP
        & Est. & Empirical CI & Average CI & CP \\
      \midrule

      \multicolumn{10}{@{}l}{\textbf{Longitudinal submodel}} \\
      $\beta_{p0}$ & $10.537$
        & $10.673$ & $[8.514,\,13.135]$ & $[8.297,\,13.048]$ & $0.945$
        & $10.672$ & $[8.499,\,13.134]$ & $[8.357,\,12.995]$ & $0.930$ \\
      $\beta_{p1}$ & $0.235$
        & $0.229$ & $[0.064,\,0.392]$ & $[0.049,\,0.408]$ & $0.965$
        & $0.228$ & $[0.060,\,0.390]$ & $[0.052,\,0.408]$ & $0.950$ \\
      $\beta_{p2}$ & $0.130$
        & $0.128$ & $[0.087,\,0.174]$ & $[0.091,\,0.165]$ & $0.920$
        & $0.128$ & $[0.087,\,0.174]$ & $[0.092,\,0.165]$ & $0.920$ \\
      $\beta_{p3}$ & $-0.109$
        & $-0.110$ & $[-0.138,\,-0.085]$ & $[-0.145,\,-0.076]$ & $0.980$
        & $-0.110$ & $[-0.138,\,-0.085]$ & $[-0.138,\,-0.083]$ & $0.930$ \\
      $\beta_{p4}$ & $-0.120$
        & $-0.120$ & $[-0.153,\,-0.083]$ & $[-0.154,\,-0.086]$ & $0.945$
        & $-0.122$ & $[-0.156,\,-0.085]$ & $[-0.149,\,-0.080]$ & $0.930$ \\
      $\beta_{\theta 0}$ & $-6.199$
        & $-6.058$ & $[-7.294,\,-5.094]$ & $[-7.317,\,-4.799]$ & $0.905$
        & $-6.030$ & $[-7.202,\,-5.097]$ & $[-10.172,\,-5.093]$ & $0.975$ \\
      $\beta_{\theta 1}$ & $0.272$
        & $0.274$ & $[0.050,\,0.462]$ & $[0.071,\,0.478]$ & $0.920$
        & $0.287$ & $[0.070,\,0.458]$ & $[-0.060,\,0.516]$ & $0.955$ \\

      \multicolumn{10}{@{}l}{\textbf{Random-effect submodel}} \\
      $\tau_1$ & $-0.264$
        & $-0.829$ & $[-3.277,\,0.181]$ & $[-1.453,\,-0.205]$ & $0.725$
        & $-0.805$ & $[-3.276,\,0.182]$ & $[-3.173,\,1.030]$ & $0.915$ \\
      $\tau_2$ & $-0.786$
        & $-1.536$ & $[-5.051,\,-0.399]$ & $[-2.382,\,-0.689]$ & $0.735$
        & $-1.507$ & $[-5.055,\,-0.400]$ & $[-5.502,\,-0.359]$ & $0.915$ \\
      $\tau_3$ & $-0.573$
        & $-1.734$ & $[-7.577,\,0.959]$ & $[-2.729,\,-0.739]$ & $0.645$
        & $-1.655$ & $[-7.579,\,0.952]$ & $[-5.060,\,0.392]$ & $0.840$ \\
      $\zeta_1$ & $-0.055$
        & $-0.062$ & $[-0.162,\,0.034]$ & $[-0.162,\,0.038]$ & $0.940$
        & $-0.064$ & $[-0.163,\,0.032]$ & $[-0.166,\,0.032]$ & $0.945$ \\
      $\zeta_2$ & $-1.992$
        & $-2.177$ & $[-3.870,\,-1.729]$ & $[-2.556,\,-1.798]$ & $0.920$
        & $-2.187$ & $[-3.982,\,-1.731]$ & $[-3.006,\,-1.727]$ & $0.910$ \\
      $\zeta_3$ & $0.814$
        & $0.765$ & $[0.423,\,1.137]$ & $[0.401,\,1.130]$ & $0.930$
        & $0.762$ & $[0.411,\,1.136]$ & $[0.442,\,1.427]$ & $0.965$ \\

      \multicolumn{10}{@{}l}{\textbf{Time-to-event submodel}} \\
      $\gamma_1$ & $0.361$
        & $0.381$ & $[0.117,\,0.676]$ & $[0.099,\,0.662]$ & $0.945$
        & $0.376$ & $[0.113,\,0.676]$ & $[0.111,\,0.653]$ & $0.945$ \\
      $\alpha_1$ & $-0.626$
        & $-0.610$ & $[-0.859,\,-0.370]$ & $[-0.836,\,-0.385]$ & $0.915$
        & $-0.590$ & $[-0.845,\,-0.360]$ & $[-0.884,\,-0.328]$ & $0.945$ \\
      $\alpha_2$ & $0.000$
        & $0.020$ & $[-0.220,\,0.201]$ & $[-0.149,\,0.188]$ & $0.920$
        & $0.057$ & $[-0.110,\,0.222]$ & $[-0.148,\,0.246]$ & $0.945$ \\
      $\xi_1$ & $-0.861$
        & $-0.813$ & $[-1.839,\,-0.191]$ & $[-1.486,\,-0.140]$ & $0.940$
        & $-0.654$ & $[-1.244,\,-0.107]$ & $[-1.426,\,-0.079]$ & $0.970$ \\
      $\xi_2$ & $-0.784$
        & $-0.746$ & $[-1.645,\,-0.193]$ & $[-1.392,\,-0.100]$ & $0.925$
        & $-0.596$ & $[-1.210,\,-0.140]$ & $[-1.306,\,0.010]$ & $0.940$ \\
      $\xi_3$ & $-1.658$
        & $-1.573$ & $[-2.291,\,-1.063]$ & $[-2.167,\,-0.979]$ & $0.950$
        & $-1.428$ & $[-1.933,\,-0.978]$ & $[-1.736,\,-0.434]$ & $0.570$ \\
      \bottomrule
    \end{tabular}%
  }
  \label{supp:t4}
\end{table}
\begin{table}[htbp]
  \footnotesize
  \centering
  \caption{Empirical variances (Var) for the joint estimation (JE) and $L_{2}$-penalized JE (PJE) estimators in Scenario 2. Definitions of parameters can be found in (\ref{ESimulation1}) to (\ref{ESimulation5}) in our main manuscript.}
  \label{supp:t5}
    \begin{tabular}{@{}lcc@{}}
    \toprule
    Parameter & JE & PJE \\
    \cmidrule(lr){2-2}\cmidrule(lr){3-3}
      & Var. & Var. \\
    \midrule

    \multicolumn{3}{@{}l}{\textbf{Time-to-event submodel}} \\

    $\alpha_{1}$ & $0.018$ & $0.015$ \\

    $\alpha_{2}$ & $0.012$ & $0.007$ \\

    $\xi_{1}$ & $0.165$ & $0.096$ \\

    $\xi_{2}$ & $0.145$ & $0.084$ \\

    $\xi_{3}$ & $0.114$ & $0.062$ \\

    \bottomrule
  \end{tabular}
\end{table}

As shown in Table \ref{supp:t5}, the empirical variances of the $L_{2}$-penalized JE estimators are uniformly smaller than those of the standard JE estimators in Scenario 2. This is expected, as the $L_{2}$ penalty in ridge regression typically reduces estimation variance.

The average computational times for TS, HTS, JE and $L_{2}$-penalized JE methods are omitted since the conclusion is the same as that in Scenario 1.

\subsection{Additional simulation results for Scenario 3}\label{supp:sec2.2}
Scenario 3 uses the same setting as Scenario 1, except that longitudinal measurements are now taken at 0, 0.533, 1.067, 1.571, 2.076, 3.072, 4.068, 5.393, 6.718 and 8.044, and occur prior to the event time. This gives each individual a larger number of longitudinal
measurements compared to Scenario 1.
\begin{table}[htbp]
  \centering
  \caption{Simulation results for Scenario 3 based on 200 replications. TS: two-stage method; HTS: hybrid two-stage method; JE: joint estimation method; Est: average parameter estimate; Empirical CI: empirical 95\% confidence interval; Average CI: the average estimated 95\% confidence interval; CP: coverage probability.}
  \label{supp:t6}
  \fontsize{9}{9.45}\selectfont
  \begin{tabular*}{\linewidth}{@{\extracolsep{\fill}}lrcrccc@{}}
    \toprule
    Parameter & True value & Method & Est. & Empirical CI & Average CI & CP \\
    \midrule
    \multicolumn{7}{@{}l}{\textbf{Longitudinal submodel}} \\[1pt]
    $\beta_{p0}$ & $10.537$ & TS & $10.641$ & $[8.642,\,12.475]$ & $[8.483,\,12.800]$ & $0.965$ \\
     &  & HTS & $10.641$ & $[8.642,\,12.475]$ & $[8.483,\,12.800]$ & $0.965$ \\
     &  & JE & $10.606$ & $[8.746,\,12.405]$ & $[8.446,\,12.766]$ & $0.960$ \\[2.1pt]
    $\beta_{p1}$ & $0.235$ & TS & $0.235$ & $[0.069,\,0.387]$ & $[0.071,\,0.400]$ & $0.955$ \\
     &  & HTS & $0.235$ & $[0.069,\,0.387]$ & $[0.071,\,0.400]$ & $0.955$ \\
     &  & JE & $0.235$ & $[0.060,\,0.391]$ & $[0.070,\,0.400]$ & $0.950$ \\[2.1pt]
    $\beta_{p2}$ & $0.130$ & TS & $0.129$ & $[0.095,\,0.165]$ & $[0.096,\,0.163]$ & $0.930$ \\
     &  & HTS & $0.129$ & $[0.095,\,0.165]$ & $[0.096,\,0.163]$ & $0.930$ \\
     &  & JE & $0.129$ & $[0.093,\,0.164]$ & $[0.095,\,0.162]$ & $0.940$ \\[2.1pt]
    $\beta_{p3}$ & $-0.109$ & TS & $-0.110$ & $[-0.132,\,-0.088]$ & $[-0.136,\,-0.085]$ & $0.965$ \\
     &  & HTS & $-0.110$ & $[-0.132,\,-0.088]$ & $[-0.136,\,-0.085]$ & $0.965$ \\
     &  & JE & $-0.110$ & $[-0.131,\,-0.087]$ & $[-0.142,\,-0.078]$ & $0.970$ \\[2.1pt]
    $\beta_{p4}$ & $-0.120$ & TS & $-0.108$ & $[-0.133,\,-0.089]$ & $[-0.130,\,-0.087]$ & $0.830$ \\
     &  & HTS & $-0.108$ & $[-0.133,\,-0.089]$ & $[-0.130,\,-0.087]$ & $0.830$ \\
     &  & JE & $-0.119$ & $[-0.141,\,-0.099]$ & $[-0.142,\,-0.097]$ & $0.965$ \\[2.1pt]
    $\beta_{\theta 0}$ & $-6.199$ & TS & $-6.166$ & $[-7.014,\,-5.450]$ & $[-6.944,\,-5.388]$ & $0.945$ \\
     &  & HTS & $-6.166$ & $[-7.014,\,-5.450]$ & $[-6.944,\,-5.388]$ & $0.945$ \\
     &  & JE & $-6.188$ & $[-7.014,\,-5.411]$ & $[-6.953,\,-5.422]$ & $0.960$ \\[2.1pt]
    $\beta_{\theta 1}$ & $0.272$ & TS & $0.232$ & $[0.125,\,0.324]$ & $[0.129,\,0.335]$ & $0.885$ \\
     &  & HTS & $0.232$ & $[0.125,\,0.324]$ & $[0.129,\,0.335]$ & $0.885$ \\
     &  & JE & $0.280$ & $[0.187,\,0.377]$ & $[0.178,\,0.382]$ & $0.950$ \\[2.1pt]
    \multicolumn{7}{@{}l}{\textbf{Random-effect submodel}} \\[1pt]
    $\tau_1$ & $-0.264$ & TS & $-0.299$ & $[-0.530,\,-0.011]$ & $[-0.527,\,-0.072]$ & $0.930$ \\
     &  & HTS & $-0.299$ & $[-0.530,\,-0.011]$ & $[-0.527,\,-0.072]$ & $0.930$ \\
     &  & JE & $-0.277$ & $[-0.512,\,0.014]$ & $[-0.501,\,-0.052]$ & $0.900$ \\[2.1pt]
    $\tau_2$ & $-0.786$ & TS & $-0.827$ & $[-1.169,\,-0.498]$ & $[-1.100,\,-0.553]$ & $0.900$ \\
     &  & HTS & $-0.827$ & $[-1.169,\,-0.498]$ & $[-1.100,\,-0.553]$ & $0.900$ \\
     &  & JE & $-0.835$ & $[-1.197,\,-0.524]$ & $[-1.095,\,-0.574]$ & $0.920$ \\[2.1pt]
    $\tau_3$ & $-0.573$ & TS & $-0.554$ & $[-0.992,\,-0.138]$ & $[-0.950,\,-0.158]$ & $0.910$ \\
     &  & HTS & $-0.554$ & $[-0.992,\,-0.138]$ & $[-0.950,\,-0.158]$ & $0.910$ \\
     &  & JE & $-0.602$ & $[-0.984,\,-0.249]$ & $[-0.985,\,-0.220]$ & $0.955$ \\[2.1pt]
    $\zeta_1$ & $-0.055$ & TS & $-0.057$ & $[-0.137,\,0.024]$ & $[-0.138,\,0.024]$ & $0.935$ \\
     &  & HTS & $-0.057$ & $[-0.137,\,0.024]$ & $[-0.138,\,0.024]$ & $0.935$ \\
     &  & JE & $-0.057$ & $[-0.138,\,0.030]$ & $[-0.138,\,0.024]$ & $0.935$ \\[2.1pt]
    $\zeta_2$ & $-1.992$ & TS & $-2.024$ & $[-2.224,\,-1.849]$ & $[-2.194,\,-1.855]$ & $0.940$ \\
     &  & HTS & $-2.024$ & $[-2.224,\,-1.849]$ & $[-2.194,\,-1.855]$ & $0.940$ \\
     &  & JE & $-2.024$ & $[-2.194,\,-1.864]$ & $[-2.195,\,-1.852]$ & $0.955$ \\[2.1pt]
    $\zeta_3$ & $0.814$ & TS & $0.785$ & $[0.563,\,1.001]$ & $[0.559,\,1.012]$ & $0.945$ \\
     &  & HTS & $0.785$ & $[0.563,\,1.001]$ & $[0.559,\,1.012]$ & $0.945$ \\
     &  & JE & $0.808$ & $[0.613,\,1.023]$ & $[0.583,\,1.032]$ & $0.960$ \\[2.1pt]
    \multicolumn{7}{@{}l}{\textbf{Time-to-event submodel}} \\[1pt]
    $\gamma_1$ & $0.361$ & TS & $0.351$ & $[0.019,\,0.712]$ & $[-0.008,\,0.710]$ & $0.960$ \\
     &  & HTS & $0.374$ & $[0.035,\,0.747]$ & $[-0.017,\,0.765]$ & $0.960$ \\
     &  & JE & $0.381$ & $[0.033,\,0.765]$ & $[-0.022,\,0.785]$ & $0.960$ \\[2.1pt]
    $\alpha_1$ & $-0.626$ & TS & $-0.547$ & $[-0.802,\,-0.348]$ & $[-0.769,\,-0.326]$ & $0.845$ \\
     &  & HTS & $-0.602$ & $[-0.904,\,-0.357]$ & $[-0.843,\,-0.360]$ & $0.920$ \\
     &  & JE & $-0.586$ & $[-0.899,\,-0.317]$ & $[-0.843,\,-0.328]$ & $0.910$ \\[2.1pt]
    $\alpha_2$ & $0.249$ & TS & $0.177$ & $[0.037,\,0.322]$ & $[0.034,\,0.319]$ & $0.820$ \\
     &  & HTS & $0.244$ & $[0.075,\,0.438]$ & $[0.071,\,0.417]$ & $0.930$ \\
     &  & JE & $0.282$ & $[0.086,\,0.514]$ & $[0.089,\,0.474]$ & $0.910$ \\[2.1pt]
    $\xi_1$ & $-0.861$ & TS & -- & -- & -- & -- \\
     &  & HTS & $-0.961$ & $[-1.678,\,-0.291]$ & $[-1.631,\,-0.292]$ & $0.910$ \\
     &  & JE & $-0.839$ & $[-1.605,\,-0.093]$ & $[-1.546,\,-0.132]$ & $0.915$ \\[2.1pt]
    $\xi_2$ & $-0.784$ & TS & -- & -- & -- & -- \\
     &  & HTS & $-0.835$ & $[-1.425,\,-0.159]$ & $[-1.494,\,-0.177]$ & $0.965$ \\
     &  & JE & $-0.741$ & $[-1.376,\,-0.035]$ & $[-1.433,\,-0.048]$ & $0.955$ \\[2.1pt]
    $\xi_3$ & $-1.658$ & TS & -- & -- & -- & -- \\
     &  & HTS & $-1.598$ & $[-2.180,\,-0.997]$ & $[-2.177,\,-1.019]$ & $0.965$ \\
     &  & JE & $-1.595$ & $[-2.176,\,-0.993]$ & $[-2.192,\,-0.997]$ & $0.970$ \\[2.1pt]
    \bottomrule
  \end{tabular*}
\end{table}

Simulation results in Scenario 3 are shown in Table \ref{supp:t6}. These results indicate that, given a larger number of longitudinal measurements per individual, the HTS estimators of $\beta_{p4}$ and $\tau_{3}$ have higher CPs and perform better than those in Scenario 1. Similar to Scenario 1, the HTS method improves upon the TS approach by achieving CPs closer to the nominal level for $\alpha_{1}$ and $\alpha_{2}$. Additionally, although the HTS estimator of $\beta_{\theta 1}$ is closer to the true value in Scenario 3, the corresponding CI for $\beta_{\theta 1}$ is narrower compared to Scenario 1. This explains why the CP for $\beta_{\theta 1}$ under the HTS method in Scenario 3 is lower than that in Scenario 1. We do not present the estimation results for the $L_{2}$-penalized JE method in Scenario 3 since the focus in this Scenario is the performance of the HTS method.

The average computational times for TS, HTS, JE and
L2-penalized JE methods are omitted since the conclusion is the same as that in Scenario 1.

\FloatBarrier\linespread{1}\selectfont
\section{Implementation details for ridge regression method}\label{supp:sec3}
We now present the implementation details for $L_{2}$-penalized JE method. Recall that we add the $L_{2}$ penalty on $\alpha_{1}$, $\alpha_{2}$, and $\boldsymbol{\xi}$ in the time-to-event submodel (\ref{E4}) of our main manuscript. Consequently, the $L_{2}$-penalized JE estimator $\hat{\boldsymbol{\vartheta}}_{L2PJ}$ of $\boldsymbol{\vartheta}$ is defined as
\begin{align*}
    \hat{\boldsymbol{\vartheta}}_{L2PJ}=\arg\max_{\boldsymbol{\vartheta}}\left\{\ell_{J}(\boldsymbol{\vartheta})-\frac{\lambda_{p}}{2}(|\alpha_{1}|^{2}+|\alpha_{2}|^{2}+||\boldsymbol{\xi}||_{2}^{2})\right\},
\end{align*}
where $||\cdot||_{2}$ denotes the Euclidean norm of a vector, and $\lambda_{p}$ is the penalty parameter. The $L_{2}$-penalized JE estimator $\hat{\boldsymbol{\vartheta}}_{L2PJ}$ is calculated using the same integration and function optimization techniques introduced in Section \ref{supp:sec5} of this supplementary material.

We can select an appropriate penalty parameter $\lambda_{p}$ by minimizing some information criterion (e.g., AIC or BIC) constructed using the log joint likelihood function over a prespecified grid of $\lambda_{p}$. However, this is computationally demanding, as maximizing the $L_{2}$-penalized log joint likelihood function requires a high computational cost.

To select an appropriate penalty parameter with a low computational cost, we further consider the $L_{2}$-penalized TS estimator $\hat{\boldsymbol{\psi}}_{PTS}$ of $\boldsymbol{\psi}$, which is given by
\begin{align*}  \hat{\boldsymbol{\psi}}_{PTS}(\lambda_{p})&=\arg\max_{\boldsymbol{\psi}}\left\{p\ell(\boldsymbol{\psi})-\frac{\lambda_{p}}{2}(|\alpha_{1}|^{2}+|\alpha_{2}|^{2})\right\},
\end{align*}
with its degree of freedom defined by
\begin{align*}
    df(\lambda_{p})&=\text{tr}\left(\left[\boldsymbol{H}\{\hat{\boldsymbol{\psi}}_{PTS}(\lambda_{p})\}+\lambda_{p} \boldsymbol{I}_{d_{\boldsymbol{\psi}}}^{*}\right]^{-1}\boldsymbol{H}\{\hat{\boldsymbol{\psi}}_{PTS}(\lambda_{p})\}\right),
\end{align*}
where $\boldsymbol{H}\{\hat{\boldsymbol{\psi}}_{PTS}(\lambda_{p})\}$ denotes the negative hessian matrix of the partial likelihood $p\ell(\boldsymbol{\psi})$, evaluated at $\hat{\boldsymbol{\psi}}_{PTS}(\lambda_{p})$, $d_{\boldsymbol{\psi}}$ is the dimension of $\boldsymbol{\psi}$, $\boldsymbol{I}_{d_{\boldsymbol{\psi}}}^{*}$ is a $d_{\boldsymbol{\psi}}\times d_{\boldsymbol{\psi}}$ diagonal matrix with the last two diagonal elements being $1$, and the partial likelihood $p\ell(\boldsymbol{\psi})$ is defined in Section \ref{sec4.1} of our main manuscript. Then the penalty parameter $\lambda_{p}$ is selected by minimizing
\begin{align*}
     AIC(\lambda_{p})&=[-2pl\{\hat{\boldsymbol{\psi}}_{PTS}(\lambda_{p})\}+2df(\lambda_{p})],
\end{align*}
over a prespecified grid. The above selection procedure is inspired by the ridge regression method for the Cox model.\citep{xue2007cox} Since maximizing the $L_{2}$-penalized partial likelihood function is very computationally efficient, the above selection procedure requires a low computational cost. The above selection procedure is applied to the OCTO-Twin data analysis and performs well.

The theoretical properties of the $L_{2}$-penalized JE estimator $\hat{\boldsymbol{\vartheta}}_{L2PJ}$ are presented in Section \ref{supp:sec6}. We establish that the asymptotic distribution of the $L_{2}$-penalized JE estimator is a normal distribution with a mean shift relying on the true values of the parameters. Since we do not know the true values of the parameters in real applications, we employ a standard bootstrap approach for statistical inference. Specifically, we generate $B=100$ bootstrap samples from the original data with replacement and compute the $L_{2}$-penalized JE estimator for each sample. The standard error of each parameter is then estimated using the empirical standard deviation across its $B$  bootstrap estimates, while the $(1-\kappa)$ confidence intervals are constructed from their $\kappa/2$ and $(1-\kappa/2)$ empirical quantiles. Furthermore, the bootstrap estimates for the random-effect covariance matrix $\boldsymbol{D}$ are derived via the matrix exponential of the bootstrap estimates of $\boldsymbol{\tau}$ and $\boldsymbol{\zeta}$ defined in model (\ref{E6}) of our main manuscript. Consequently, the standard errors and confidence intervals for the random-effect standard deviations $\sigma_{j}$ and their correlations $r_{jk}$ can be calculated accordingly from their bootstrap estimates.

\section{\texorpdfstring{Expressions of $f(\boldsymbol{y}_{i}\mid \boldsymbol{b}_{i};\boldsymbol{\beta})$, $f(\boldsymbol{b}_{i};\boldsymbol{\tau},\boldsymbol{\zeta})$ and $f(T_{i},\delta_{i}\mid\boldsymbol{b}_{i};\boldsymbol{\beta},\boldsymbol{\vartheta}_{s})$}{Longitudinal, random-effect and time-to-event densities}}\label{supp:sec4}
We first show how to derive $f(\boldsymbol{y}_{i}\mid \boldsymbol{b}_{i};\boldsymbol{\beta})$. Recall that conditional on $\boldsymbol{b}_{i}$, $y_{ij}$ is independent of $y_{ik}$ for $j\not =k$. Then,
\begin{align*}
    &f(\boldsymbol{y}_{i}\mid \boldsymbol{b}_{i};\boldsymbol{\beta})\\
    &=\prod_{j=1}^{n_{i}}f(y_{ij}\mid \boldsymbol{b}_{i};\boldsymbol{\beta})\\
    &=\prod_{j=1}^{n_{i}}\binom{m}{y_{ij}}\frac{B[y_{ij}+p_{ij}(\boldsymbol{b}_{pi},\boldsymbol{\beta}_{p})/\theta_{ij}(\boldsymbol{b}_{\theta i},\boldsymbol{\beta}_{\theta}),m-y_{ij}+\{1-p_{ij}(\boldsymbol{b}_{pi},\boldsymbol{\beta}_{p})\}/\theta_{ij}(\boldsymbol{b}_{\theta i},\boldsymbol{\beta}_{\theta})]}{B[p_{ij}(\boldsymbol{b}_{pi},\boldsymbol{\beta}_{p})/\theta_{ij}(\boldsymbol{b}_{\theta i},\boldsymbol{\beta}_{\theta}),\{1-p_{ij}(\boldsymbol{b}_{pi},\boldsymbol{\beta}_{p})\}/\theta_{ij}(\boldsymbol{b}_{\theta i},\boldsymbol{\beta}_{\theta})]}.
\end{align*}
Since the Beta function $B(x,y)$ satisfies $B(x,y)=\Gamma(x)\Gamma(y)/\Gamma(x+y)$, where $\Gamma(x)$ is the Gamma function satisfying $\Gamma(1+x)=x\Gamma(x)$, then
\begin{align*}
    &\frac{B[y_{ij}+p_{ij}(\boldsymbol{b}_{pi},\boldsymbol{\beta}_{p})/\theta_{ij}(\boldsymbol{b}_{\theta i},\boldsymbol{\beta}_{\theta}),m-y_{ij}+\{1-p_{ij}(\boldsymbol{b}_{pi},\boldsymbol{\beta}_{p})\}/\theta_{ij}(\boldsymbol{b}_{\theta i},\boldsymbol{\beta}_{\theta})]}{B[p_{ij}(\boldsymbol{b}_{pi},\boldsymbol{\beta}_{p})/\theta_{ij}(\boldsymbol{b}_{\theta i},\boldsymbol{\beta}_{\theta}),\{1-p_{ij}(\boldsymbol{b}_{pi},\boldsymbol{\beta}_{p})\}/\theta_{ij}(\boldsymbol{b}_{\theta i},\boldsymbol{\beta}_{\theta})]}\\
    &=\frac{\Gamma\{y_{ij}+p_{ij}(\boldsymbol{b}_{pi},\boldsymbol{\beta}_{p})/\theta_{ij}(\boldsymbol{b}_{\theta i},\boldsymbol{\beta}_{\theta})\}\Gamma[m-y_{ij}+\{1-p_{ij}(\boldsymbol{b}_{pi},\boldsymbol{\beta}_{p})\}/\theta_{ij}(\boldsymbol{b}_{\theta i},\boldsymbol{\beta}_{\theta})]}{\Gamma\{m+1/\theta_{ij}(\boldsymbol{b}_{\theta i},\boldsymbol{\beta}_{\theta})\}}\\
    &\times\frac{\Gamma\{1/\theta_{ij}(\boldsymbol{b}_{\theta i},\boldsymbol{\beta}_{\theta})\}}{\Gamma\{p_{ij}(\boldsymbol{b}_{pi},\boldsymbol{\beta}_{p})/\theta_{ij}(\boldsymbol{b}_{\theta i},\boldsymbol{\beta}_{\theta})\}\Gamma[\{1-p_{ij}(\boldsymbol{b}_{pi},\boldsymbol{\beta}_{p})\}/\theta_{ij}(\boldsymbol{b}_{\theta i},\boldsymbol{\beta}_{\theta})]}\\
    &=\frac{\Gamma\{y_{ij}+p_{ij}(\boldsymbol{b}_{pi},\boldsymbol{\beta}_{p})/\theta_{ij}(\boldsymbol{b}_{\theta i},\boldsymbol{\beta}_{\theta})\}}{\Gamma\{p_{ij}(\boldsymbol{b}_{pi},\boldsymbol{\beta}_{p})/\theta_{ij}(\boldsymbol{b}_{\theta i},\boldsymbol{\beta}_{\theta})\}}\frac{\Gamma[m-y_{ij}+\{1-p_{ij}(\boldsymbol{b}_{pi},\boldsymbol{\beta}_{p})\}/\theta_{ij}(\boldsymbol{b}_{\theta i},\boldsymbol{\beta}_{\theta})]}{\Gamma[\{1-p_{ij}(\boldsymbol{b}_{pi},\boldsymbol{\beta}_{p})\}/\theta_{ij}(\boldsymbol{b}_{\theta i},\boldsymbol{\beta}_{\theta})]}\\
    &\times\frac{\Gamma\{1/\theta_{ij}(\boldsymbol{b}_{\theta i},\boldsymbol{\beta}_{\theta})\}}{\Gamma\{m+1/\theta_{ij}(\boldsymbol{b}_{\theta i},\boldsymbol{\beta}_{\theta})\}}\\
    &=\prod_{k=0}^{y_{ij}-1}\left\{k+\frac{p_{ij}(\boldsymbol{b}_{pi},\boldsymbol{\beta}_{p})}{\theta_{ij}(\boldsymbol{b}_{\theta i},\boldsymbol{\beta}_{\theta})}\right\}\prod_{k=0}^{m-y_{ij}-1}\left\{k+\frac{1-p_{ij}(\boldsymbol{b}_{pi},\boldsymbol{\beta}_{p})}{\theta_{ij}(\boldsymbol{b}_{\theta i},\boldsymbol{\beta}_{\theta})}\right\}\prod_{k=0}^{m-1}\left\{k+\frac{1}{\theta_{ij}(\boldsymbol{b}_{\theta i},\boldsymbol{\beta}_{\theta})}\right\}^{-1},
\end{align*}
where $p_{ij}(\boldsymbol{b}_{pi},\boldsymbol{\beta}_{p})=\exp\{\boldsymbol{x}_{pi}^{\rm T}(t_{ij})\boldsymbol{\beta}_{p}+\boldsymbol{z}_{pi}^{\rm T}(t_{ij})\boldsymbol{b}_{pi}\}/[1+\exp\{\boldsymbol{x}_{pi}^{\rm T}(t_{ij})\boldsymbol{\beta}_{p}+\boldsymbol{z}_{pi}^{\rm T}(t_{ij})\boldsymbol{b}_{pi}\}]$ and $\theta_{ij}(\boldsymbol{b}_{\theta i},\boldsymbol{\beta}_{\theta})=\exp\{\boldsymbol{x}_{\theta i}^{\rm T}(t_{ij})\boldsymbol{\beta}_{\theta}+\boldsymbol{z}_{\theta i}^{\rm T}(t_{ij})\boldsymbol{b}_{\theta i}\}$.
Then, we obtain that
\begin{align*}
    f(\boldsymbol{y}_{i}\mid \boldsymbol{b}_{i};\boldsymbol{\beta})&=\prod_{j=1}^{n_{i}}\binom{m}{y_{ij}}\prod_{k=0}^{y_{ij}-1}\left\{k+\frac{p_{ij}(\boldsymbol{b}_{pi},\boldsymbol{\beta}_{p})}{\theta_{ij}(\boldsymbol{b}_{\theta i},\boldsymbol{\beta}_{\theta})}\right\}\prod_{k=0}^{m-y_{ij}-1}\left\{k+\frac{1-p_{ij}(\boldsymbol{b}_{pi},\boldsymbol{\beta}_{p})}{\theta_{ij}(\boldsymbol{b}_{\theta i},\boldsymbol{\beta}_{\theta})}\right\}\\
    &\times\prod_{k=0}^{m-1}\left\{k+\frac{1}{\theta_{ij}(\boldsymbol{b}_{\theta i},\boldsymbol{\beta}_{\theta})}\right\}^{-1}.
\end{align*}

Since $\boldsymbol{b}_{i}$ is normally distributed, its density function $f(\boldsymbol{b}_{i};\boldsymbol{\tau},\boldsymbol{\zeta})$ is given by
\begin{align*}
f(\boldsymbol{b}_{i};\boldsymbol{\boldsymbol{\tau}},\boldsymbol{\zeta})&=\frac{1}{(2\pi)^{q/2}|\boldsymbol{D}(\boldsymbol{\boldsymbol{\tau}},\boldsymbol{\zeta})|^{1/2}}\exp\left\{-\frac{1}{2}\boldsymbol{b}_{i}^{\rm T}\boldsymbol{D}^{-1}(\boldsymbol{\boldsymbol{\tau}},\boldsymbol{\zeta})\boldsymbol{b}_{i}\right\}
\end{align*}

The conditional likelihood function of the time-to-event outcome $(T_{i},\delta_{i})$ is given by
\begin{align*}
    f(T_{i},\delta_{i}\mid \boldsymbol{b}_{i};\boldsymbol{\beta},\boldsymbol{\vartheta}_{s})
    &=\left[h_{0}(T_{i};\boldsymbol{\xi})\exp\left\{\boldsymbol{w}_{i}^{\rm T}\boldsymbol{\gamma}+\alpha_{1}\eta_{i}(T_{i})+\alpha_{2}\pi_{i}(T_{i})\right\}\right]^{\delta_{i}}\\
    &\times\exp\left[-\int_{0}^{T_{i}}h_{0}(t;\boldsymbol{\xi})\exp\left\{\boldsymbol{w}_{i}^{\rm T}\boldsymbol{\gamma}+\alpha_{1}\eta_{i}(t)+\alpha_{2}\pi_{i}(t)\right\}dt\right].
\end{align*}
\section{Details for integral approximation and function optimization}\label{supp:sec5}
In our algorithm, optimizing the objective functions requires evaluating intractable integrals in (\ref{E7}), (\ref{E13}) and (\ref{E14}) of our main manuscript. These generally take the form $\int_{\boldsymbol{b}_{i}}g(\boldsymbol{b}_{i})f(\boldsymbol{b}_{i};D)d\boldsymbol{b}_{i}$, where $g(\boldsymbol{b}_{i})$ is a generic function, and $f(\boldsymbol{b}_{i};\boldsymbol{D})$ is the multivariate normal density function of the random-effect vector $\boldsymbol{b}_{i}$ with mean zero and covariance $\boldsymbol{D}$. To balance accuracy and computational efficiency, we approximate these integrals using the quasi-Monte Carlo (QMC) method.\citep{philipson2020faster} Unlike traditional Monte Carlo (MC), which relies on random sampling, QMC uses low-discrepancy sequences.\citep{lin2002maximum} This yields a faster convergence rate of $O((\log N)^{q}/N)$, compared to the standard $O(1/\sqrt{N})$ of MC, and allows QMC to achieve the same accuracy with significantly fewer points, where $N$ denotes the number of sample points and $q$ is the dimension of $\boldsymbol{b}_{i}$. In practice, we generate a Sobol sequence $\{\boldsymbol{v}_{j}\}_{j=1}^{N}$ uniformly distributed over $(0,1)^{q}$. We then transform this into a low-discrepancy sequence for $N(\boldsymbol{0}_{q},\boldsymbol{D})$ via $\{\boldsymbol{D}^{1/2}\Phi^{-1}(\boldsymbol{v}_{j})\}_{j=1}^{N}$ where $\Phi^{-1}(\cdot)$ denotes the inverse function of the standard normal cumulative distribution function. The integral is thus approximated as  $N^{-1}\sum_{j=1}^{N}g\{\boldsymbol{D}^{1/2}\Phi^{-1}(\boldsymbol{v}_{j})\}$. We set $N=2000$ in our numerical experiments.

While maximizing the objective functions in this paper typically employs a Newton-Raphson-type algorithm, deriving analytical gradients and Hessians is computationally prohibitive due to the complexity of $f(\boldsymbol{y}_{i}\mid \boldsymbol{b}_{i};\boldsymbol{\beta})$ (detailed expression can be found in Section \ref{supp:sec4}). Therefore, we rely on numerical approximations. In practice, we implement this using the \textit{nlminb} algorithm via the \textit{optimx} R package. Upon receiving the objective function, this solver automatically computes the necessary numerical derivatives and performs the maximization, effectively bypassing the need for user-specified analytical derivatives.

\section{\texorpdfstring{Asymptotic properties of JE estimator and $L_{2}$-penalized JE estimator}{Asymptotic properties of JE and L2-penalized JE estimators}}\label{supp:sec6}
Let $\boldsymbol{O}_{i}$ denote the observed data for the $i$th individual. To highlight its dependence on the sample size $n$, write the log joint likelihood function of $\boldsymbol{\vartheta}=(\boldsymbol{\beta}_{p},\boldsymbol{\beta}_{\theta},\boldsymbol{\tau},\boldsymbol{\zeta},\boldsymbol{\vartheta}_{s})$ as $\ell_{Jn}(\boldsymbol{\vartheta})$ in this section, where
\begin{align*}
    \ell_{Jn}(\boldsymbol{\vartheta})&=\sum_{i=1}^{n}\ell(\boldsymbol{\vartheta},\boldsymbol{O}_{i})\\
    &=\sum_{i=1}^{n}\log \int_{\boldsymbol{b}_{i}}f(\boldsymbol{y}_{i}\mid \boldsymbol{b}_{i};\boldsymbol{\beta})f(T_{i},\delta_{i}\mid \boldsymbol{b}_{i};\boldsymbol{\beta},\boldsymbol{\vartheta}_{s})f(\boldsymbol{b}_{i};\boldsymbol{\tau},\boldsymbol{\zeta})d\boldsymbol{b}_{i},
\end{align*}
and the explicit expressions of $f(\boldsymbol{y}_{i}\mid \boldsymbol{b}_{i};\boldsymbol{\beta})$, $f(T_{i},\delta_{i}\mid \boldsymbol{b}_{i};\boldsymbol{\beta},\boldsymbol{\vartheta}_{s})$, and $f(\boldsymbol{b}_{i};\boldsymbol{\tau},\boldsymbol{\zeta})$ can be found in Section \ref{supp:sec4}. Let $||\cdot||_{2}$ denote the Euclidean norm of a vector.

Assume that we estimate model parameter $\boldsymbol{\vartheta}$ as
\begin{align*}
\hat{\boldsymbol{\vartheta}}_{n}(t)&=\arg\min_{\boldsymbol{\vartheta}\in\boldsymbol{\Omega}}\left\{-\frac{1}{n}\ell_{Jn}(\boldsymbol{\vartheta})+\lambda_{n}(t)J(\boldsymbol{\vartheta})\right\},\\
\lambda_{n}(t)&=n^{-1/2}t,\\
J(\boldsymbol{\vartheta})&=\alpha_{1}^{2}+\alpha_{2}^{2}+||\boldsymbol{\xi}||_{2}^{2}.
\end{align*}
Note that $\hat{\boldsymbol{\vartheta}}_{n}(t)$ is the JE estimator when $t=0$, while $\hat{\boldsymbol{\vartheta}}_{n}(t)$ is the $L_{2}$-penalized JE estimator when $t>0$.

We require the following regularity conditions.
\begin{itemize}
\item[C.1a:]\label{supp:C1} The model parameter $\boldsymbol{\vartheta}=(\boldsymbol{\vartheta}_{l}^{\rm T},\boldsymbol{\vartheta}_{s}^{\rm T})^{\rm T}=(\boldsymbol{\beta},\boldsymbol{\tau},\boldsymbol{\zeta},\boldsymbol{\vartheta}_{s})$ belongs to a compact convex subset $\boldsymbol{\Omega}$ in the Euclidean space $\mathbb{R}^{d_{\boldsymbol{\vartheta}}}$. The true value $\boldsymbol{\vartheta}_{0}$ of $\boldsymbol{\vartheta}$ belongs to the interior of $\boldsymbol{\Omega}$.

\item[C.1b:] The expected log likelihood function $E\{\ell(\boldsymbol{\vartheta},O_{i})\}$ is strictly concave on $\boldsymbol{\Omega}$, and $\boldsymbol{I}_{\boldsymbol{\vartheta}_{0}}=-E\{\partial^{2}\ell(\boldsymbol{\vartheta}_{0};O_{i})/\partial\boldsymbol{\vartheta}\partial\boldsymbol{\vartheta}^{\rm T}\}=E\left[\left\{\partial \ell(\boldsymbol{\vartheta}_{0},\boldsymbol{O}_{i})/\partial\boldsymbol{\vartheta}\right\}\left\{\partial \ell(\boldsymbol{\vartheta}_{0},\boldsymbol{O}_{i})/\partial\boldsymbol{\vartheta}\right\}^{\rm T}\right]$ is positive definite.

\item[C.1c:] There exists a constant $c_{0}>0$ such that $t\in[0,c_{0}]$

\item[C.2a:]\label{supp:C2} Covariates $\{\boldsymbol{x}_{pi}(t),\boldsymbol{x}_{\theta i}(t),\boldsymbol{z}_{p i}(t),\boldsymbol{z}_{\theta i}(t),\boldsymbol{w}_{i}\}$ are uniformly bounded above in Euclidean norm over $i$ and $t$.
\item[C.2b:]
The number of longitudinal measurements $n_{i}$ is  uniformly bounded above in $i$.
\end{itemize}
Conditions C.1 and C.2 are commonly used compactness assumptions in longitudinal data analysis. \citep{fitzmaurice2008longitudinal}

Define $\boldsymbol{\vartheta}_{0}=(\boldsymbol{\vartheta}_{l0}^{\rm T},\boldsymbol{\vartheta}_{s0}^{\rm T})^{\rm T}$ as the true parameter value of $\boldsymbol{\vartheta}$, with dimension $d_{\boldsymbol{\vartheta}}$. Let $\boldsymbol{U}$ be a centered Gaussian $d_{\boldsymbol{\vartheta}}$-dimensional vector with the covariance being the Fisher Information $\boldsymbol{I}_{\boldsymbol{\vartheta}_{0}}$, and define
\begin{align*}
\mathbb{L}(\boldsymbol{\vartheta},t)=\boldsymbol{U}^{\rm T}\boldsymbol{\vartheta}+\frac{1}{2}\boldsymbol{\vartheta}^{\rm T}\boldsymbol{I}_{\boldsymbol{\vartheta}_{0}}\boldsymbol{\vartheta}+tJ_{\infty}(\boldsymbol{\vartheta}),
\end{align*}
where
\begin{align*}
J_{\infty}(\boldsymbol{\vartheta})&=2\sum_{j=1}^{2}{\alpha}_{j}\text{sgn}({\alpha}_{j0})|{\alpha}_{j0}|I({\alpha}_{j0}\not=0)\\
&+2\sum_{j=1}^{d_{\boldsymbol{\xi}}}{\xi}_{j}\text{sgn}({\xi}_{j0})|{\xi}_{j0}|I({\xi}_{j0}\not=0)
\end{align*}
with $d_{\boldsymbol{\xi}}$ being the dimension of $\boldsymbol{\xi}$, ${\xi}_{j}$ being the $j$th component of $\boldsymbol{\xi}$, ${\xi}_{j0}$ being the $j$th component of $\boldsymbol{\xi}_{0}$, $\alpha_{j0}$ is the true value of $\alpha_{j}$, $\xi_{j0}$ is the true value of $\xi_{j}$, and $I(\cdot)$ being the indicator function. It can be proved that (see the proofs in the proof of Theorem \ref{supp:thm2}) for any $t\in[0,c_{0}]$, $\mathbb{L}(\boldsymbol{\vartheta},t)$ is a strictly convex function of $\boldsymbol{\vartheta}$ over $\mathbb{R}^{d_{\boldsymbol{\vartheta}}}$. Therefore, it has a unique minimizer. Define
\begin{align*}
\boldsymbol{\bar{a}}(t)=\arg\min_{\boldsymbol{\vartheta}\in\mathbb{R}^{d_{\boldsymbol{\vartheta}}}}\mathbb{L}(\boldsymbol{\vartheta},t).
\end{align*}

Given the regularity conditions, we have the following two theorems.
\begin{theorem}\label{supp:thm1}
Under Conditions C.1-C.2,
\begin{align*}
\sup_{t\in[0,c_{0}]}||\hat{\boldsymbol{\vartheta}}_{n}(t)-\boldsymbol{\vartheta}_{0}||_{2}\stackrel{P}{\longrightarrow} 0.
\end{align*}
That is, $\hat{\boldsymbol{\vartheta}}_{n}(t)$ is a consistent estimator of $\boldsymbol{\vartheta}_{0}$ uniformly in $t\in[0,c_{0}]$.
\end{theorem}

\begin{theorem}\label{supp:thm2}
    Under Conditions C.1-C.2, $\sqrt{n}(\hat{\boldsymbol{\vartheta}}_{n}(t)-\boldsymbol{\vartheta}_{0})$ weakly converges to a version of $\boldsymbol{\bar{a}}(t)$ in $l^{\infty}([0,c_{0}],\mathbb{R}^{d_{\boldsymbol{\vartheta}}})$, where
\begin{align*}
l^{\infty}([0,c_{0}],\mathbb{R}^{d_{\boldsymbol{\vartheta}}})=\{\boldsymbol{a}(t):\boldsymbol{a}(t)\in\mathbb{R}^{d_{\boldsymbol{\vartheta}}},\sup_{t\in[0,c_{0}]}|a_{j}(t)|<\infty\ \text{for}\ j=1,\dots,d_{\boldsymbol{\vartheta}}\},
\end{align*}
with $a_{j}(t)$ the $j$th component of $\boldsymbol{a}(t)$.
\end{theorem}
When $t=0$, Theorems \ref{supp:thm1} and \ref{supp:thm2} provide the consistency and asymptotic normality of the JE estimator. When $t>0$, however, Theorem \ref{supp:thm2} shows that the asymptotic distribution of the $L_{2}$-penalized JE estimator is a normal distribution with a mean shift relying on the true values of $\boldsymbol{\alpha}$ and $\boldsymbol{\xi}$. Since we do not know these true values in real applications, we employ the bootstrap method to make inferences for the $L_{2}$-penalized JE estimator.
\subsection*{Proof of Theorem \ref{supp:thm1}}\addcontentsline{toc}{subsection}{Proof of Theorem 1}
For the simplicity of notation, assume that $\boldsymbol{b}_{pi}$ and $\boldsymbol{b}_{\theta i}$ are of one dimension; otherwise, we can replace $|\boldsymbol{b}_{pi}|$ and $|\boldsymbol{b}_{\theta i}|$ in the following proof with $||\boldsymbol{b}_{pi}||_{2}$ and $||\boldsymbol{b}_{\theta i}||_{2}$, respectively. Additionally, in our derivation, we implicitly assume that all the involved random variables are measurable to avoid tedious measurability issues. Define
\begin{align*}
M(\boldsymbol{\vartheta})&=-E\{\ell(\boldsymbol{\vartheta},\boldsymbol{O}_{i})\},\\
M_{n}(\boldsymbol{\vartheta})&=-\frac{1}{n}\sum_{i=1}^{n}\ell(\boldsymbol{\vartheta},\boldsymbol{O}_{i})\\
J_{n}(\boldsymbol{\vartheta})&=n^{-1/2}(|\alpha_{1}|^{2}+|\alpha_{2}|^{2}+||\boldsymbol{\xi}||_{2}^2),\\
\Lambda_{n}(\boldsymbol{\vartheta},t)&=M_{n}(\boldsymbol{\vartheta})+tJ_{n}(\boldsymbol{\vartheta})
\end{align*}
To prove Theorem \ref{supp:thm1}, we only need to verify the conditions of Theorem 4 in a previous paper by Germain and Roueff.\citep{germain2010weak}

First, Lemma \ref{supp:l1} tells us that the function class $\{\ell(\boldsymbol{\vartheta},\boldsymbol{O}_{i}):\boldsymbol{\vartheta}\in\boldsymbol{\Omega}\}$ is Glivenko-Cantelli, which implies
\begin{align*}
\sup_{\boldsymbol{\vartheta}\in\boldsymbol{\Omega}}|M_{n}(\boldsymbol{\vartheta})-M(\boldsymbol{\vartheta})|&=\sup_{\boldsymbol{\vartheta}\in\boldsymbol{\Omega}}\left|\frac{1}{n}\sum_{i=1}^{n}[\ell(\boldsymbol{\vartheta},\boldsymbol{O}_{i})-E\{\ell(\boldsymbol{\vartheta},\boldsymbol{O}_{i})\}]\right|\stackrel{P}{\longrightarrow} 0,
\end{align*}
Conditions (i) and (ii) of Assumption 3 in Germain and Roueff's paper hold.\citep{germain2010weak}

Second, Condition C.1 tells us that the expected log likelihood function $M(\boldsymbol{\vartheta})$ is strictly convex over $\boldsymbol{\Omega}$. Since
\begin{align*}
\frac{\partial M(\boldsymbol{\vartheta}_{0})}{\partial\boldsymbol{\vartheta}}=-E\left\{\frac{\partial \ell(\boldsymbol{\vartheta}_{0},\boldsymbol{O}_{i})}{\partial\boldsymbol{\vartheta}}\right\}=0,
\end{align*}
we know that $\boldsymbol{\vartheta}_{0}$ is the unique minimizer of $M(\boldsymbol{\vartheta})$ over $\boldsymbol{\Omega}$. This implies that Condition (iii) of Assumption 3 in Germain and Roueff's paper holds. \citep{germain2010weak}

Third, under Condition C.1, $J_{n}(\boldsymbol{\vartheta}_{0})$ converges to zero as $n\to\infty$. Next, by the definition of $\hat{\boldsymbol{\vartheta}}_{n}(t)$, we know that
\begin{align*}
\hat{\boldsymbol{\vartheta}}_{n}(t)&=\arg\min_{\boldsymbol{\vartheta}\in\boldsymbol{\Omega}}\{M_{n}(\boldsymbol{\vartheta})+tJ_{n}(\boldsymbol{\vartheta})\}\\
&=\arg\min_{\boldsymbol{\vartheta}\in\boldsymbol{\Omega}}\Lambda_{n}(\boldsymbol{\vartheta},t),
\end{align*}
which implies that $\Lambda_{n}\{\hat{\boldsymbol{\vartheta}}_{n}(t),t\}\leq \Lambda_{n}(\boldsymbol{\vartheta}_{0},t)$ and
\begin{align*}
\{\Lambda_{n}\{\hat{\boldsymbol{\vartheta}}_{n}(t),t\}-\Lambda_{n}(\boldsymbol{\vartheta}_{0},t)\}_{+}=0.
\end{align*}
This implies that Condition (12) in Germain and Roueff’s paper holds \citep{germain2010weak}.

All the conditions of Theorem 4 in Germain and Roueff’s paper are verified, then their Theorem 4 claims that
\begin{align*}
\sup_{t\in[0,c_{0}]}||\hat{\boldsymbol{\vartheta}}_{n}(t)-\boldsymbol{\vartheta}_{0}||_{2}\stackrel{P}{\longrightarrow} 0.
\end{align*}
This proves Theorem \ref{supp:thm1}.
\subsection*{Proof of Theorem \ref{supp:thm2}}\addcontentsline{toc}{subsection}{Proof of Theorem 2}
By Taylor expansion,
\begin{align*}
-\ell(\boldsymbol{\vartheta},\boldsymbol{O}_{i})&=-\ell(\boldsymbol{\vartheta}_{0},\boldsymbol{O}_{i})-(\boldsymbol{\vartheta}-\boldsymbol{\vartheta}_{0})^{\rm T}\frac{\partial \ell(\boldsymbol{\vartheta}_{0},\boldsymbol{O}_{i})}{\partial\boldsymbol{\vartheta}}-\frac{1}{2}||\boldsymbol{\vartheta}-\boldsymbol{\vartheta}_{0}||_{2}\frac{(\boldsymbol{\vartheta}-\boldsymbol{\vartheta}_{0})}{||\boldsymbol{\vartheta}-\boldsymbol{\vartheta}_{0}||_{2}}\frac{\partial^{2}\ell(\bar{\boldsymbol{\vartheta}},\boldsymbol{O}_{i})}{\partial\boldsymbol{\vartheta}\partial\boldsymbol{\vartheta}^{\rm T}}(\boldsymbol{\vartheta}-\boldsymbol{\vartheta}_{0})\\
&=-\ell(\boldsymbol{\vartheta}_{0},\boldsymbol{O}_{i})+(\boldsymbol{\vartheta}-\boldsymbol{\vartheta}_{0})^{\rm T}\Delta(\boldsymbol{O}_{i},\boldsymbol{\vartheta}_{0})+||\boldsymbol{\vartheta}-\boldsymbol{\vartheta}_{0}||_{2}r(\boldsymbol{O}_{i},\boldsymbol{\vartheta}),
\end{align*}
where
\begin{align*}
\Delta(\boldsymbol{O}_{i},\boldsymbol{\vartheta}_{0})&=-\frac{\partial \ell(\boldsymbol{\vartheta}_{0},\boldsymbol{O}_{i})}{\partial\boldsymbol{\vartheta}},\\
r(\boldsymbol{O}_{i},\boldsymbol{\vartheta})&=-\frac{1}{2}\frac{(\boldsymbol{\vartheta}-\boldsymbol{\vartheta}_{0})^{\rm T}}{||\boldsymbol{\vartheta}-\boldsymbol{\vartheta}_{0}||_{2}}\frac{\partial^{2}\ell(\bar{\boldsymbol{\vartheta}},\boldsymbol{O}_{i})}{\partial\boldsymbol{\vartheta}\partial\boldsymbol{\vartheta}^{\rm T}}(\boldsymbol{\vartheta}-\boldsymbol{\vartheta}_{0}).
\end{align*}
and $\bar{\boldsymbol{\vartheta}}$ is between $\boldsymbol{\vartheta}$ and $\boldsymbol{\vartheta}_{0}$.

We first verify the Pollard's conditions (P1)-(P4) in Germain and Roueff’s paper.\citep{germain2010weak} Since $\{\boldsymbol{O}_{i}\}_{i=1}^{n}$ is a sequence of i.i.d. data and the distribution of $\boldsymbol{O}_{i}$ is $\mathbb{P}$, (P1) in Germain and Roueff’s paper is satisfied.\citep{germain2010weak} Note that for a function $f$ of $(\boldsymbol{O}_{i},\boldsymbol{\vartheta})$, we use $\mathbb{P}f(\boldsymbol{\vartheta})$ to denote $Ef(\boldsymbol{O}_{i},\boldsymbol{\vartheta})$. And use $\mathbb{G}_{n}f(\boldsymbol{\vartheta})=n^{-1/2}\sum_{i=1}^{n}\{f(\boldsymbol{O}_{i},\boldsymbol{\vartheta})-\mathbb{P}f(\boldsymbol{\vartheta})\}$.

As implied by Condition C.1, the hessian matrix $\partial^{2}M(\boldsymbol{\vartheta}_{0})/\partial\boldsymbol{\vartheta}\partial\boldsymbol{\vartheta}^{\rm T}$ of $M(\boldsymbol{\vartheta})$ is positive definite over $\boldsymbol{\Omega}$, and therefore the hessian matrix $\partial^{2}M(\boldsymbol{\vartheta}_{0})/\partial\boldsymbol{\vartheta}\partial\boldsymbol{\vartheta}^{\rm T}$ is nonsingular. Then, (P2) in Germain and Roueff’s paper is satisfied.\citep{germain2010weak}

Next, it is easy to show that $||\partial \ell(\boldsymbol{\vartheta}_{0},\boldsymbol{O}_{i})/\partial\boldsymbol{\vartheta}||_{2}$ is bounded above. Additionally, note that $\partial \ell(\boldsymbol{\vartheta}_{0},\boldsymbol{O}_{i})/\partial\boldsymbol{\vartheta}$ is the score function which has an expectation zero. Therefore,
\begin{align*}
\mathbb{P}||\Delta(\boldsymbol{\vartheta}_{0})||^{2}<\infty,\ \ \mathbb{P}\Delta(\boldsymbol{\vartheta}_{0})=0.
\end{align*}
(P3) in Germain and Roueff’s paper is satisfied.\citep{germain2010weak}.

Suppose $\{a_{n}\}$ is a sequence of positive random variables and $a_{n}\to 0$. For any $\boldsymbol{\vartheta}$ such that $||\boldsymbol{\vartheta}-\boldsymbol{\vartheta}_{0}||_{2}\leq a_{n}$, we have
\begin{align*}
\left|\frac{\mathbb{G}_{n}r(\boldsymbol{\vartheta})}{1+\sqrt{n}||\boldsymbol{\vartheta}-\boldsymbol{\vartheta}_{0}||_{2}}\right|&\leq ||\boldsymbol{\vartheta}-\boldsymbol{\vartheta}_{0}||_{2} \left|\left|\frac{1}{2}\frac{(\boldsymbol{\vartheta}-\boldsymbol{\vartheta}_{0})^{\rm T}}{||\boldsymbol{\vartheta}-\boldsymbol{\vartheta}_{0}||_{2}}\right|\right|_{2}\left|\left|\mathbb{G}_{n}\frac{\partial^{2}\ell(\bar{\boldsymbol{\vartheta}}) }{\partial\boldsymbol{\vartheta}\partial\boldsymbol{\vartheta}^{\rm T}} \right|\right|_{2},\\
&\leq \frac{1}{2}a_{n}\left|\left|\mathbb{G}_{n}\frac{\partial^{2}\ell(\bar{\boldsymbol{\vartheta}}) }{\partial\boldsymbol{\vartheta}\partial\boldsymbol{\vartheta}^{\rm T}} \right|\right|_{2}.
\end{align*}
According to Lemma \ref{supp:l1}, $\{{\partial^{2}\ell(\boldsymbol{O}_{i},\boldsymbol{\vartheta}) }/{\partial\boldsymbol{\vartheta}\partial\boldsymbol{\vartheta}^{\rm T}}:\boldsymbol{\vartheta}\in\boldsymbol{\Omega}\}$ is Donsker, which implies that
\begin{align*}
\sup_{\boldsymbol{\vartheta}\in\Omega}\left|\left|\mathbb{G}_{n}\frac{\partial^{2}\ell({\boldsymbol{\vartheta}}) }{\partial\boldsymbol{\vartheta}\partial\boldsymbol{\vartheta}^{\rm T}} \right|\right|_{2}=O_{p}(1),
\end{align*}
and therefore,
\begin{align*}
\left|\frac{\mathbb{G}_{n}r(\boldsymbol{\vartheta})}{1+\sqrt{n}||\boldsymbol{\vartheta}-\boldsymbol{\vartheta}_{0}||_{2}}\right|=O_{p}(a_{n})\stackrel{P}{\longrightarrow} 0.
\end{align*}
(P4) in Germain and Roueff’s paper is satisfied.\citep{germain2010weak}

According to Lemma 1 in Germain and Roueff’s paper, their conditions (18) and (19) are satisfied by $J_{n}(\boldsymbol{\vartheta})$.\citep{germain2010weak} According to proof of Theorem 1, we know that
\begin{align*}
\{\Lambda_{n}\{\hat{\boldsymbol{\vartheta}}_{n}(t),t\}-\Lambda_{n}(\boldsymbol{\vartheta}_{0},t)\}_{+}&=0,\\
\sup_{t\in[0,c_{0}]}||\hat{\boldsymbol{\vartheta}}_{n}(t)-\boldsymbol{\vartheta}_{0}||_{2}&\stackrel{P}{\longrightarrow} 0.
\end{align*}
Let $\boldsymbol{U}$ be a centered Gaussian $d_{\boldsymbol{\vartheta}}$-dimensional vector with covariance $\boldsymbol{I}_{\boldsymbol{\vartheta}_{0}}=\mathbb{P}\Delta(\boldsymbol{\vartheta}_{0})\Delta(\boldsymbol{\vartheta}_{0})^{\rm T}$ and define
\begin{align*}
\mathbb{L}(\boldsymbol{\vartheta},t)=\boldsymbol{U}^{\rm T}\boldsymbol{\vartheta}+\frac{1}{2}\boldsymbol{\vartheta}^{\rm T}\boldsymbol{I}_{\boldsymbol{\vartheta}_{0}}\boldsymbol{\vartheta}+tJ_{\infty}(\boldsymbol{\vartheta}),
\end{align*}
where
\begin{align*}
J_{\infty}(\boldsymbol{\vartheta})&=2\sum_{j=1}^{2}{\alpha}_{j}\text{sgn}({\alpha}_{j0})|{\alpha}_{j0}|I({\alpha}_{j0}\not=0)\\
&+2\sum_{j=1}^{d_{\boldsymbol{\xi}}}{\xi}_{j}\text{sgn}({\xi}_{j0})|{\xi}_{j0}|I({\xi}_{j0}\not=0).
\end{align*}

Given fixed $t$, it is easy to see that $\mathbb{L}(\boldsymbol{\vartheta},t)$ is a continuous function of $\boldsymbol{\vartheta}$.  Additionally, since $U^{\rm T}\boldsymbol{\vartheta}+(1/2)\boldsymbol{\vartheta}^{\rm T}\boldsymbol{I}_{\boldsymbol{\vartheta}_{0}}\boldsymbol{\vartheta}$ is strictly convex over $\mathbb{R}^{d_{\boldsymbol{\vartheta}}}$, and $J_{\infty}(\boldsymbol{\vartheta})$ is linear over $\mathbb{R}^{d_{\boldsymbol{\vartheta}}}$, $\mathbb{L}(\boldsymbol{\vartheta},t)$ is also a strictly convex function over $\mathbb{R}^{d_{\boldsymbol{\vartheta}}}$, and therefore, $\mathbb{L}(\boldsymbol{\vartheta},t)$ has a unique minimizer $\boldsymbol{\bar{a}}(t)$ over $\mathbb{R}^{d_{\boldsymbol{\vartheta}}}$. Define
\begin{align*}
\boldsymbol{\bar{a}}(t)=\arg\min_{\boldsymbol{\vartheta}\in\mathbb{R}^{d_{\boldsymbol{\vartheta}}}}\mathbb{L}(\boldsymbol{\vartheta},t).
\end{align*}
By the definition of $\boldsymbol{\bar{a}}(t)$, for any $\eta>0$ and compact set $\boldsymbol{\Omega}'\subset \mathbb{R}^{d_{\boldsymbol{\vartheta}}}$, we have almost surely that
\begin{align*}
\inf_{t\in[0,c_{0}]}\left[\inf_{\boldsymbol{\vartheta}\in\boldsymbol{\Omega}',||\boldsymbol{\vartheta}-\bar{\boldsymbol{a}}(t)||_{2}\geq \eta}\{\mathbb{L}(\boldsymbol{\vartheta},t)-\mathbb{L}(\boldsymbol{\bar{a}}(t),t)\}\right]> 0,
\end{align*}
where we use
\begin{align*}
    \mathbb{L}(\boldsymbol{\vartheta},t)-\mathbb{L}(\boldsymbol{\bar{a}}(t),t)=\frac{1}{2}\{\boldsymbol{\vartheta}-\bar{\boldsymbol{a}}(t)\}^{\rm T}\boldsymbol{I}_{\boldsymbol{\vartheta}_{0}}\{\boldsymbol{\vartheta}-\bar{\boldsymbol{a}}(t)\}.
\end{align*}
Additionally, since $\bar{\boldsymbol{a}}(t)=-\boldsymbol{I}_{\boldsymbol{\vartheta}_{0}}^{-1}\{\boldsymbol{U}+t \nabla_{\boldsymbol{\vartheta}}J_{\infty}(\boldsymbol{\vartheta)}\}$ and $\nabla_{\boldsymbol{\vartheta}}J_{\infty}(\boldsymbol{\vartheta)}$ only relies on $\boldsymbol{\vartheta}_{0}$, for any $\eta>0$, there exists a compact $\boldsymbol{\Omega}'\subset\mathbb{R}^{d_{\boldsymbol{\vartheta}}}$ such that
\begin{align*}
\text{Pr}\{\boldsymbol{\bar{a}}(t)\in\boldsymbol{\Omega}'\ \text{for all}\ t\in[0,c_{0}]\}\geq 1-\eta.
\end{align*}
Therefore, (7) and (8) in Germain and Roueff’s paper are satisfied.\citep{germain2010weak}

Now, we have verified all the conditions for Theorem 6 in Germain and Roueff’s paper.\citep{germain2010weak} Then, this theorem claims that there is a version of $\bar{a}(t)$ such that $\sqrt{n}(\hat{\boldsymbol{\vartheta}}_{n}(t)-\boldsymbol{\vartheta}_{0})$ weakly converges to $\boldsymbol{\bar{a}}(t)$ in $l^{\infty}([0,c_{0}],\mathbb{R}^{d_{\boldsymbol{\vartheta}}})$, where
\begin{align*}
l^{\infty}([0,c_{0}],\mathbb{R}^{d_{\boldsymbol{\vartheta}}})=\{\boldsymbol{a}(t):\boldsymbol{a}(t)\in\mathbb{R}^{d_{\boldsymbol{\vartheta}}},\sup_{t\in[0,c_{0}]}|a_{j}(t)|<\infty\ \text{for}\ j=1,\dots,d_{\boldsymbol{\vartheta}}\},
\end{align*}
with $a_{j}(t)$ the $j$th component of $\boldsymbol{a}(t)$.
\subsection*{Proof of Lemma \ref{supp:l1}}\addcontentsline{toc}{subsection}{Proof of Lemma 1}
\begin{lemma}\label{supp:l1}
    The following three function classes are Donsker,
    \begin{align*}
    \mathcal{L}_{1}&=\{\ell(\boldsymbol{\vartheta},\boldsymbol{O}_{i}):\boldsymbol{\vartheta}\in\boldsymbol{\Omega}\},\\
\mathcal{L}_{2}&=\left\{\frac{\partial \ell(\boldsymbol{\vartheta},\boldsymbol{O}_{i})}{\partial\boldsymbol{\vartheta}}:\boldsymbol{\vartheta}\in\boldsymbol{\Omega}\right\},\\
\mathcal{L}_{3}&=\left\{\frac{\partial^{2}\ell(\boldsymbol{\vartheta},\boldsymbol{O}_{i})}{\partial\boldsymbol{\vartheta}\partial\boldsymbol{\vartheta}^{\rm T}}:\boldsymbol{\vartheta}\in\boldsymbol{\Omega}\right\}
\end{align*}
\end{lemma}
\textbf{Step 1}. We first prove that $L(\boldsymbol{\vartheta}, \boldsymbol{O}_{i})=\exp \ell(\boldsymbol{\vartheta},\boldsymbol{O}_{i})$ has an integrable envelope function. We use $a\lesssim b$ to represent that $a$ is less than $b$ up to some constant. Let $p_{ij}(\boldsymbol{b}_{pi},\boldsymbol{\beta}_{p})=\exp\{\boldsymbol{x}_{pi}^{\rm T}(t_{ij})\boldsymbol{\beta}_{p}+\boldsymbol{z}_{pi}^{\rm T}(t_{ij})\boldsymbol{b}_{pi}\}/[1+\exp\{\boldsymbol{x}_{pi}^{\rm T}(t_{ij})\boldsymbol{\beta}_{p}+\boldsymbol{z}_{pi}^{\rm T}(t_{ij})\boldsymbol{b}_{pi}\}]$ and $\theta_{ij}(\boldsymbol{b}_{\theta i},\boldsymbol{\beta}_{\theta})=\exp\{\boldsymbol{x}_{\theta i}^{\rm T}(t_{ij})\boldsymbol{\beta}_{\theta}+\boldsymbol{z}_{\theta i}^{\rm T}(t_{ij})\boldsymbol{b}_{\theta i}\}$. Under Conditions C.1 and C.2, $p_{ij}(\boldsymbol{b}_{pi},\boldsymbol{\beta}_{p})\in (0,1)$, $\exp(c_{1}+c_{2}|\boldsymbol{b}_{\theta i}|)\geq \theta_{ij}(\boldsymbol{b}_{\theta i},\boldsymbol{\beta}_{\theta})\geq \exp(-c_{1}-c_{2}|\boldsymbol{b}_{\theta i}|)$ for some positive constants $c_{1}$ and $c_{2}$,  $y_{ij}\leq m$ uniformly in $i$ and $j$, $n_{i}$ are bounded uniformly in $i$ and $m$ is finite,
\begin{align*}
&f(\boldsymbol{y}_{i}\mid \boldsymbol{b}_{i};\boldsymbol{\beta})\\
&\lesssim\prod_{j=1}^{n_{i}}\prod_{k=0}^{y_{ij}-1}\left\{k+\frac{p_{ij}(\boldsymbol{b}_{pi},\boldsymbol{\beta}_{p})}{\theta_{ij}(\boldsymbol{b}_{\theta i},\boldsymbol{\beta}_{\theta})}\right\}\prod_{k=0}^{m-y_{ij}-1}\left\{k+\frac{1-p_{ij}(\boldsymbol{b}_{pi},\boldsymbol{\beta}_{p})}{\theta_{ij}(\boldsymbol{b}_{\theta i},\boldsymbol{\beta}_{\theta})}\right\}\prod_{k=0}^{m-1}\left\{k+\frac{1}{\theta_{ij}(\boldsymbol{b}_{\theta i},\boldsymbol{\beta}_{\theta})}\right\}^{-1}\\
&\leq\prod_{j=1}^{n_{i}}\prod_{k=0}^{y_{ij}-1}\left\{k+\frac{1}{\exp(-c_{1}-c_{2}|\boldsymbol{b}_{\theta i}|)}\right\}
\prod_{k=0}^{m-y_{ij}-1}\left\{k+\frac{1}{\exp(-c_{1}-c_{2}|\boldsymbol{b}_{\theta i}|)}\right\}\theta_{ij}(\boldsymbol{b}_{\theta i},\boldsymbol{\beta}_{\theta})\prod_{k=1}^{m-1}k^{-1}\\
&\lesssim \prod_{j=1}^{n_{i}}\left[\prod_{k=0}^{m-1}\left\{k+\frac{1}{\exp(-c_{1}-c_{2}|\boldsymbol{b}_{\theta i}|)}\right\}\right]^{2}\exp(c_{1}+c_{2}|\boldsymbol{b}_{\theta i}|)\\
&\leq\left[\frac{1}{\exp(-c_{1}-c_{2}|\boldsymbol{b}_{\theta i}|)}+(m-1)\right]^{2n_{i}m}\prod_{j=1}^{n_{i}}\exp(c_{1}+c_{2}|\boldsymbol{b}_{\theta i}|)\\
&=\left[\sum_{k=0}^{2n_{i}m}\binom{2n_{i}m}{k}(m-1)^{2n_{i}m-k}\exp\{(c_{1}+c_{2}|\boldsymbol{b}_{\theta i}|)k\}\right]\prod_{j=1}^{n_{i}}\exp(c_{1}+c_{2}|\boldsymbol{b}_{\theta i}|)\\
&\lesssim \exp(c_{3}+c_{4}|\boldsymbol{b}_{\theta i}|)
\end{align*}
for some constants $c_{3}$ and $c_{4}$, where the last equality follows from the Binomial Theorem. Additionally,
\begin{align*}
&\left[h_{0}(T_{i};\boldsymbol{\xi})\exp\{\boldsymbol{w}_{i}^{\rm T}\boldsymbol{\gamma}+\alpha_{1}\eta_{i}(T_{i},\boldsymbol{b}_{pi};\boldsymbol{\beta}_{p})+\alpha_{2}\pi_{i}(T_{i},\boldsymbol{b}_{\theta i};\boldsymbol{\beta}_{\theta})\}\right]^{\delta_{i}}\leq\exp\{c_{5}+c_{6}(|\boldsymbol{b}_{pi}|+|\boldsymbol{b}_{\theta i}|)\}
\end{align*}
for some constants $c_{5}$ and $c_{6}$, and
\begin{align*}
&\exp\left[-\int_{0}^{T_{i}}\exp\{\boldsymbol{w}_{i}^{\rm T}\boldsymbol{\gamma}+\alpha_{1}\eta_{i}(s,\boldsymbol{b}_{pi};\boldsymbol{\beta}_{p})+\alpha_{2}\pi_{i}(s,\boldsymbol{b}_{\theta i};\boldsymbol{\beta}_{\theta})\}h_{0}(s;\boldsymbol{\xi})ds\right]\\
&\leq\exp\left[-\int_{0}^{T_{i}}\exp\{-c_{7}-c_{8}(|\boldsymbol{b}_{pi}|+|\boldsymbol{b}_{\theta i}|)\}h_{0}(s;\boldsymbol{\xi})ds\right]\\
&\leq\exp\left[-\exp\{-c_{9}-c_{10}(|\boldsymbol{b}_{pi}|+|\boldsymbol{b}_{\theta i}|)\}\right]
\end{align*}
for some constants $c_{7}$ to $c_{10}$. The above two inequalities imply that
\begin{align*}
f(T_{i},\delta_{i}\mid \boldsymbol{b}_{i};\boldsymbol{\beta},\boldsymbol{\vartheta}_{s})\leq \exp\{c_{5}+c_{6}(|\boldsymbol{b}_{pi}|+|\boldsymbol{b}_{\theta i}|)\}\exp\left[-\exp\{-c_{9}-c_{10}(|\boldsymbol{b}_{pi}|+|\boldsymbol{b}_{\theta i}|)\}\right]
\end{align*}
Combining these pieces, we conclude that
\begin{align*}
|L(\boldsymbol{\vartheta},\boldsymbol{O}_{i})|&=\left|\int_{\boldsymbol{b}_{i}}f(\boldsymbol{y}_{i}\mid \boldsymbol{b}_{i};\boldsymbol{\beta})f(T_{i},\delta_{i}\mid \boldsymbol{b}_{i};\boldsymbol{\beta},\boldsymbol{\vartheta}_{s})f(\boldsymbol{b}_{i};\boldsymbol{\tau},\boldsymbol{\zeta})d\boldsymbol{b}_{i}\right|\\
&\lesssim \int_{\boldsymbol{b}_{i}} \exp(c_{3}+c_{4}|\boldsymbol{b}_{\theta i}|)\exp\{c_{5}+c_{6}(|\boldsymbol{b}_{pi}|+|\boldsymbol{b}_{\theta i}|)\}\\
&\ \ \ \ \times \exp\left[-\exp\{-c_{9}-c_{10}(|\boldsymbol{b}_{pi}|+|\boldsymbol{b}_{\theta i}|)\}\right]f(\boldsymbol{b}_{i};\boldsymbol{\tau},\boldsymbol{\zeta})d\boldsymbol{b}_{i}\\
&=E\left( \exp(c_{3}+c_{4}|\boldsymbol{b}_{\theta i}|)\exp\{c_{5}+c_{6}(|\boldsymbol{b}_{pi}|+|\boldsymbol{b}_{\theta i}|)\}\exp\left[-\exp\{-c_{9}-c_{10}(|\boldsymbol{b}_{pi}|+|\boldsymbol{b}_{\theta i}|)\}\right]\right)\\
&<\infty,
\end{align*}
where the last inequality uses the fact that $(\boldsymbol{b}_{pi},\boldsymbol{b}_{\theta i})$ is normally distributed. This means that $L(\boldsymbol{\vartheta}, \boldsymbol{O}_{i})$ has an integrable envelope function.

\textbf{Step 2}. We prove that $\{L(\boldsymbol{\vartheta},\boldsymbol{O}_{i}):\boldsymbol{\vartheta}\in\Omega\}$ is Donsker, and therefore, is Glivenko-Cantelli. For any two different $\boldsymbol{\beta}_{p,1}$ and $\boldsymbol{\beta}_{p,2}$ in the parameter space of $\boldsymbol{\beta}_{p}$, we have
\begin{align*}
&|L(\boldsymbol{\beta}_{p,1},\boldsymbol{\beta}_{\theta},\boldsymbol{\tau},\boldsymbol{\zeta},\boldsymbol{\vartheta}_{s},\boldsymbol{O}_{i})-L(\boldsymbol{\beta}_{p,2},\boldsymbol{\beta}_{\theta},\boldsymbol{\tau},\boldsymbol{\zeta},\boldsymbol{\vartheta}_{s},\boldsymbol{O}_{i})|\\
&\leq \int_{\boldsymbol{b}_{i}}\left|\left\{\begin{aligned}
&f(\boldsymbol{y}_{i}\mid \boldsymbol{b}_{i};\boldsymbol{\beta}_{p,1},\boldsymbol{\beta}_{\theta})f(T_{i},\delta_{i}\mid \boldsymbol{b}_{i};\boldsymbol{\beta}_{p,1},\boldsymbol{\beta}_{\theta},\boldsymbol{\vartheta}_{s})\\
&\qquad-f(\boldsymbol{y}_{i}\mid \boldsymbol{b}_{i};\boldsymbol{\beta}_{p,2},\boldsymbol{\beta}_{\theta})f(T_{i},\delta_{i}\mid \boldsymbol{b}_{i};\boldsymbol{\beta}_{p,2},\boldsymbol{\beta}_{\theta},\boldsymbol{\vartheta}_{s})
\end{aligned}\right\}\right|\\
&\ \ \ \ \ \times f(\boldsymbol{b}_{i};\boldsymbol{\tau},\boldsymbol{\zeta})d\boldsymbol{b}_{i}.
\end{align*}
According to the proof of Step 1,
\begin{align*}
&|f(\boldsymbol{y}_{i}\mid \boldsymbol{b}_{i};\boldsymbol{\beta}_{p,1},\boldsymbol{\beta}_{\theta})f(T_{i},\delta_{i}\mid \boldsymbol{b}_{i};\boldsymbol{\beta}_{p,1},\boldsymbol{\beta}_{\theta},\boldsymbol{\vartheta}_{s})-f(\boldsymbol{y}_{i}\mid \boldsymbol{b}_{i};\boldsymbol{\beta}_{p,2},\boldsymbol{\beta}_{\theta})f(T_{i},\delta_{i}\mid \boldsymbol{b}_{i};\boldsymbol{\beta}_{p,2},\boldsymbol{\beta}_{\theta},\boldsymbol{\vartheta}_{s})\}|\\
&\leq|f(\boldsymbol{y}_{i}\mid \boldsymbol{b}_{i};\boldsymbol{\beta}_{p,1},\boldsymbol{\beta}_{\theta})-f(\boldsymbol{y}_{i}\mid \boldsymbol{b}_{i};\boldsymbol{\beta}_{p,2},\boldsymbol{\beta}_{\theta})||f(T_{i},\delta_{i}\mid \boldsymbol{b}_{i};\boldsymbol{\beta}_{p,1},\boldsymbol{\beta}_{\theta},\boldsymbol{\vartheta}_{s})|\\
&+|f(\boldsymbol{y}_{i}\mid \boldsymbol{b}_{i};\boldsymbol{\beta}_{p,2},\boldsymbol{\beta}_{\theta})||f(T_{i},\delta_{i}\mid \boldsymbol{b}_{i};\boldsymbol{\beta}_{p,1},\boldsymbol{\beta}_{\theta},\boldsymbol{\vartheta}_{s})-f(T_{i},\delta_{i}\mid \boldsymbol{b}_{i};\boldsymbol{\beta}_{p,2},\boldsymbol{\beta}_{\theta},\boldsymbol{\vartheta}_{s})|\\
&\lesssim |f(\boldsymbol{y}_{i}\mid \boldsymbol{b}_{i};\boldsymbol{\beta}_{p,1},\boldsymbol{\beta}_{\theta})-f(\boldsymbol{y}_{i}\mid \boldsymbol{b}_{i};\boldsymbol{\beta}_{p,2},\boldsymbol{\beta}_{\theta})|\exp\{c_{5}+c_{6}(|\boldsymbol{b}_{pi}|+|\boldsymbol{b}_{\theta i}|)\}\\
&\ \ \ \ \times\exp\left[-\exp\{-c_{9}-c_{10}(|\boldsymbol{b}_{pi}|+|\boldsymbol{b}_{\theta i}|)\}\right]\\
&+|f(T_{i},\delta_{i}\mid \boldsymbol{b}_{i};\boldsymbol{\beta}_{p,1},\boldsymbol{\beta}_{\theta},\boldsymbol{\vartheta}_{s})-f(T_{i},\delta_{i}\mid \boldsymbol{b}_{i};\boldsymbol{\beta}_{p,2},\boldsymbol{\beta}_{\theta},\boldsymbol{\vartheta}_{s})|\exp(c_{3}+c_{4}|\boldsymbol{b}_{\theta i}|).
\end{align*}
Similar to the derivation which finds the upper bound for $f(\boldsymbol{y}_{i}\mid \boldsymbol{b}_{i};\boldsymbol{\beta})$, we can prove that there exist positive constants $c_{11}$ and $c_{12}$ such that
\begin{align*}
&\prod_{l\not=j}\prod_{k=0}^{y_{il}-1}\left\{k+\frac{p_{il}(\boldsymbol{b}_{pi},\boldsymbol{\beta}_{p})}{\theta_{il}(\boldsymbol{b}_{\theta i},\boldsymbol{\beta}_{\theta})}\right\}\prod_{k=0}^{m-y_{il}-1}\left\{k+\frac{1-p_{il}(\boldsymbol{b}_{pi},\boldsymbol{\beta}_{p})}{\theta_{il}(\boldsymbol{b}_{\theta i},\boldsymbol{\beta}_{\theta})}\right\}\prod_{k=0}^{m-1}\left\{k+\frac{1}{\theta_{il}(\boldsymbol{b}_{\theta i},\boldsymbol{\beta}_{\theta})}\right\}^{-1}\\
&\lesssim\exp(c_{11}+c_{12}|\boldsymbol{b}_{\theta i}|),\\
&\prod_{l\not= k}\left\{l+\frac{p_{ij}(\boldsymbol{b}_{pi},\boldsymbol{\beta}_{p})}{\theta_{ij}(\boldsymbol{b}_{\theta i},\boldsymbol{\beta}_{\theta})}\right\}\prod_{l=0}^{m-y_{ij}-1}\left\{l+\frac{1-p_{ij}(\boldsymbol{b}_{pi},\boldsymbol{\beta}_{p})}{\theta_{ij}(\boldsymbol{b}_{\theta i},\boldsymbol{\beta}_{\theta})}\right\}\prod_{l=0}^{m-1}\left\{l+\frac{1}{\theta_{ij}(\boldsymbol{b}_{\theta i},\boldsymbol{\beta}_{\theta})}\right\}^{-1}\\
&\lesssim \exp(c_{11}+c_{12}|\boldsymbol{b}_{\theta i}|),\\
&\prod_{l=0}^{y_{ij}-1}\left\{l+\frac{p_{ij}(\boldsymbol{b}_{pi},\boldsymbol{\beta}_{p})}{\theta_{ij}(\boldsymbol{b}_{\theta i},\boldsymbol{\beta}_{\theta})}\right\}\prod_{l\not =k}^{m-y_{ij}-1}\left\{l+\frac{1-p_{ij}(\boldsymbol{b}_{pi},\boldsymbol{\beta}_{p})}{\theta_{ij}(\boldsymbol{b}_{\theta i},\boldsymbol{\beta}_{\theta})}\right\}\prod_{l=0}^{m-1}\left\{l+\frac{1}{\theta_{ij}(\boldsymbol{b}_{\theta i},\boldsymbol{\beta}_{\theta})}\right\}^{-1}\\
&\lesssim \exp(c_{11}+c_{12}|\boldsymbol{b}_{\theta i}|).
\end{align*}
Define $\dot{p}_{ij}(\boldsymbol{b}_{pi},\boldsymbol{\beta}_{p})$ as the derivative of $p_{ij}(\boldsymbol{b}_{pi},\boldsymbol{\beta}_{p})$ with respect to $\boldsymbol{\beta}_{p}$ and $\dot{\theta}_{ij}(\boldsymbol{b}_{\theta i},\boldsymbol{\beta}_{\theta})$ as the derivative of $\theta_{ij}(\boldsymbol{b}_{\theta i},\boldsymbol{\beta}_{\theta})$ with respect to $\boldsymbol{\beta}_{\theta}$, we know that there exist some constants $c_{13}$ to $c_{16}$ such that
\begin{align*}
\left|\left|\dot{p}_{ij}(\boldsymbol{b}_{pi},\boldsymbol{\beta}_{p})\right|\right|_{2}&=\left|\left|\frac{\partial }{\partial\boldsymbol{\beta}_{p}}\left[\frac{\exp\{\boldsymbol{x}_{pi}^{\rm T}(t_{ij})\boldsymbol{\beta}_{p}+\boldsymbol{z}_{pi}^{\rm T}(t_{ij})\boldsymbol{b}_{pi}\}}{1+\exp\{\boldsymbol{x}_{pi}^{\rm T}(t_{ij})\boldsymbol{\beta}_{p}+\boldsymbol{z}_{pi}^{\rm T}(t_{ij})\boldsymbol{b}_{pi}\}}\right]\right|\right|_{2}\\
&=\left|\left|\frac{\boldsymbol{x}_{pi}(t_{ij})\exp\{\boldsymbol{x}_{pi}^{\rm T}(t_{ij})\boldsymbol{\beta}_{p}+\boldsymbol{z}_{pi}^{\rm T}(t_{ij})\boldsymbol{b}_{pi}\}}{[1+\exp\{\boldsymbol{x}_{pi}^{\rm T}(t_{ij})\boldsymbol{\beta}_{p}+\boldsymbol{z}_{pi}^{\rm T}(t_{ij})\boldsymbol{b}_{pi}\}]^{2}}\right|\right|_{2}\\
&\leq\left|\left|\boldsymbol{x}_{pi}(t_{ij})\exp\{\boldsymbol{x}_{pi}^{\rm T}(t_{ij})\boldsymbol{\beta}_{p}+\boldsymbol{z}_{pi}^{\rm T}(t_{ij})\boldsymbol{b}_{pi}\}\right|\right|_{2}\\
&\lesssim \exp(c_{13}+c_{14}|\boldsymbol{b}_{pi}|),\\
||\dot{\theta}_{ij}(\boldsymbol{b}_{\theta i},\boldsymbol{\beta}_{\theta})||_{2}&=\left|\left|\frac{\partial }{\partial \boldsymbol{\beta}_{\theta}}\left[\exp\{\boldsymbol{x}_{\theta i}^{\rm T}(t_{ij})\boldsymbol{\beta}_{\theta}+z_{\theta i}^{\rm T}(t_{ij})\boldsymbol{b}_{\theta i}\}\right]\right|\right|_{2}\\
&=\left|\left|\boldsymbol{x}_{\theta i}(t_{ij})\exp\{\boldsymbol{x}_{\theta i}^{\rm T}(t_{ij})\boldsymbol{\beta}_{\theta}+z_{\theta i}^{\rm T}(t_{ij})\boldsymbol{b}_{\theta i}\}\right|\right|_{2}\\
&\lesssim\exp(c_{15}+c_{16}|\boldsymbol{b}_{\theta i}|).
\end{align*}
Then, there exist some constants $c_{17}$ to $c_{20}$ such that
\begin{align*}
&\left|\left|\frac{\partial f(\boldsymbol{y}_{i}\mid \boldsymbol{b}_{i};\boldsymbol{\beta}_{p},\boldsymbol{\beta}_{\theta})}{\partial\boldsymbol{\beta}_{p}}\right|\right|_{2}\\
&\lesssim \sum_{j=1}^{n_{i}}\left|\left|\frac{\partial}{\partial\boldsymbol{\beta}_{p}}\left[\begin{aligned}
&\prod_{k=0}^{y_{ij}-1}\left\{k+\frac{p_{ij}(\boldsymbol{b}_{pi},\boldsymbol{\beta}_{p})}{\theta_{ij}(\boldsymbol{b}_{\theta i},\boldsymbol{\beta}_{\theta})}\right\}\prod_{k=0}^{m-y_{ij}-1}\left\{k+\frac{1-p_{ij}(\boldsymbol{b}_{pi},\boldsymbol{\beta}_{p})}{\theta_{ij}(\boldsymbol{b}_{\theta i},\boldsymbol{\beta}_{\theta})}\right\}\\
&\qquad\prod_{k=0}^{m-1}\left\{k+\frac{1}{\theta_{ij}(\boldsymbol{b}_{\theta i},\boldsymbol{\beta}_{\theta})}\right\}^{-1}
\end{aligned}\right]\right|\right|_{2}\\
&\ \ \times\prod_{l\not=j}\prod_{k=0}^{y_{il}-1}\left\{k+\frac{p_{il}(\boldsymbol{b}_{pi},\boldsymbol{\beta}_{p})}{\theta_{il}(\boldsymbol{b}_{\theta i},\boldsymbol{\beta}_{\theta})}\right\}\prod_{k=0}^{m-y_{il}-1}\left\{k+\frac{1-p_{il}(\boldsymbol{b}_{pi},\boldsymbol{\beta}_{p})}{\theta_{il}(\boldsymbol{b}_{\theta i},\boldsymbol{\beta}_{\theta})}\right\}\prod_{k=0}^{m-1}\left\{k+\frac{1}{\theta_{il}(\boldsymbol{b}_{\theta i},\boldsymbol{\beta}_{\theta})}\right\}^{-1}\\
&\lesssim\sum_{j=1}^{n_{i}} \exp(c_{11}+c_{12}|\boldsymbol{b}_{\theta i}|)\\
&\ \ \times\left|\left|\frac{\partial}{\partial\boldsymbol{\beta}_{p}}\left[\begin{aligned}
&\prod_{k=0}^{y_{ij}-1}\left\{k+\frac{p_{ij}(\boldsymbol{b}_{pi},\boldsymbol{\beta}_{p})}{\theta_{ij}(\boldsymbol{b}_{\theta i},\boldsymbol{\beta}_{\theta})}\right\}\prod_{k=0}^{m-y_{ij}-1}\left\{k+\frac{1-p_{ij}(\boldsymbol{b}_{pi},\boldsymbol{\beta}_{p})}{\theta_{ij}(\boldsymbol{b}_{\theta i},\boldsymbol{\beta}_{\theta})}\right\}\\
&\qquad\prod_{k=0}^{m-1}\left\{k+\frac{1}{\theta_{ij}(\boldsymbol{b}_{\theta i},\boldsymbol{\beta}_{\theta})}\right\}^{-1}
\end{aligned}\right]\right|\right|_{2}\\
&\leq\sum_{j=1}^{n_{i}}\exp(c_{11}+c_{12}|\boldsymbol{b}_{\theta i}|)\\
&\ \ \times\sum_{k=0}^{y_{ij}-1}\left|\left|\begin{aligned}
&\frac{\dot{p}_{ij}(\boldsymbol{b}_{pi},\boldsymbol{\beta}_{p})}{\theta_{ij}(\boldsymbol{b}_{\theta i},\boldsymbol{\beta}_{\theta})}\prod_{l\not= k}\left\{l+\frac{p_{ij}(\boldsymbol{b}_{pi},\boldsymbol{\beta}_{p})}{\theta_{ij}(\boldsymbol{b}_{\theta i},\boldsymbol{\beta}_{\theta})}\right\}\\
&\qquad\prod_{l=0}^{m-y_{ij}-1}\left\{l+\frac{1-p_{ij}(\boldsymbol{b}_{pi},\boldsymbol{\beta}_{p})}{\theta_{ij}(\boldsymbol{b}_{\theta i},\boldsymbol{\beta}_{\theta})}\right\}\prod_{l=0}^{m-1}\left\{l+\frac{1}{\theta_{ij}(\boldsymbol{b}_{\theta i},\boldsymbol{\beta}_{\theta})}\right\}^{-1}
\end{aligned}\right|\right|_{2}\\
&+\sum_{j=1}^{n_{i}}\exp(c_{11}+c_{12}|\boldsymbol{b}_{\theta i}|)\\
&\times\sum_{k=0}^{m-y_{ij}-1}\left|\left|\begin{aligned}
&\frac{\dot{p}_{ij}(\boldsymbol{b}_{pi},\boldsymbol{\beta}_{p})}{\theta_{ij}(\boldsymbol{b}_{\theta i},\boldsymbol{\beta}_{\theta})}\prod_{l=0}^{y_{ij}-1}\left\{l+\frac{p_{ij}(\boldsymbol{b}_{pi},\boldsymbol{\beta}_{p})}{\theta_{ij}(\boldsymbol{b}_{\theta i},\boldsymbol{\beta}_{\theta})}\right\}\\
&\qquad\prod_{l\not =k}^{m-y_{ij}-1}\left\{l+\frac{1-p_{ij}(\boldsymbol{b}_{pi},\boldsymbol{\beta}_{p})}{\theta_{ij}(\boldsymbol{b}_{\theta i},\boldsymbol{\beta}_{\theta})}\right\}\prod_{l=0}^{m-1}\left\{l+\frac{1}{\theta_{ij}(\boldsymbol{b}_{\theta i},\boldsymbol{\beta}_{\theta})}\right\}^{-1}
\end{aligned}\right|\right|_{2}\\
&\lesssim\sum_{j=1}^{n_{i}}\exp(c_{17}+c_{18}|\boldsymbol{b}_{\theta i}|)\left\{\sum_{k=0}^{y_{ij}-1}\left|\left|\frac{\dot{p}_{ij}(\boldsymbol{b}_{pi},\boldsymbol{\beta}_{p})}{\theta_{ij}(\boldsymbol{b}_{\theta i},\boldsymbol{\beta}_{\theta})}\right|\right|_{2}+\sum_{k=0}^{m-y_{ij}-1}\left|\left|\frac{\dot{p}_{ij}(\boldsymbol{b}_{pi},\boldsymbol{\beta}_{p})}{\theta_{ij}(\boldsymbol{b}_{\theta i},\boldsymbol{\beta}_{\theta})}\right|\right|_{2}\right\}\\
&\lesssim\sum_{j=1}^{n_{i}}\exp(c_{17}+c_{18}|\boldsymbol{b}_{\theta i}|)m\left|\left|\frac{\dot{p}_{ij}(\boldsymbol{b}_{pi},\boldsymbol{\beta}_{p})}{\theta_{ij}(\boldsymbol{b}_{\theta i},\boldsymbol{\beta}_{\theta})}\right|\right|_{2}\\
&\lesssim \exp\{c_{19}+c_{20}(|\boldsymbol{b}_{pi}|+|\boldsymbol{b}_{\theta i}|)\}.
\end{align*}
Applying Taylor expansion to $f(\boldsymbol{y}_{i}\mid \boldsymbol{b}_{i};\boldsymbol{\beta}_{p,1},\boldsymbol{\beta}_{\theta})$ around $\boldsymbol{\beta}_{p}=\boldsymbol{\beta}_{p,2}$, we obtain that
\begin{align*}
|f(\boldsymbol{y}_{i}\mid \boldsymbol{b}_{i};\boldsymbol{\beta}_{p,1},\boldsymbol{\beta}_{\theta})-f(\boldsymbol{y}_{i}\mid \boldsymbol{b}_{i};\boldsymbol{\beta}_{p,2},\boldsymbol{\beta}_{\theta})|&=\left|\frac{\partial f(\boldsymbol{y}_{i}\mid \boldsymbol{b}_{i};\bar{\boldsymbol{\beta}}_{p},\boldsymbol{\beta}_{\theta})}{\partial\boldsymbol{\beta}_{p}}(\boldsymbol{\beta}_{p,1}-\boldsymbol{\beta}_{p,2})\right|\\
&\leq\left|\left|\frac{\partial f(\boldsymbol{y}_{i}\mid \boldsymbol{b}_{i};\bar{\boldsymbol{\beta}}_{p},\boldsymbol{\beta}_{\theta})}{\partial\boldsymbol{\beta}_{p}}\right|\right|_{2} ||\boldsymbol{\beta}_{p,1}-\boldsymbol{\beta}_{p,2}||_{2}\\
&\leq \exp\{c_{19}+c_{20}(|\boldsymbol{b}_{pi}|+|\boldsymbol{b}_{\theta i}|)\}||\boldsymbol{\beta}_{p,1}-\boldsymbol{\beta}_{p,2}||_{2}
\end{align*}
where $\bar{\boldsymbol{\beta}}_{p}$ is between $\boldsymbol{\beta}_{p,1}$ and $\boldsymbol{\beta}_{p,2}$. Again by Taylor expansion, there exist some positive constants $c_{21}$ and $c_{22}$ such that
\begin{align*}
&\left|\left[h_{0}(T_{i};\boldsymbol{\xi})\exp\{\boldsymbol{w}_{i}^{\rm T}\boldsymbol{\gamma}+\alpha_{1}\eta_{i}(T_{i},\boldsymbol{b}_{pi};\boldsymbol{\beta}_{p ,1})+\alpha_{2}\pi_{i}(T_{i},\boldsymbol{b}_{\theta i};\boldsymbol{\beta}_{\theta})\}\right]^{\delta_{i}}\right.\\
&\left.-\left[h_{0}(T_{i};\boldsymbol{\xi})\exp\{\boldsymbol{w}_{i}^{\rm T}\boldsymbol{\gamma}+\alpha_{1}\eta_{i}(T_{i},\boldsymbol{b}_{pi};\boldsymbol{\beta}_{p,2})+\alpha_{2}\pi_{i}(T_{i},\boldsymbol{b}_{\theta i};\boldsymbol{\beta}_{\theta})\}\right]^{\delta_{i}}\right|\\
&\leq h_{0}(T_{i};\boldsymbol{\xi})^{\delta_{i}}\exp\{\boldsymbol{w}_{i}^{\rm T}\boldsymbol{\gamma}+\alpha_{1}\eta_{i}(T_{i},\boldsymbol{b}_{pi};\bar{\beta}_{p })+\alpha_{2}\pi_{i}(T_{i},\boldsymbol{b}_{\theta i};\boldsymbol{\beta}_{\theta})\}|\alpha_{1}\boldsymbol{x}_{pi}^{\rm T}(T_{i})(\boldsymbol{\beta}_{p,1}-\boldsymbol{\beta}_{p,2})|\\
&\leq\exp\{c_{21}+c_{22}(|\boldsymbol{b}_{pi}|+|\boldsymbol{b}_{\theta i}|)\}||\boldsymbol{\beta}_{p,1}-\boldsymbol{\beta}_{p,2}||_{2},
\end{align*}
and there exist some positive constants $c_{23}$ and $c_{24}$ such that
\begin{align*}
&\left|\exp\left[-\int_{0}^{T_{i}}\exp\{\boldsymbol{w}_{i}^{\rm T}\boldsymbol{\gamma}+\alpha_{1}\eta_{i}(s,\boldsymbol{b}_{pi};\boldsymbol{\beta}_{p,1})+\alpha_{2}\pi_{i}(s,\boldsymbol{b}_{\theta i};\boldsymbol{\beta}_{\theta})\}h_{0}(s;\boldsymbol{\xi})ds\right]\right.\\
&\left.-\exp\left[-\int_{0}^{T_{i}}\exp\{\boldsymbol{w}_{i}^{\rm T}\boldsymbol{\gamma}+\alpha_{1}\eta_{i}(s,\boldsymbol{b}_{pi};\boldsymbol{\beta}_{p,2})+\alpha_{2}\pi_{i}(s,\boldsymbol{b}_{\theta i};\boldsymbol{\beta}_{\theta})\}h_{0}(s;\boldsymbol{\xi})ds\right]\right|\\
&\leq \exp\left[-\int_{0}^{T_{i}}\exp\{\boldsymbol{w}_{i}^{\rm T}\boldsymbol{\gamma}+\alpha_{1}\eta_{i}(s,\boldsymbol{b}_{pi};\bar{\boldsymbol{\beta}}_{p})+\alpha_{2}\pi_{i}(s,\boldsymbol{b}_{\theta i};\boldsymbol{\beta}_{\theta})\}h_{0}(s;\boldsymbol{\xi})ds\right]\\
&\times \left[\int_{0}^{T_{i}}\exp\{\boldsymbol{w}_{i}^{\rm T}\boldsymbol{\gamma}+\alpha_{1}\eta_{i}(s,\boldsymbol{b}_{pi};\bar{\boldsymbol{\beta}}_{p})+\alpha_{2}\pi_{i}(s,\boldsymbol{b}_{\theta i};\boldsymbol{\beta}_{\theta})\}|\alpha_{1}\boldsymbol{x}_{pi}^{\rm T}(s)(\boldsymbol{\beta}_{p,1}-\boldsymbol{\beta}_{p,2})|h_{0}(s;\boldsymbol{\xi})ds\right]\\
&\leq \exp\left[-\exp\{-c_{9}-c_{10}(|\boldsymbol{b}_{pi}|+|\boldsymbol{b}_{\theta i}|)\}\right]\exp\{c_{23}+c_{24}(|\boldsymbol{b}_{pi}|+|\boldsymbol{b}_{\theta i}|)\}||\boldsymbol{\beta}_{p,1}-\boldsymbol{\beta}_{p,2}||_{2}\\
&\leq \exp\{c_{23}+c_{24}(|\boldsymbol{b}_{pi}|+|\boldsymbol{b}_{\theta i}|)\}||\boldsymbol{\beta}_{p,1}-\boldsymbol{\beta}_{p,2}||_{2}.
\end{align*}
Therefore, there are some positive constants $c_{25}$ and $c_{26}$ such that
\begin{align*}
&|f(T_{i},\delta_{i}\mid \boldsymbol{b}_{i};\boldsymbol{\beta}_{p,1},\boldsymbol{\beta}_{\theta},\boldsymbol{\vartheta}_{s})-f(T_{i},\delta_{i}\mid \boldsymbol{b}_{i};\boldsymbol{\beta}_{p,2},\boldsymbol{\beta}_{\theta},\boldsymbol{\vartheta}_{s})|\\
&\leq \left|\left[h_{0}(T_{i};\boldsymbol{\xi})\exp\{\boldsymbol{w}_{i}^{\rm T}\boldsymbol{\gamma}+\alpha_{1}\eta_{i}(T_{i},\boldsymbol{b}_{pi};\boldsymbol{\beta}_{p ,1})+\alpha_{2}\pi_{i}(T_{i},\boldsymbol{b}_{\theta i};\boldsymbol{\beta}_{\theta})\}\right]^{\delta_{i}}\right.\\
&\left. -\left[h_{0}(T_{i};\boldsymbol{\xi})\exp\{\boldsymbol{w}_{i}^{\rm T}\boldsymbol{\gamma}+\alpha_{1}\eta_{i}(T_{i},\boldsymbol{b}_{pi};\boldsymbol{\beta}_{p,2})+\alpha_{2}\pi_{i}(T_{i},\boldsymbol{b}_{\theta i};\boldsymbol{\beta}_{\theta})\}\right]^{\delta_{i}}\right|\\
&\times \exp\left[-\int_{0}^{T_{i}}\exp\{\boldsymbol{w}_{i}^{\rm T}\boldsymbol{\gamma}+\alpha_{1}\eta_{i}(s,\boldsymbol{b}_{pi};\boldsymbol{\beta}_{p,1})+\alpha_{2}\pi_{i}(s,\boldsymbol{b}_{\theta i};\boldsymbol{\beta}_{\theta})\}h_{0}(s;\boldsymbol{\xi})ds\right]\\
&+\left[h_{0}(T_{i};\boldsymbol{\xi})\exp\{\boldsymbol{w}_{i}^{\rm T}\boldsymbol{\gamma}+\alpha_{1}\eta_{i}(T_{i},\boldsymbol{b}_{pi};\boldsymbol{\beta}_{p,2})+\alpha_{2}\pi_{i}(T_{i},\boldsymbol{b}_{\theta i};\boldsymbol{\beta}_{\theta})\}\right]^{\delta_{i}}\\
&\times\left|\exp\left[-\int_{0}^{T_{i}}\exp\{\boldsymbol{w}_{i}^{\rm T}\boldsymbol{\gamma}+\alpha_{1}\eta_{i}(s,\boldsymbol{b}_{pi};\boldsymbol{\beta}_{p,1})+\alpha_{2}\pi_{i}(s,\boldsymbol{b}_{\theta i};\boldsymbol{\beta}_{\theta})\}h_{0}(s;\boldsymbol{\xi})ds\right]\right.\\
&\left.-\exp\left[-\int_{0}^{T_{i}}\exp\{\boldsymbol{w}_{i}^{\rm T}\boldsymbol{\gamma}+\alpha_{1}\eta_{i}(s,\boldsymbol{b}_{pi};\boldsymbol{\beta}_{p,2})+\alpha_{2}\pi_{i}(s,\boldsymbol{b}_{\theta i};\boldsymbol{\beta}_{\theta})\}h_{0}(s;\boldsymbol{\xi})ds\right]\right|\\
&\leq \exp\{c_{21}+c_{22}(|\boldsymbol{b}_{pi}|+|\boldsymbol{b}_{\theta i}|)\}||\boldsymbol{\beta}_{p,1}-\boldsymbol{\beta}_{p,2}||_{2}\exp\left[-\exp\{-c_{9}-c_{10}(|\boldsymbol{b}_{pi}|+|\boldsymbol{b}_{\theta i}|)\}\right]\\
&+\exp\{c_{23}+c_{24}(|\boldsymbol{b}_{pi}|+|\boldsymbol{b}_{\theta i}|)\}||\boldsymbol{\beta}_{p,1}-\boldsymbol{\beta}_{p,2}||_{2}\\
&\leq \exp\{c_{25}+c_{26}(|\boldsymbol{b}_{pi}|+|\boldsymbol{b}_{\theta i}|)\}||\boldsymbol{\beta}_{p,1}-\boldsymbol{\beta}_{p,2}||_{2}.
\end{align*}
Then, there exist some positive constants $c_{27}$ and $c_{28}$ such that
\begin{align*}
&|f(\boldsymbol{y}_{i}\mid \boldsymbol{b}_{i};\boldsymbol{\beta}_{p,1},\boldsymbol{\beta}_{\theta})f(T_{i},\delta_{i}\mid \boldsymbol{b}_{i};\boldsymbol{\beta}_{p,1},\boldsymbol{\beta}_{\theta},\boldsymbol{\vartheta}_{s})-f(\boldsymbol{y}_{i}\mid \boldsymbol{b}_{i};\boldsymbol{\beta}_{p,2},\boldsymbol{\beta}_{\theta})f(T_{i},\delta_{i}\mid \boldsymbol{b}_{i};\boldsymbol{\beta}_{p,2},\boldsymbol{\beta}_{\theta},\boldsymbol{\vartheta}_{s})\}|\\
&\lesssim |f(\boldsymbol{y}_{i}\mid \boldsymbol{b}_{i};\boldsymbol{\beta}_{p,1},\boldsymbol{\beta}_{\theta})-f(\boldsymbol{y}_{i}\mid \boldsymbol{b}_{i};\boldsymbol{\beta}_{p,2},\boldsymbol{\beta}_{\theta})|\exp\{c_{5}+c_{6}(|\boldsymbol{b}_{pi}|+|\boldsymbol{b}_{\theta i}|)\}\\
&\qquad\exp\left[-\exp\{-c_{9}-c_{10}(|\boldsymbol{b}_{pi}|+|\boldsymbol{b}_{\theta i}|)\}\right]\\
&+|f(T_{i},\delta_{i}\mid \boldsymbol{b}_{i};\boldsymbol{\beta}_{p,1},\boldsymbol{\beta}_{\theta},\boldsymbol{\vartheta}_{s})-f(T_{i},\delta_{i}\mid \boldsymbol{b}_{i};\boldsymbol{\beta}_{p,2},\boldsymbol{\beta}_{\theta},\boldsymbol{\vartheta}_{s})|\exp(c_{3}+c_{4}|\boldsymbol{b}_{\theta i}|)\\
&\leq  \exp\{c_{5}+c_{19}+(c_{6}+c_{20})(|\boldsymbol{b}_{pi}|+|\boldsymbol{b}_{\theta i}|)\}||\boldsymbol{\beta}_{p,1}-\boldsymbol{\beta}_{p,2}||_{2}\\
&+ \exp\{c_{3}+c_{25}+(c_{4}+c_{26})(|\boldsymbol{b}_{pi}|+|\boldsymbol{b}_{\theta i}|)\}||\boldsymbol{\beta}_{p,1}-\boldsymbol{\beta}_{p,2}||_{2}\\
&\lesssim \exp\{c_{27}+c_{28}(|\boldsymbol{b}_{pi}|+|\boldsymbol{b}_{\theta i}|)\}||\boldsymbol{\beta}_{p,1}-\boldsymbol{\beta}_{p,2}||_{2},
\end{align*}
which implies that there exists some positive constant $c_{30}$ such that
\begin{align*}
&|L(\boldsymbol{\beta}_{p,1},\boldsymbol{\beta}_{\theta},\boldsymbol{\tau},\boldsymbol{\zeta},\boldsymbol{\vartheta}_{s},\boldsymbol{O}_{i})-L(\boldsymbol{\beta}_{p,2},\boldsymbol{\beta}_{\theta},\boldsymbol{\tau},\boldsymbol{\zeta},\boldsymbol{\vartheta}_{s},\boldsymbol{O}_{i})|\\
&\leq \int_{\boldsymbol{b}_{i}}\left|\left\{\begin{aligned}
&f(\boldsymbol{y}_{i}\mid \boldsymbol{b}_{i};\boldsymbol{\beta}_{p,1},\boldsymbol{\beta}_{\theta})f(T_{i},\delta_{i}\mid \boldsymbol{b}_{i};\boldsymbol{\beta}_{p,1},\boldsymbol{\beta}_{\theta},\boldsymbol{\vartheta}_{s})\\
&\qquad-f(\boldsymbol{y}_{i}\mid \boldsymbol{b}_{i};\boldsymbol{\beta}_{p,2},\boldsymbol{\beta}_{\theta})f(T_{i},\delta_{i}\mid \boldsymbol{b}_{i};\boldsymbol{\beta}_{p,2},\boldsymbol{\beta}_{\theta},\boldsymbol{\vartheta}_{s})
\end{aligned}\right\}\right|\\
&\ \ \ \ \times f(\boldsymbol{b}_{i};\boldsymbol{\tau},\boldsymbol{\zeta})d\boldsymbol{b}_{i}\\
&\lesssim ||\boldsymbol{\beta}_{p,1}-\boldsymbol{\beta}_{p,2}||_{2}\int_{\boldsymbol{b}_{i}} \exp\{c_{27}+c_{28}(|\boldsymbol{b}_{pi}|+|\boldsymbol{b}_{\theta i}|)\}f(\boldsymbol{b}_{i};\boldsymbol{\tau},\boldsymbol{\zeta})d\boldsymbol{b}_{i}\\
&=||\boldsymbol{\beta}_{p,1}-\boldsymbol{\beta}_{p,2}||_{2}E\left[\exp\{c_{27}+c_{28}(|\boldsymbol{b}_{pi}|+|\boldsymbol{b}_{\theta i}|)\}\right]\\
&\leq c_{30}||\boldsymbol{\beta}_{p,1}-\boldsymbol{\beta}_{p,2}||_{2}.
\end{align*}
Similarly, for any two different $(\boldsymbol{\beta}_{\theta,1},\boldsymbol{\gamma}_{,1},\alpha_{1,1},\alpha_{2,1},\boldsymbol{\xi}_{,1})$ and $(\boldsymbol{\beta}_{\theta,2},\boldsymbol{\gamma}_{2},\alpha_{1,2},\alpha_{2,2},\boldsymbol{\xi}_{,2})$ in the parameter space of $(\boldsymbol{\beta}_{\theta},\boldsymbol{\vartheta}_{s})$, we can prove that there exists some positive constant $c_{31}$ such that
\begin{align*}
&|L(\boldsymbol{\beta}_{p},\boldsymbol{\beta}_{\theta,1},\boldsymbol{\tau},\boldsymbol{\zeta},\boldsymbol{\gamma}_{,1},\alpha_{1,1},\alpha_{2,1},\boldsymbol{\xi}_{,1},\boldsymbol{O}_{i})-L(\boldsymbol{\beta}_{p},\boldsymbol{\beta}_{\theta,2},\boldsymbol{\tau},\boldsymbol{\zeta},\boldsymbol{\gamma}_{,2},\alpha_{1,2},\alpha_{2,2},\boldsymbol{\xi}_{,2},\boldsymbol{O}_{i})|\\
&\leq c_{31}\left(||\boldsymbol{\beta}_{\theta ,1}-\boldsymbol{\beta}_{\theta,2}||_{2}+||\boldsymbol{\gamma}_{,1}-\boldsymbol{\gamma}_{,2}||_{2}+|\alpha_{1,1}-\alpha_{1,2}|+|\alpha_{2,1}-\alpha_{2,2}|+||\boldsymbol{\xi}_{,1}-\boldsymbol{\xi}_{,2}||_{2}\right).
\end{align*}
For any two different $(\boldsymbol{\tau}_{,1},\boldsymbol{\zeta}_{,1})$ and $(\tau_{,2},\boldsymbol{\zeta}_{,2})$ in the parameter space of $(\boldsymbol{\tau},\boldsymbol{\zeta})$, Conditions C.1 and C.2, Taylor expansion and Proposition 3 in Archakov I and Hansen's paper imply that there exist some positive constants $c_{32}$ and $c_{33}$ such that
\begin{align*}
&|f(\boldsymbol{b}_{i};\boldsymbol{\tau}_{,1},\boldsymbol{\zeta}_{,1})-f(\boldsymbol{b}_{i};\boldsymbol{\tau}_{,2},\boldsymbol{\zeta}_{,2})|\\
&\lesssim\left|\left|\frac{\partial}{\partial (\boldsymbol{\tau}^{\rm T},\boldsymbol{\zeta}^{\rm T})^{\rm T}}\left[\frac{1}{(2\pi)^{q/2}|\boldsymbol{D}(\bar{\boldsymbol{\tau}},\bar{\boldsymbol{\zeta}})|^{1/2}}\exp\left\{-\frac{1}{2}\boldsymbol{b}_{i}^{\rm T}\boldsymbol{D}^{-1}(\bar{\boldsymbol{\tau}},\bar{\boldsymbol{\zeta}})\boldsymbol{b}_{i}\right\}\right]\right|\right|_{2}\\
&\qquad(||\boldsymbol{\tau}_{,1}-\boldsymbol{\tau}_{,2}||_{2}+||\boldsymbol{\zeta}_{,1}-\boldsymbol{\zeta}_{,2}||_{2})\\
&=\left|-\frac{1}{2(2\pi)^{q/2}}|\boldsymbol{D}(\bar{\boldsymbol{\tau}},\bar{\boldsymbol{\zeta}})|^{-1/2}\text{tr}\left\{\boldsymbol{D}^{-1}(\bar{\boldsymbol{\tau}},\bar{\boldsymbol{\zeta}})\frac{\partial \boldsymbol{D}(\bar{\boldsymbol{\tau}},\bar{\boldsymbol{\zeta}})}{\partial (\boldsymbol{\tau}^{\rm T},\boldsymbol{\zeta}^{\rm T})^{\rm T}}\right\}\right|\exp\left\{-\frac{1}{2}\boldsymbol{b}_{i}^{\rm T}\boldsymbol{D}^{-1}(\bar{\boldsymbol{\tau}},\bar{\boldsymbol{\zeta}})\boldsymbol{b}_{i}\right\}\\
&\ \ \times (||\boldsymbol{\tau}_{,1}-\boldsymbol{\tau}_{,2}||_{2}+||\boldsymbol{\zeta}_{,1}-\boldsymbol{\zeta}_{,2}||_{2})\\
&+\left|\frac{1}{(2\pi)^{q/2}|\boldsymbol{D}(\bar{\boldsymbol{\tau}},\bar{\boldsymbol{\zeta}})|^{1/2}}\exp\left\{-\frac{1}{2}\boldsymbol{b}_{i}^{\rm T}\boldsymbol{D}^{-1}(\bar{\boldsymbol{\tau}},\bar{\boldsymbol{\zeta}})\boldsymbol{b}_{i}\right\}\frac{1}{2}\boldsymbol{b}_{i}^{\rm T}\boldsymbol{D}^{-1}(\bar{\boldsymbol{\tau}},\bar{\boldsymbol{\zeta}})\frac{\partial \boldsymbol{D}(\bar{\boldsymbol{\tau}},\bar{\boldsymbol{\zeta}})}{\partial (\boldsymbol{\tau}^{\rm T},\boldsymbol{\zeta}^{\rm T})^{\rm T}}\boldsymbol{D}^{-1}(\bar{\boldsymbol{\tau}},\bar{\boldsymbol{\zeta}})\boldsymbol{b}_{i}\right|\\
&\ \ \times(||\boldsymbol{\tau}_{,1}-\boldsymbol{\tau}_{,2}||_{2}+||\boldsymbol{\zeta}_{,1}-\boldsymbol{\zeta}_{,2}||_{2})\\
&\lesssim c_{32}\frac{1}{(2\pi)^{q/2}|\boldsymbol{D}(\bar{\boldsymbol{\tau}},\bar{\boldsymbol{\zeta}})|^{1/2}}\exp\left\{-\frac{1}{2}\boldsymbol{b}_{i}^{\rm T}\boldsymbol{D}^{-1}(\bar{\boldsymbol{\tau}},\bar{\boldsymbol{\zeta}})\boldsymbol{b}_{i}\right\}(||\boldsymbol{\tau}_{,1}-\boldsymbol{\tau}_{,2}||_{2}+||\boldsymbol{\zeta}_{,1}-\boldsymbol{\zeta}_{,2}||_{2})\\
&+c_{33}\frac{1}{(2\pi)^{q/2}|\boldsymbol{D}(\bar{\boldsymbol{\tau}},\bar{\boldsymbol{\zeta}})|^{1/2}}\exp\left\{-\frac{1}{2}\boldsymbol{b}_{i}^{\rm T}\boldsymbol{D}^{-1}(\bar{\boldsymbol{\tau}},\bar{\boldsymbol{\zeta}})\boldsymbol{b}_{i}\right\}\boldsymbol{b}_{i}^{\rm T}\boldsymbol{b}_{i}(||\boldsymbol{\tau}_{1}-\boldsymbol{\tau}_{2}||_{2}+||\boldsymbol{\zeta}_{1}-\boldsymbol{\zeta}_{2}||_{2})\\
&=f(\boldsymbol{b}_{i};\bar{\boldsymbol{\tau}},\bar{\boldsymbol{\zeta}})(||\boldsymbol{\tau}_{,1}-\boldsymbol{\tau}_{,2}||_{2}+||\boldsymbol{\zeta}_{,1}-\boldsymbol{\zeta}_{,2}||_{2})\{c_{32}+c_{33}\boldsymbol{b}_{i}^{\rm T}\boldsymbol{b}_{i}\},
\end{align*}
where $(\bar{\boldsymbol{\tau}},\bar{\boldsymbol{\zeta}})$ is between $(\boldsymbol{\tau}_{,1},\boldsymbol{\zeta}_{,1})$ and $(\boldsymbol{\tau}_{,2},\boldsymbol{\zeta}_{,2})$.\citep{archakov2021new} This implies that there exists some positive constant $c_{34}$ such that
\begin{align*}
&|L(\boldsymbol{\beta}_{p},\boldsymbol{\beta}_{\theta},\boldsymbol{\tau}_{,1},\boldsymbol{\zeta}_{,1},\boldsymbol{\vartheta}_{s},\boldsymbol{O}_{i})-L(\boldsymbol{\beta}_{p},\boldsymbol{\beta}_{\theta},\boldsymbol{\tau}_{,2},\boldsymbol{\zeta}_{,2},\boldsymbol{\vartheta}_{s},\boldsymbol{O}_{i})|\\
&\leq \int_{\boldsymbol{b}_{i}}f(\boldsymbol{y}_{i}\mid \boldsymbol{b}_{i};\boldsymbol{\beta})f(T_{i},\delta_{i}\mid\boldsymbol{b}_{i},\boldsymbol{\beta},\boldsymbol{\vartheta}_{s})|f(\boldsymbol{b}_{i};\boldsymbol{\tau}_{,1},\boldsymbol{\zeta}_{,1})-f(\boldsymbol{b}_{i};\boldsymbol{\tau}_{,2},\boldsymbol{\zeta}_{,2})|d\boldsymbol{b}_{i}\\
&\leq \int_{\boldsymbol{b}_{i}}f(\boldsymbol{y}_{i}\mid \boldsymbol{b}_{i};\boldsymbol{\beta})f(T_{i},\delta_{i}\mid\boldsymbol{b}_{i},\boldsymbol{\beta},\boldsymbol{\vartheta}_{s})f(\boldsymbol{b}_{i};\bar{\boldsymbol{\tau}},\bar{\boldsymbol{\zeta}})(||\boldsymbol{\tau}_{,1}-\boldsymbol{\tau}_{,2}||_{2}+||\boldsymbol{\zeta}_{,1}-\boldsymbol{\zeta}_{,2}||_{2})\{c_{32}+c_{33}\boldsymbol{b}_{i}^{\rm T}\boldsymbol{b}_{i}\}d\boldsymbol{b}_{i}\\
&\lesssim \int_{\boldsymbol{b}_{i}}\exp(c_{3}+c_{4}|\boldsymbol{b}_{\theta i}|)\exp\{c_{5}+c_{6}(|\boldsymbol{b}_{pi}|+|\boldsymbol{b}_{\theta i}|)\}f(\boldsymbol{b}_{i};\bar{\boldsymbol{\tau}},\bar{\boldsymbol{\zeta}})\\
&\ \ \times(||\boldsymbol{\tau}_{,1}-\boldsymbol{\tau}_{,2}||_{2}+||\boldsymbol{\zeta}_{,1}-\boldsymbol{\zeta}_{,2}||_{2})\{c_{32}+c_{33}\boldsymbol{b}_{i}^{\rm T}\boldsymbol{b}_{i}\}d\boldsymbol{b}_{i}\\
&=E\left[\exp(c_{3}+c_{4}|\boldsymbol{b}_{\theta i}|)\exp\{c_{5}+c_{6}(|\boldsymbol{b}_{pi}|+|\boldsymbol{b}_{\theta i}|)\}\{c_{32}+c_{33}\boldsymbol{b}_{i}^{\rm T}\boldsymbol{b}_{i}\}\right](||\boldsymbol{\tau}_{,1}-\boldsymbol{\tau}_{,2}||_{2}+||\boldsymbol{\zeta}_{,1}-\boldsymbol{\zeta}_{,2}||_{2})\\
&\leq c_{34}(||\boldsymbol{\tau}_{,1}-\boldsymbol{\tau}_{,2}||_{2}+||\boldsymbol{\zeta}_{,1}-\boldsymbol{\zeta}_{,2}||_{2}).
\end{align*}
Combining these pieces, we conclude that there exists some constant $c_{35}$ such that
\begin{align*}
&|L(\boldsymbol{\beta}_{p,1},\boldsymbol{\beta}_{\theta,1},\boldsymbol{\tau}_{,1},\boldsymbol{\zeta}_{,1},\boldsymbol{\gamma}_{,1},\alpha_{1,1},\alpha_{2,1},\boldsymbol{\xi}_{,1},\boldsymbol{O}_{i})-L(\boldsymbol{\beta}_{p,2},\boldsymbol{\beta}_{\theta,2},\boldsymbol{\tau}_{,2},\boldsymbol{\zeta}_{,2},\boldsymbol{\gamma}_{,2},\alpha_{1,2},\alpha_{2,2},\boldsymbol{\xi}_{,2},\boldsymbol{O}_{i})|\\
&\leq c_{35}\left(||\boldsymbol{\beta}_{p,1}-\boldsymbol{\beta}_{p,2}||_{2}+ ||\boldsymbol{\beta}_{\theta ,1}-\boldsymbol{\beta}_{\theta,2}||_{2}+||\boldsymbol{\tau}_{,1}-\boldsymbol{\tau}_{,2}||_{2}+||\boldsymbol{\zeta}_{,1}-\boldsymbol{\zeta}_{,2}||_{2}+||\boldsymbol{\gamma}_{,1}-\boldsymbol{\gamma}_{,2}||_{2}\right.\\
&\left.+||\alpha_{1,1}-\alpha_{1,2}||_{2}+||\alpha_{2,1}-\alpha_{2,2}||_{2}+||\boldsymbol{\xi}_{,1}-\boldsymbol{\xi}_{,2}||_{2}\right).
\end{align*}
Note that we can find a partition of $\boldsymbol{\Omega}$, say $\boldsymbol{\Omega}_{1}\cup\dots\boldsymbol{\Omega}_{N(\epsilon,\Omega,||\cdot||_{2})}$, such that the number of partitions $N(\epsilon,\boldsymbol{\Omega},||\cdot||_{2})$ is of order $(1/\epsilon)^{d_{\boldsymbol{\vartheta}}}$ and for any $\boldsymbol{\vartheta}_{1}$ and $\boldsymbol{\vartheta}_{2}$ in the same partition, their Euclidean distance is less than $\epsilon$. Then, the above inequality shows that for any $k$, the set of functions $\{L(\boldsymbol{\vartheta},\boldsymbol{O}_{i}):\boldsymbol{\vartheta}\in \boldsymbol{\Omega}_{k}\}$ can be bracket covered by
\begin{align*}
[L(\boldsymbol{\vartheta}_{k};\boldsymbol{O}_{i})-c_{35}\epsilon, L(\boldsymbol{\vartheta}_{k};\boldsymbol{O}_{i})+c_{35}\epsilon],
\end{align*}
where $\boldsymbol{\vartheta}_{k}\in\boldsymbol{\Omega}_{k}$. This means that the bracket covering number $N_{[\cdot]}(\epsilon,\mathcal{L}_{0},||\cdot||_{L_{2}(\mathbb{P})})$ of $\mathcal{L}_{0}=\{L(\boldsymbol{\vartheta},\boldsymbol{O}_{i}):\boldsymbol{\vartheta}\in\boldsymbol{\Omega}\}$ is of order $(1/\epsilon)^{d_{\boldsymbol{\vartheta}}}$, which further implies that
\begin{align*}
\int_{0}^{1}\sqrt{\log N_{[\cdot]}(\epsilon,\mathcal{L}_{0},||\cdot||_{L_{2}(\mathbb{P})})}d\epsilon<\infty.
\end{align*}
According to Theorem 2.5.6 in Van der Vaart and Wellner's book, $\mathcal{L}_{0}$ is Donsker.\citep{vaart2023empirical} And this means that $\mathcal{L}_{0}$ is Glivenko-Cantelli.

\textbf{Step 3}. We prove that $L(\boldsymbol{\vartheta},\boldsymbol{O}_{i})$ is bounded away from zero uniformly in $\boldsymbol{\vartheta}\in \boldsymbol{\Omega}$. Under Conditions C.1 and C.2, there exist some constants $c_{36}$ and $c_{37}$ such that $\exp(-c_{36}-c_{37}|\boldsymbol{b}_{\theta i}|)\leq\theta_{ij}(\boldsymbol{b}_{\theta i},\boldsymbol{\beta}_{\theta})\leq\exp(c_{36}+c_{37}|\boldsymbol{b}_{\theta i}|)$, $m+\theta_{ij}^{-1}(\boldsymbol{b}_{\theta i},\boldsymbol{\beta}_{\theta})\leq \exp(c_{36}+c_{37}|\boldsymbol{b}_{\theta i}|)$, $\exp(-c_{36}-c_{37}|\boldsymbol{b}_{pi}|)/\{1+\exp(c_{36}+c_{37}|\boldsymbol{b}_{pi}|)\}\leq p_{ij}(\boldsymbol{b}_{pi},\boldsymbol{\beta}_{p})\leq \exp(c_{36}+c_{37}|\boldsymbol{b}_{pi}|)/\{1+\exp(c_{36}+c_{37}|\boldsymbol{b}_{pi}|)\}$, and
\begin{align*}
 p_{ij}(\boldsymbol{b}_{pi},\boldsymbol{\beta}_{p})\{1-p_{ij}(\boldsymbol{b}_{pi},\boldsymbol{\beta}_{p})\}&=\frac{\exp\{\boldsymbol{x}_{pi}^{\rm T}(t_{ij})\boldsymbol{\beta}_{p}+\boldsymbol{z}_{pi}^{\rm T}(t_{ij})\boldsymbol{b}_{pi}\}}{[1+\exp\{\boldsymbol{x}_{pi}^{\rm T}(t_{ij})\boldsymbol{\beta}_{p}+\boldsymbol{z}_{pi}^{\rm T}(t_{ij})\boldsymbol{b}_{pi}\}]^{2}}\\
 &\geq \frac{\exp(-c_{36}-c_{37}|\boldsymbol{b}_{pi}|)}{\{1+\exp(c_{36}+c_{37}|\boldsymbol{b}_{pi}|)\}^{2}},
\end{align*}
and therefore, when $1\leq y_{ij}\leq m-1$,
\begin{align*}
&f(y_{ij}\mid \boldsymbol{b}_{i};\boldsymbol{\beta})\\
&\geq\prod_{k=0}^{y_{ij}-1}\left\{k+\frac{p_{ij}(\boldsymbol{b}_{pi},\boldsymbol{\beta}_{p})}{\theta_{ij}(\boldsymbol{b}_{\theta i},\boldsymbol{\beta}_{\theta})}\right\}\prod_{k=0}^{m-y_{ij}-1}\left\{k+\frac{1-p_{ij}(\boldsymbol{b}_{pi},\boldsymbol{\beta}_{p})}{\theta_{ij}(\boldsymbol{b}_{\theta i},\boldsymbol{\beta}_{\theta})}\right\}\prod_{k=0}^{m-1}\left\{k+\frac{1}{\theta_{ij}(\boldsymbol{b}_{\theta i},\boldsymbol{\beta}_{\theta})}\right\}^{-1}\\
&\geq\left\{\frac{p_{ij}(\boldsymbol{b}_{pi},\boldsymbol{\beta}_{p})}{\theta_{ij}(\boldsymbol{b}_{\theta i},\boldsymbol{\beta}_{\theta})}\prod_{k=1}^{y_{ij}-1}k\right\}\left\{\frac{1-p_{ij}(\boldsymbol{b}_{pi},\boldsymbol{\beta}_{p})}{\theta_{ij}(\boldsymbol{b}_{\theta i},\boldsymbol{\beta}_{\theta})}\prod_{k=1}^{m-y_{ij}-1}k\right\}\left\{m+\frac{1}{\theta_{ij}(\boldsymbol{b}_{\theta i},\boldsymbol{\beta}_{\theta})}\right\}^{-m}\\
&\geq\frac{p_{ij}(\boldsymbol{b}_{pi},\boldsymbol{\beta}_{p})\{1-p_{ij}(\boldsymbol{b}_{pi},\boldsymbol{\beta}_{p})\}}{\{\theta_{ij}(\boldsymbol{b}_{\theta i},\boldsymbol{\beta}_{\theta})\}^{2}}\exp(-mc_{36}-mc_{37}|\boldsymbol{b}_{\theta i}|)\\
&\geq \frac{\exp(-c_{36}-c_{37}|\boldsymbol{b}_{pi}|)}{\{1+\exp(c_{36}+c_{37}|\boldsymbol{b}_{pi}|)\}^{2}}\exp(-c_{38}-c_{39}|\boldsymbol{b}_{\theta i}|)
\end{align*}
for some constants $c_{38}$ and $c_{39}$. When $y_{ij}=0$,
\begin{align*}
&f(y_{ij}\mid \boldsymbol{b}_{i};\boldsymbol{\beta})\\
&\geq\prod_{k=0}^{m-1}\left\{k+\frac{1-p_{ij}(\boldsymbol{b}_{pi},\boldsymbol{\beta}_{p})}{\theta_{ij}(\boldsymbol{b}_{\theta i},\boldsymbol{\beta}_{\theta})}\right\}\prod_{k=0}^{m-1}\left\{k+\frac{1}{\theta_{ij}(\boldsymbol{b}_{\theta i},\boldsymbol{\beta}_{\theta})}\right\}^{-1}\\
&\geq\left\{\frac{1-p_{ij}(\boldsymbol{b}_{pi},\boldsymbol{\beta}_{p})}{\theta_{ij}(\boldsymbol{b}_{\theta i},\boldsymbol{\beta}_{\theta})}\prod_{k=1}^{m-1}k\right\}\left\{m+\frac{1}{\theta_{ij}(\boldsymbol{b}_{\theta i},\boldsymbol{\beta}_{\theta})}\right\}^{-m}\\
&\geq \left\{\frac{1-p_{ij}(\boldsymbol{b}_{pi},\boldsymbol{\beta}_{p})}{\theta_{ij}(\boldsymbol{b}_{\theta i},\boldsymbol{\beta}_{\theta})}\right\}\exp(-mc_{36}-mc_{37}|\boldsymbol{b}_{\theta i}|)\\
&\geq \frac{1}{1+\exp(c_{36}+c_{37}|\boldsymbol{b}_{pi}|)}\exp(-c_{38}-c_{39}|\boldsymbol{b}_{\theta i}|).
\end{align*}
When $y_{ij}=m$,
\begin{align*}
    &f(y_{ij}\mid \boldsymbol{b}_{i};\boldsymbol{\beta})\\
&\geq\prod_{k=0}^{m-1}\left\{k+\frac{p_{ij}(\boldsymbol{b}_{pi},\boldsymbol{\beta}_{p})}{\theta_{ij}(\boldsymbol{b}_{\theta i},\boldsymbol{\beta}_{\theta})}\right\}\prod_{k=0}^{m-1}\left\{k+\frac{1}{\theta_{ij}(\boldsymbol{b}_{\theta i},\boldsymbol{\beta}_{\theta})}\right\}^{-1}\\
&\geq\left\{\frac{p_{ij}(\boldsymbol{b}_{pi},\boldsymbol{\beta}_{p})}{\theta_{ij}(\boldsymbol{b}_{\theta i},\boldsymbol{\beta}_{\theta})}\prod_{k=1}^{y_{ij}-1}k\right\}\left\{m+\frac{1}{\theta_{ij}(\boldsymbol{b}_{\theta i},\boldsymbol{\beta}_{\theta})}\right\}^{-m}\\
&\geq\frac{p_{ij}(\boldsymbol{b}_{pi},\boldsymbol{\beta}_{p})}{\theta_{ij}(\boldsymbol{b}_{\theta i},\boldsymbol{\beta}_{\theta})}\exp(-mc_{36}-mc_{37}|\boldsymbol{b}_{\theta i}|)\\
&\geq \frac{\exp(-c_{36}-c_{37}|\boldsymbol{b}_{pi}|)}{1+\exp(c_{36}+c_{37}|\boldsymbol{b}_{pi}|)}\exp(-c_{38}-c_{39}|\boldsymbol{b}_{\theta i}|).
\end{align*}
Therefore, we conclude that
\begin{align*}
    f(y_{ij}\mid \boldsymbol{b}_{i};\boldsymbol{\beta})\geq  \frac{\exp(-c_{36}-c_{37}|\boldsymbol{b}_{pi}|)}{\{1+\exp(c_{36}+c_{37}|\boldsymbol{b}_{pi}|)\}^{2}}\exp(-c_{38}-c_{39}|\boldsymbol{b}_{\theta i}|)
\end{align*}
for $0\leq y_{ij}\leq m$.

Under Conditions C.1 and C.2, choose large constants $c_{38}$ and $c_{39}$ such that
\begin{align*}
&\left[h_{0}(T_{i};\boldsymbol{\xi})\exp\{\boldsymbol{w}_{i}^{\rm T}\boldsymbol{\gamma}+\alpha_{1}\eta_{i}(T_{i},\boldsymbol{b}_{pi};\boldsymbol{\beta}_{p})+\alpha_{2}\pi_{i}(T_{i},\boldsymbol{b}_{\theta i};\boldsymbol{\beta}_{\theta})\}\right]^{\delta_{i}}\\
&\geq \exp\{-c_{38}-c_{39}(|\boldsymbol{b}_{p i}|+|\boldsymbol{b}_{\theta i}|)\},\\
&\exp\left[-\int_{0}^{T_{i}}\exp\{\boldsymbol{w}_{i}^{\rm T}\boldsymbol{\gamma}+\alpha_{1}\eta_{i}(s,\boldsymbol{b}_{pi};\boldsymbol{\beta}_{p})+\alpha_{2}\pi_{i}(s,\boldsymbol{b}_{\theta i};\boldsymbol{\beta}_{\theta})\}h_{0}(s;\boldsymbol{\xi})ds\right]\\
&\geq \exp(-\exp\{c_{38}+c_{39}(|\boldsymbol{b}_{pi}|+|\boldsymbol{b}_{\theta i}|)\}).
\end{align*}
Combining these pieces, we conclude that there exists a positive constant $c_{40}$ such that
\begin{align*}
&L(\boldsymbol{\vartheta},\boldsymbol{O}_{i})\\
&=\int_{\boldsymbol{b}_{i}}f(\boldsymbol{y}_{i}\mid \boldsymbol{b}_{i};\boldsymbol{\beta})f(T_{i},\delta_{i}\mid \boldsymbol{b}_{i};\boldsymbol{\beta},\boldsymbol{\vartheta}_{s})f(\boldsymbol{b}_{i};\boldsymbol{\tau},\boldsymbol{\zeta})d\boldsymbol{b}_{i}\\
&=\int_{\boldsymbol{b}_{i}}\prod_{j=1}^{n_{i}}f(y_{ij}\mid \boldsymbol{b}_{i};\boldsymbol{\beta})f(T_{i},\delta_{i}\mid \boldsymbol{b}_{i};\boldsymbol{\beta},\boldsymbol{\vartheta}_{s})f(\boldsymbol{b}_{i};\boldsymbol{\tau},\boldsymbol{\zeta})d\boldsymbol{b}_{i}\\
&\geq \int_{\boldsymbol{b}_{i}}\left[\frac{\exp(-c_{36}-c_{37}|\boldsymbol{b}_{pi}|)}{\{1+\exp(c_{36}+c_{37}|\boldsymbol{b}_{pi}|)\}^{2}}\right]^{n_{i}}\exp(-n_{i}c_{38}-n_{i}c_{39}|\boldsymbol{b}_{\theta i}|)\exp\{-c_{38}-c_{39}(|\boldsymbol{b}_{p i}|+|\boldsymbol{b}_{\theta i}|)\}\\
&\times\exp(-\exp\{c_{38}+c_{39}(|\boldsymbol{b}_{pi}|+|\boldsymbol{b}_{\theta i}|)\})f(\boldsymbol{b}_{i};\boldsymbol{\tau},\boldsymbol{\boldsymbol{\zeta}})d\boldsymbol{b}_{i}\\
&\geq c_{40},
\end{align*}
where the last inequality uses the facts that $\boldsymbol{D}(\boldsymbol{\tau},\boldsymbol{\zeta})$ is positive definite for any $\boldsymbol{\tau}$ and $\boldsymbol{\zeta}$ in the corresponding parameter space, $(\boldsymbol{\tau},\boldsymbol{\zeta})$ belongs to a compact set. Note that the last integration is continuous with respect to $(\boldsymbol{\tau},\boldsymbol{\zeta})$ and is strictly positive on the compact parameter set. Therefore, it attains a strictly positive minimum.

\textbf{Step 4}. By Taylor expansion, for any $\boldsymbol{\vartheta}_{1}$ and $\boldsymbol{\vartheta}_{2}$ in $\boldsymbol{\Omega}$, there exists some positive constant $c_{41}$ such that
\begin{align*}
|\log L(\boldsymbol{\vartheta}_{1},\boldsymbol{O}_{i})-\log L(\boldsymbol{\vartheta}_{2},\boldsymbol{O}_{i})|&\leq \frac{|L(\boldsymbol{\vartheta}_{1},\boldsymbol{O}_{i})-L(\boldsymbol{\vartheta}_{2},\boldsymbol{O}_{i})|}{L(\bar{\boldsymbol{\vartheta}},\boldsymbol{O}_{i})}\\
&\leq c_{41} |L(\boldsymbol{\vartheta}_{1},\boldsymbol{O}_{i})-L(\boldsymbol{\vartheta}_{2},\boldsymbol{O}_{i})|
\end{align*}
where the second inequality uses the fact that $\{L(\boldsymbol{\vartheta},\boldsymbol{O}_{i}):\boldsymbol{\vartheta}\in\boldsymbol{\Omega}\}$ is bounded below, as proved in Step 3. Step 1 claims that $\sup_{\boldsymbol{\vartheta}\in\boldsymbol{\Omega}}\mathbb{P}|L(\boldsymbol{\vartheta},\boldsymbol{O}_{i})|<\infty$. Note also that Step 1 and Step 3 imply that $\{\log  L(\boldsymbol{\vartheta},\boldsymbol{O}_{i}):\boldsymbol{\vartheta}\in\boldsymbol{\Omega}\}$ is bounded above and below, and, therefore, is square integrable. Then, Theorem 2.10.5 in van der Vaart and Wellner's book  claims that $\mathcal{L}_{1}=\{\log L(\boldsymbol{\vartheta},\boldsymbol{O}_{i}):\boldsymbol{\vartheta}\in\boldsymbol{\Omega}\}=\{\ell(\boldsymbol{\vartheta},\boldsymbol{O}_{i}):\boldsymbol{\vartheta}\in\boldsymbol{\Omega}\}$ is Donsker and therefore is Glivenko-Cantelli.\citep{vaart2023empirical}

\textbf{Step 5}. Similar to Steps 1 to 4, we can prove that
\begin{align*}
\mathcal{L}_{2}&=\left\{\frac{\partial \ell(\boldsymbol{\vartheta},\boldsymbol{O}_{i})}{\partial\boldsymbol{\vartheta}}:\boldsymbol{\vartheta}\in\boldsymbol{\Omega}\right\},\\
\mathcal{L}_{3}&=\left\{\frac{\partial^{2}\ell(\boldsymbol{\vartheta},\boldsymbol{O}_{i})}{\partial\boldsymbol{\vartheta}\partial\boldsymbol{\vartheta}^{\rm T}}:\boldsymbol{\vartheta}\in\boldsymbol{\Omega}\right\}
\end{align*}
are Donsker, and, therefore, Glivenko-Cantelli.

\end{document}